\documentclass[11pt,letterpaper]{extarticle}

\RequirePackage{cmap}
\makeatletter

\RequirePackage{tgpagella}
\RequirePackage{mathpazo}
\RequirePackage{inconsolata}
\RequirePackage{XCharter}
\RequirePackage[scaled=1.1]{zlmtt}
\DeclareFontSeriesDefault[sf]{bf}{bx}

\RequirePackage[utf8]{inputenc}
\RequirePackage[T1]{fontenc}
\RequirePackage[english]{babel}
\RequirePackage{amsthm, amsmath, amsfonts, amssymb}
\RequirePackage{url}
\RequirePackage{pifont}
\RequirePackage{textcomp}
\RequirePackage[overload]{textcase}
\RequirePackage{graphicx}
\RequirePackage[dvipsnames,table,xcdraw]{xcolor}
\RequirePackage{colortbl}
\RequirePackage{booktabs}
\RequirePackage{tabularx}
\RequirePackage{array}
\RequirePackage{longtable}
\RequirePackage{multirow}
\RequirePackage{threeparttable}
\RequirePackage{changepage}
\RequirePackage{enumitem}
\RequirePackage{datetime}
\RequirePackage{fancyhdr}
\RequirePackage{lastpage}
\RequirePackage{xifthen}
\RequirePackage[explicit]{titlesec}
\RequirePackage{caption}
\RequirePackage{needspace}
\RequirePackage{placeins}
\RequirePackage{nicefrac}
\RequirePackage{fontawesome5}
\RequirePackage[most]{tcolorbox}
\RequirePackage[numbers,sort&compress]{natbib}
\RequirePackage{algpseudocode}
\RequirePackage[tracking=smallcaps]{microtype}

\setlist[itemize]{noitemsep,leftmargin=12pt}
\setlist[enumerate]{noitemsep}

\newif\ifTRlogo         \TRlogofalse
\newif\ifTRnonumbering  \TRnonumberingfalse
\newif\ifTRinternal     \TRinternalfalse
\newif\ifTRcopyright    \TRcopyrightfalse
\newcommand{\TRinternaltext}{Internal draft. Do not distribute.}

\definecolor{LARGBlue}{HTML}{2B2563}   
\definecolor{LightBlue}{HTML}{E8F4FD}  
\definecolor{DarkBlue}{HTML}{1F1A47}   
\definecolor{IronGrey}{HTML}{6D6E71}
\definecolor{TRMaroon}{HTML}{800000}   
\definecolor{TRTodo}{HTML}{D0021B}     
\definecolor{AgentTeal}{HTML}{0AA5A5}    \definecolor{AgentTealLight}{HTML}{D9F3F3}
\definecolor{AgentIndigo}{HTML}{3F51B5}  \definecolor{AgentIndigoLight}{HTML}{E8EAF6}
\definecolor{AgentAmber}{HTML}{FF8F00}   \definecolor{AgentAmberLight}{HTML}{FFF3E0}
\definecolor{AgentViolet}{HTML}{8E24AA}  \definecolor{AgentVioletLight}{HTML}{F3E5F5}

\RequirePackage[colorlinks=true, allcolors=LARGBlue]{hyperref}

\RequirePackage[left=1.9cm, right=1.9cm, top=3cm, bottom=2.5cm,
  headheight=40pt, headsep=20pt]{geometry}
\newcommand{\titlefont}{\centering\color{LARGBlue}\normalfont\fontsize{17}{19}\selectfont}
\newcommand{\absfont}{\linespread{1.1}\fontsize{11}{14.5}\color{black}\selectfont}

\newcommand{\footerfont}{\color{black}\normalfont\fontsize{8}{10}\selectfont}
\newcommand{\headingfont}{\color{LARGBlue}\bfseries\fontsize{13}{14}\selectfont}
\newcommand{\runningheaderfont}{\color{black}\normalfont\fontsize{11}{13}\selectfont}
\newcommand{\metafont}{\color{IronGrey}\normalfont\sffamily\fontsize{9}{11}\selectfont}

\def\runningtitle#1{\gdef\@runningtitle{#1}}
\def\@runningtitle{\@title}
\newtoks\correspondingauthor
\def\TRmeta#1{\gdef\@trmeta{#1}}
\def\@trmeta{}
\newdateformat{monthyeardate}{\THEYEAR-\THEMONTH-\THEDAY}
\AtBeginDocument{\ifTRnonumbering\setcounter{secnumdepth}{0}\fi}

\newcommand{\TRmark}[1]{\textcolor{TRMaroon}{#1}}
\newcommand{\TRauthor}[2]{\mbox{#1$^{\TRmark{#2}}$}}
\newcommand{\TRequal}{\dag}
\newcommand{\TRcorresp}{\text{\,\scriptsize\faEnvelope[regular]}}
\newcommand{\TRaffil}[3]{\mbox{\raisebox{0.6ex}{#1}\,$^{\TRmark{#2}}$#3}}
\newcommand{\TRnotes}{$^{\dag}$\,\textit{Equal contribution}\quad
  $^{\text{\scriptsize\faEnvelope[regular]}}$\,\textit{Corresponding author}}
\RequirePackage{authblk}
\renewcommand\Affilfont{\centering\normalfont\fontsize{10}{20}\selectfont}
\renewcommand\AB@affilsepx{, \protect\Affilfont}

\newcommand{\TRkeywords}[1]{\par\vspace{4mm}\textcolor{LARGBlue}{\faBullseye}~\textbf{Keywords}: #1\par}
\newcommand{\TRlinks}[1]{\par{\raggedright #1\par}}
\newcommand{\TRgithub}[1]{\faGithub~\textbf{GitHub}: \href{#1}{\nolinkurl{#1}}}
\newcommand{\TRhf}[1]{\textcolor{LARGBlue}{\faCube}~\textbf{Models}: \href{#1}{\nolinkurl{#1}}}

\newcommand{\TRlogos}{}

\newcommand{\TR@footleft}{%
  \if\relax\the\correspondingauthor\relax\else
    \footerfont\itshape Corresponding author(s): \the\correspondingauthor\\\fi
  \ifTRinternal\footerfont\TRinternaltext\\\fi
  \ifTRcopyright\footerfont\textcopyright\,\the\year{}\fi}
\fancypagestyle{firststyle}{%
  \fancyhf{}%
  \fancyhead[L]{\ifTRlogo\raisebox{12pt}{\makebox[\headwidth]{\TRlogos}}\fi}%
  \fancyfoot[L]{\TR@footleft}%
  \fancyfoot[R]{\footerfont\thepage}%
  }
\let\DefaultHeadRule\headrule
\renewcommand{\headrule}{\color{black}\DefaultHeadRule}
\fancypagestyle{plain}{%
  \fancyhf{}\fancyhead[C]{\runningheaderfont\textbf{\@runningtitle}}%
  \fancyfoot[L]{\TR@footleft}\fancyfoot[R]{\footerfont\thepage}%
  }

\tcbset{
  titlebox/.style={colback=LightBlue, colframe=DarkBlue, boxrule=2pt, arc=0mm,
    leftrule=0pt, rightrule=0pt, left=5mm, right=5mm, top=3mm, bottom=3mm}}

\def\xabstract{abstract}
\long\def\abstract#1\end#2{\def\two{#2}\ifx\two\xabstract
  \long\gdef\theabstract{\ignorespaces#1}%
  \def\go{\end{abstract}}\else
  \typeout{^^J^^J PLEASE DO NOT USE ANY \string\begin\space \string\end^^J
    COMMANDS WITHIN ABSTRACT^^J^^J}#1\end{#2}%
  \gdef\theabstract{\vskip12pt BADLY FORMED ABSTRACT: PLEASE DO NOT USE
    {\tt\string\begin...\string\end} COMMANDS WITHIN THE ABSTRACT\vskip12pt}%
  \let\go\relax\fi
  \go}

\def\theabstract{}
\newcommand{\abscontent}{\noindent\parbox{\dimexpr\linewidth}{\absfont\theabstract}}

\renewcommand{\maketitle}{%
  \vphantom{a}\vspace{-15mm}%
  \begin{tcolorbox}[titlebox]
    \bgroup\setlength{\parindent}{0pt}%
    \begin{adjustwidth}{12pt}{12pt}
      \begin{center}
        \vskip5pt
        {\centering\titlefont\textbf{\@title}\vspace{5mm}\par}%
        \ifx\@trmeta\@empty\else{\centering\metafont\@trmeta\par}\vskip4pt\fi
        \vskip11pt
        {\centering\@author\par}%
        \vskip15pt
      \end{center}
    \end{adjustwidth}
    \egroup
    {\abscontent}%
    \thispagestyle{firststyle}%
  \end{tcolorbox}}

\RequirePackage{tocloft}

\addto{\captionsenglish}{}

\titleformat{\section}{\large\bfseries\headingfont}{\thesection.}{0.5em}{#1}[]
\titleformat{name=\section,numberless}{\large\bfseries\headingfont}{}{0em}{#1}[]
\titleformat{\subsection}{\bfseries\color{LARGBlue}}{\thesubsection.}{0.5em}{#1}[]
\titleformat{\subsubsection}{\bfseries\itshape\color{LARGBlue}}{\thesubsubsection.}{0.5em}{#1}[]
\titleformat{\paragraph}[runin]{\bfseries\color{LARGBlue}}{}{0em}{#1}[]
\titlespacing*{\section}{0pc}{3ex plus4pt minus3pt}{5pt}
\titlespacing*{\subsection}{0pc}{2.5ex plus3pt minus2pt}{2pt}
\titlespacing*{\subsubsection}{0pc}{2ex plus2.5pt minus1.5pt}{2pt}
\titlespacing*{\paragraph}{0pc}{1.5ex plus2pt minus1pt}{0.6em}

\DeclareCaptionLabelSeparator{pipe}{:~}
\tcbset{
  trbase/.style={boxrule=0.9pt, arc=2mm, left=3mm, right=3mm, top=2mm, bottom=2mm,
    fonttitle=\bfseries, coltitle=black, before skip=8pt, after skip=8pt},
  trdefinition/.style={trbase, colback=AgentTealLight, colframe=AgentTeal,
    colbacktitle=AgentTeal!20!white},
  trscope/.style={trbase, colback=AgentIndigoLight, colframe=AgentIndigo,
    colbacktitle=AgentIndigo!20!white},
  trfindings/.style={trbase, colback=AgentAmberLight, colframe=AgentAmber,
    colbacktitle=AgentAmber!20!white},
  trstructure/.style={trbase, colback=LARGBlue!12!white, colframe=LARGBlue,
    colbacktitle=LARGBlue!20!white, coltitle=LARGBlue}}
\newtcolorbox{trbox}[2][trfindings]{#1, title={#2}}
\newtcbox{\TRchip}{on line, arc=2pt, colback=gray!12, colframe=gray!20,
  boxsep=0.7pt, left=2pt, right=2pt, top=0.2ex, bottom=0.2ex}
\newtcbox{\TRbluechip}{on line, arc=2pt, colback=blue!8, colframe=blue!25,
  boxsep=0.7pt, left=2pt, right=2pt, top=0.2ex, bottom=0.2ex}

\algrenewcommand\algorithmicrequire{\textbf{Input:}}
\algrenewcommand\algorithmicensure{\textbf{Output:}}
\newcounter{tralgo}
\newenvironment{TRalgorithm}[2][]{\par\addvspace{8pt}\noindent\begin{minipage}{\textwidth}%
  \refstepcounter{tralgo}\ifx\relax#1\relax\else\label{#1}\fi
  {\color{LARGBlue}\rule{\textwidth}{0.8pt}}\par\vspace{2pt}
  \noindent\textbf{Algorithm~\thetralgo:} #2\par\vspace{2pt}
  {\color{LARGBlue}\rule{\textwidth}{0.4pt}}\par\small}%
 {\par\vspace{2pt}{\color{LARGBlue}\rule{\textwidth}{0.8pt}}\end{minipage}\par\addvspace{8pt}}

\newcommand\WebLink[1]{\leavevmode
  \@tfor\@tempa:=#1\do{\setbox\z@\hbox{\@tempa}%
    \copy\z@\kern-\wd\z@\vrule height-1bp depth1.5bp width\wd\z@\penalty\z@}}

\newcommand{\TODO}[1]{\textcolor{TRTodo}{#1}}
\makeatother

\graphicspath{{figs/salmon/}}

\TRlogotrue
\renewcommand{\TRlogos}{%
  \raisebox{-0.5\height}{\includegraphics[height=5.6mm]{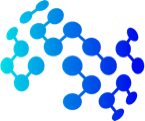}}\hfill
  \raisebox{-0.5\height}{\includegraphics[height=7.4mm]{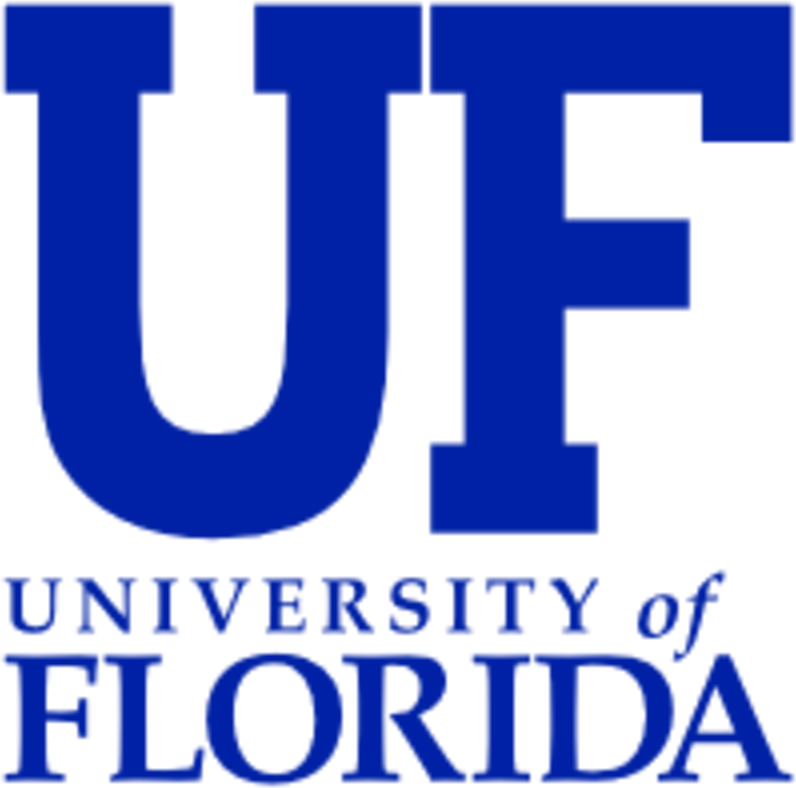}}\hfill
  \raisebox{-0.5\height}{\includegraphics[height=6.1mm]{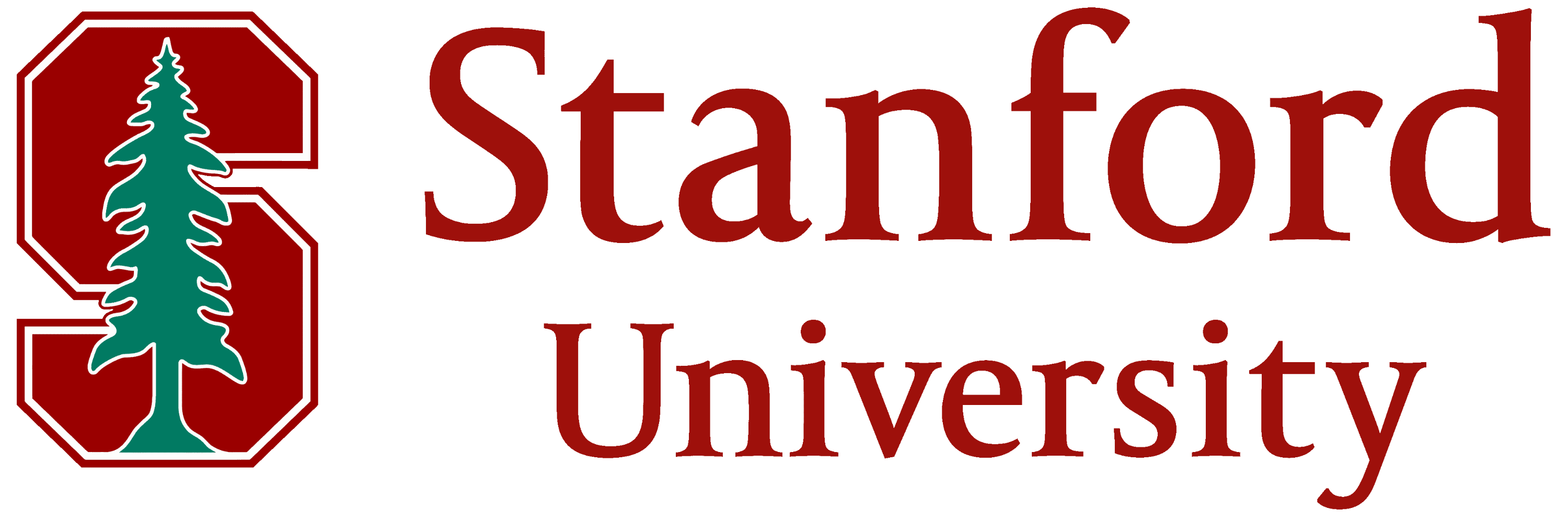}}\hfill
  \raisebox{-0.5\height}{\includegraphics[height=4.6mm]{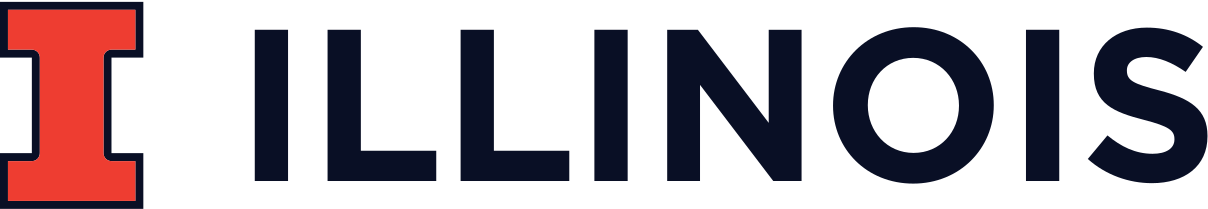}}\hfill
  \raisebox{-0.5\height}{\includegraphics[height=5.2mm]{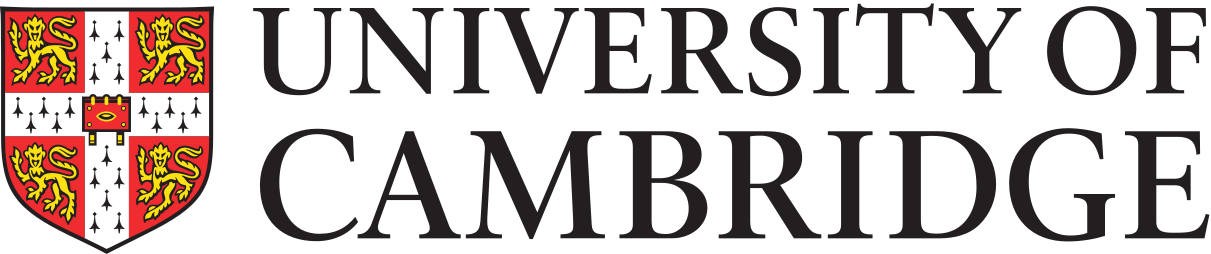}}\hfill
  \raisebox{-0.5\height}{\includegraphics[height=5.0mm]{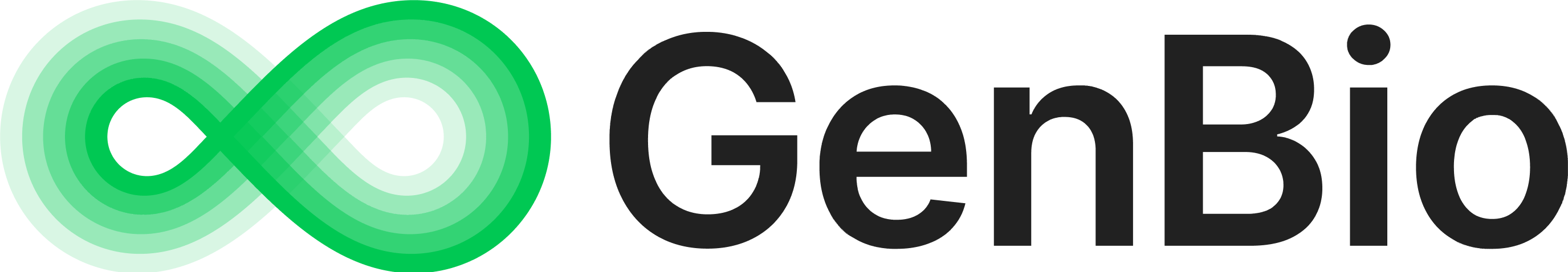}}%
}

\correspondingauthor={yanjun.li@ufl.edu, lijie.hu@mbzuai.ac.ae}
\runningtitle{RiboLoop: A parameter-efficient and interpretable RNA foundation Model}

\title{\textbf{RiboLoop: A parameter-efficient and interpretable RNA foundation Model}}

\author{
   \normalfont
   \TRauthor{Jiahao Zhang}{1\TRequal} \quad
   \TRauthor{Shiyu Jiang}{2\TRequal} \quad
   \TRauthor{Xinyue Xu}{1} \quad
   \TRauthor{Jiayuan Ding}{3} \quad
   \TRauthor{Hao Wang}{4} \quad \\
   \TRauthor{Mohsen Guizani}{1} \quad
   \TRauthor{Fakhreddine (Fakhri) Karray}{1} \quad
   \TRauthor{Le Song}{1,5} \quad \\
   \TRauthor{Chenglong Li}{2} \quad
   \TRauthor{Adrian Weller}{6} \quad
   \TRauthor{Yanjun Li}{2\TRcorresp} \quad
   \TRauthor{Lijie Hu}{1\TRcorresp}
   \\
   \vspace{12pt}
   \small
   \TRaffil{\includegraphics[height=1.5ex]{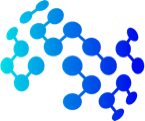}}{1}{MBZUAI} \quad
   \TRaffil{\includegraphics[height=1.5ex]{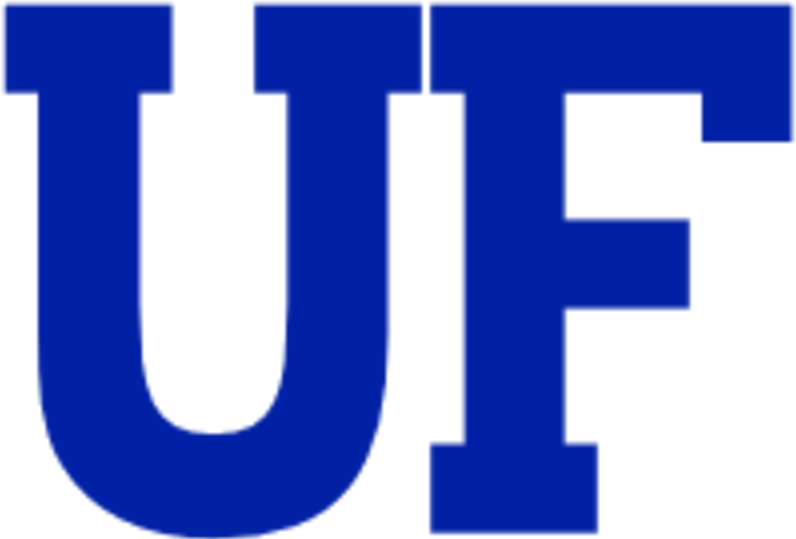}}{2}{University of Florida} \quad
   \TRaffil{\includegraphics[height=1.5ex]{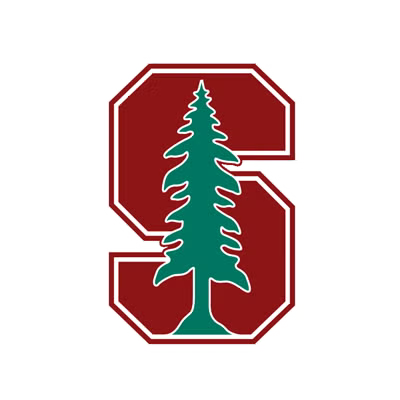}}{3}{Stanford University} \\
   \TRaffil{\includegraphics[height=1.5ex]{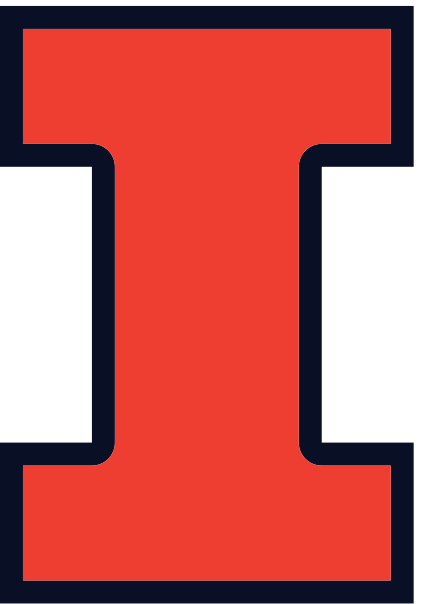}}{4}{University of Illinois Urbana-Champaign} \quad
   \TRaffil{\includegraphics[height=1.5ex]{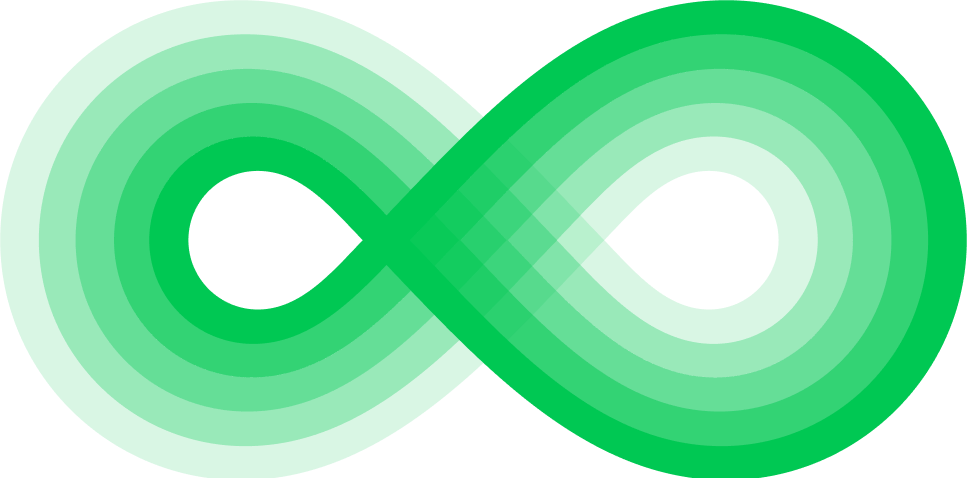}}{5}{GenBio AI} \quad
   \TRaffil{\includegraphics[height=1.5ex]{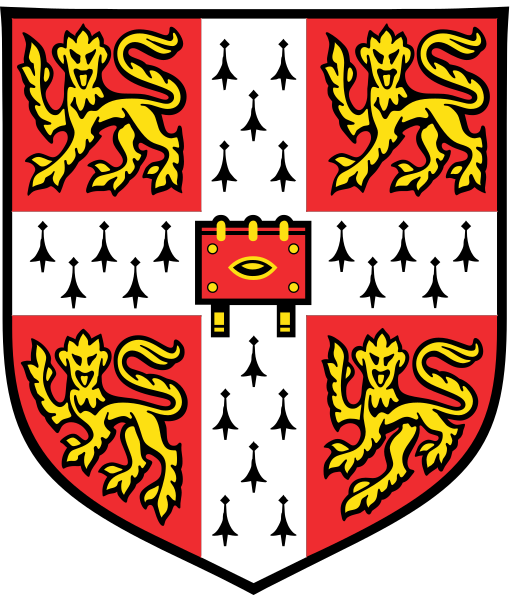}}{6}{University of Cambridge}
   \\
   \vspace{4pt}
   \TRnotes
}

\date{\vspace{-3ex}}

\newcommand{\TRurl}[2]{{\expandafter\def\expandafter\UrlBreaks\expandafter{\UrlBreaks\do a\do b\do c\do d\do e\do f\do g\do h\do i\do j\do k\do l\do m\do n\do o\do p\do q\do r\do s\do t\do u\do v\do w\do x\do y\do z\do A\do B\do C\do D\do E\do F\do G\do H\do I\do J\do K\do L\do M\do N\do O\do P\do Q\do R\do S\do T\do U\do V\do W\do X\do Y\do Z\do 0\do 1\do 2\do 3\do 4\do 5\do 6\do 7\do 8\do 9}\href{#1}{\nolinkurl{#2}}}}

\DeclareCaptionLabelSeparator{natbar}{\space|\space}
\begin{document}

\begin{abstract}
\textbf{\large Abstract:} RNA language models learn from unlabeled sequences to predict RNA structure, interactions, and function. However, how these different types of biological information emerge during computation remains unclear.
Here, we introduce RiboLoop, a family of RNA foundation models that repeatedly apply shared Transformer layers, enabling greater computational depth without additional parameters while allowing representations traceable across successive loops.
Across 31 non-coding RNA assays, RiboLoop models ranked \textbf{first} and \textbf{second} overall in zero-shot prediction of mutation effects on RNA activity. The top-ranked RiboLoop model outperformed Evo~2 (40B) using approximately \textbf{1/260} as many parameters while maintaining high inference throughput. With identical small predictors trained on each model's frozen representations, RiboLoop predicted secondary structure best on three of four standard test sets, and led in protein-binding prediction (22 data sets), non-coding RNA classification, and splicing-event prediction.
Beyond performance, sparse autoencoder analyses identified features associated with RNA function, structure, and molecular interactions.
Tracing representations across loops further revealed distinct computational trajectories: RNA function predictions approached final performance within the first few loops, whereas secondary structure predictions improved more gradually. Results establish that RiboLoop is parameter-efficient for RNA property prediction and for investigating how functional and structural information emerges through iterative computation, with potential in drug discovery and therapeutic design.

\TRkeywords{RNA foundation model, looped Transformer, parameter efficiency, interpretability}

\TRlinks{\textcolor{LARGBlue}{\faGlobe}~\textbf{Project page}: \href{https://pa-interp.github.io/riboloop/}{\nolinkurl{pa-interp.github.io/riboloop}} \\ \faGithub~\textbf{Code}: \href{https://github.com/mbzuai-pai/RiboLoop}{\nolinkurl{github.com/mbzuai-pai/RiboLoop}} \\ \textcolor{LARGBlue}{\faCube}~\textbf{Models}: \href{https://huggingface.co/collections/mbzuai-pai-lab/riboloop-foundation-models}{\nolinkurl{huggingface.co/mbzuai-pai-lab}} \\ \textcolor{LARGBlue}{\faListUl}~\hyperref[sec:release]{\textbf{Release checklist}} (Table~\ref{tab:release}): every checkpoint, page and data set}
\end{abstract}
\maketitle

\thispagestyle{firststyle}
\newpage
\setcounter{tocdepth}{2}
\tableofcontents
\newpage

\begin{trbox}[trfindings]{Takeaway key points}
\begin{enumerate}[leftmargin=14pt]
\item {\bfseries Iterative foundation modeling of RNA (Fig.~\ref{fig:overview}).} RiboLoop applies shared computational modules repeatedly, decoupling computational depth from model size. This gives parameter-efficient representation learning and a way to study how biological information emerges through computation.
\item {\bfseries Learning diverse biological information from RNA sequences (Figs~\ref{fig:overview}--\ref{fig:interact}).} Sequence-only pretraining yields transferable representations of RNA identity, evolutionary relationships, structure, molecular interactions, and function, which support diverse predictions without fine-tuning the foundation model.
\item {\bfseries Decoding biological information within RNA
representations (Fig.~\ref{fig:sae}).}
Individual components of the learned representations correspond to recognizable biological properties, including RNA classes, codons, reading frames and splice sites.
Functional information is more often localized to individual components than structural or molecular interaction information, suggesting differences in how these types of
biological information are encoded.
\item {\bfseries Mechanisms of RNA structural refinement (Fig.~\ref{fig:loop}).} Functional information becomes accessible early in the computation, whereas structural information is refined over successive iterations, as reused attention heads increasingly identify base-pairing partners and contribute to pairing-related representations.
\end{enumerate}
\end{trbox}

\section{Introduction}

RNA sequences encode the information that enables RNA molecules to regulate gene expression, catalyze chemical reactions, carry out translation and recognize diverse molecular partners\cite{cechsteitz}. This information links nucleotide sequence to base pairing and higher-order contacts, molecular recognition, and cellular processing and regulation\cite{mortimer}. However, public databases contain tens of millions of RNA sequences\cite{rnacentral}, whereas experimental characterization of their structures, interactions, and functions covers only a small fraction of this diversity\cite{pdb}. Thus, learning to extract biological information from sequence alone is a central challenge in understanding RNA biology.

Self-supervised language models offer a route to addressing this challenge by learning from sequences without requiring experimental annotations. Such models represent each residue as a vector computed from the whole sequence. Protein language models predict the effects of mutations\cite{rives} and atomic-level structure from a single sequence\cite{esm2}. DNA language models trained on genomes from all domains of life predict the functional impact of genetic variants\cite{evo2}. Pretrained on millions of RNA sequences, RNA foundation models now support the prediction of secondary structure, molecular interactions, and function\cite{rnafm,rinalmo,ernierna,structrfm,orthrus}. Interpretability studies have begun to reveal what biological information these models encode~\cite{rao2026generalist}. Attention maps in protein language models recover residue contacts\cite{raocontacts}, while sparse autoencoders\cite{sae} identify features associated with known biological concepts in protein and DNA representations\cite{interplm,evo2}. In RNA language models, learned representations reflect evolutionary relationships~\cite{rnafm} and distinguish RNA families~\cite{nucleicbert}, and individual sparse features have been linked to local structural context~\cite{saerna}. These findings raise a further question. Can we trace how a model develops and refines its representations of these biological features during computation?

Iterative computation provides a framework for investigating this question. Most existing RNA foundation models stack independently parameterized Transformer blocks, coupling greater depth to larger model size. Sharing parameters across blocks\cite{albert} or applying a block recurrently\cite{utransformer,recurrentdepth} allows representations to be refined through repeated computation without adding parameters. Recurrent models can also extend computation beyond the number of iterations used during training\cite{recurrentdepth}. Layer-wise analyses of conventional Transformers can reveal how representations change with depth. Weight sharing also allows the same computational components, such as individual attention heads, to be tracked across successive iterations. This makes it possible to examine whether different aspects of RNA biology become accessible at different stages of computation. Some RNA classes, for example, may be recognizable from local sequence patterns, whereas identifying base-pairing relationships can require integrating information across distant positions and resolving competing pairing possibilities.

To investigate these differences, we introduce RiboLoop, a family of RNA foundation models that repeatedly apply shared Transformer weights to refine nucleotide representations (Fig.~\ref{fig:overview}a). RiboLoop-Alpha iterates a single Transformer block and supports variable numbers of loops. RiboLoop-Beta repeatedly applies a sequence of six Transformer blocks (Core) between an input block (Prelude) and an output block (Coda). In both architectures, additional loops increase computation without increasing parameter count. We pretrained both models on 47.65 million non-coding RNA sequences comprising 32.11 billion nucleotides from public databases\cite{rnacentral,rfam,ensembl}, using masked nucleotide prediction without structural or functional supervision.

We first show that RiboLoop learns representations that transfer across diverse RNA prediction tasks. RiboLoop representations separated RNA types without supervised training and reflected evolutionary relationships between vertebrate species (Fig.~\ref{fig:overview}c,d). In zero-shot prediction of mutation effects on non-coding RNA activity, RiboLoop-Beta achieved the closest agreement with measured activity among all models tested while maintaining high inference throughput (Fig.~\ref{fig:overview}f). It outperformed both the 7- and 40-billion-parameter versions of Evo~2\cite{evo2}, the larger of which has approximately 260 times as many parameters as RiboLoop-Beta. With the encoders frozen and only a small task-specific prediction head trained for each task, RiboLoop led or matched the strongest of eight benchmark RNA foundation models on most tasks spanning RNA function, secondary structure, and molecular interactions (Figs.~\ref{fig:benchmarks} and~\ref{fig:interact}).

We then examine which RNA properties individual features capture and how RNA representations change across loops. We trained sparse autoencoders (SAEs)\cite{sae} to reconstruct each nucleotide embedding from a small set of active features. By comparing feature activations with biological annotations, we identified individual features that distinguish RNA classes, mark gene elements, and reflect aspects of base pairing and protein binding (Fig.~\ref{fig:sae}). Tracking representations across loops showed that functional and protein-binding information became accessible within the first few loops, whereas structural information was progressively refined. In both architectures, an attention head reused across loops increasingly attended to base-pairing partners and supported pairing-related features (Fig.~\ref{fig:loop}). Together, these findings link the biological properties captured by RiboLoop to the stages of computation at which they become accessible. We release model checkpoints, source code, and an inference implementation to support further investigation.

\section{Results}

\subsection{RiboLoop is a parameter-efficient looped RNA foundation model}

\begin{figure}[p]
  \centering
  \includegraphics[width=0.88\textwidth]{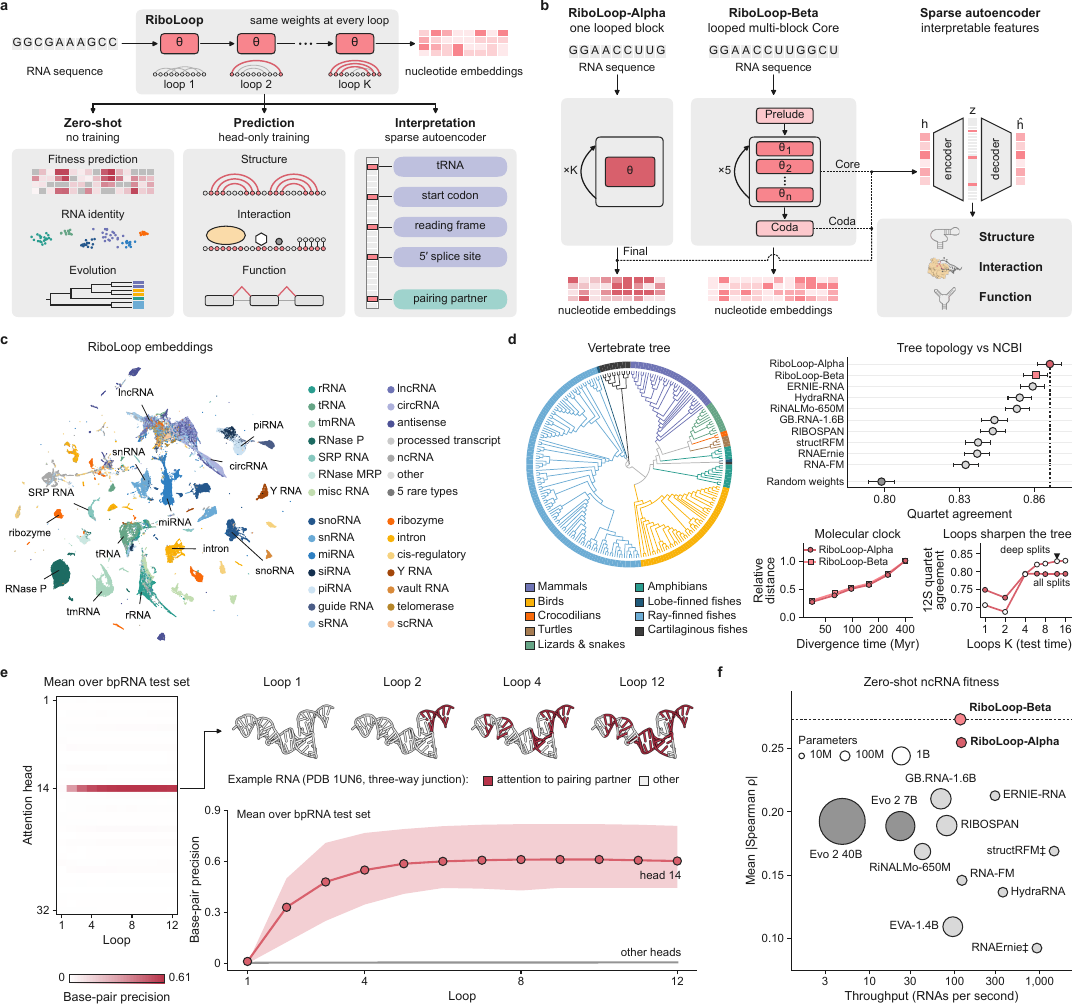}
  \captionsetup{font=footnotesize}
  \caption{\textbf{Overview of RiboLoop and its RNA representations.}
{\bfseries a}, Schematic of RiboLoop, which applies the same Transformer weights $\theta$ at every loop, and of its zero-shot, prediction-head and sparse autoencoder uses.
  {\bfseries b}, Architectures of RiboLoop-Alpha (one shared block applied $K$ times), RiboLoop-Beta (a Core of six blocks looped five times between a Prelude and a Coda) and the sparse autoencoder. $h$, embedding; $z$, features; $\hat{h}$, reconstruction.
  {\bfseries c}, UMAP of RiboLoop-Beta embeddings of 100,000 corpus windows, colored by RNA type.
  {\bfseries d}, Phylogenetic analysis of RiboLoop embeddings of 19 orthologous mitochondrial RNAs from 242 vertebrate test species: neighbor-joining tree (left; ring, NCBI groups), agreement of tree topology with the NCBI taxonomy on 20,000 test quartets, embedding distance against divergence time (molecular clock) and 12S rRNA quartet agreement of RiboLoop-Alpha against the number of loops $K$. Random weights, mean of five randomly initialized RiboLoop-Beta models; error bars, 95\% bootstrap intervals.
  {\bfseries e}, Base-pair precision of RiboLoop-Alpha attention heads across loops on 1,304 test RNAs (band, interquartile range), and attention of head 14 on an example RNA.
  {\bfseries f}, Mean $|$Spearman $\rho|$ between fitness scores and measured activity over 31 RNAGym non-coding RNA assays against throughput on one H200 GPU. Marker area, square root of parameter count; $\ddagger$, timed on half-length inputs.
  Dashed lines mark the better RiboLoop model. UMAP, uniform manifold approximation and projection.}
  \label{fig:overview}
\end{figure}

RiboLoop encodes an RNA sequence by repeatedly applying shared Transformer blocks, increasing computational depth without adding parameters (Fig.~\ref{fig:overview}a,b and Supplementary Fig.~\ref{SI-fig:architecture}). We implemented two variants of this design. RiboLoop-Alpha applies a single shared Transformer block $K$ times. Learned gates scale the updates and the resulting representation according to each loop's relative position, allowing the same weights to be used across different values of $K$ (see Methods). The encoder has 95.3 million parameters and uses $K = 12$ by default (Supplementary Table~\ref{SI-tab:models}).
RiboLoop-Beta processes each RNA sequence through an input block (Prelude), followed by five passes through the same group of six Transformer blocks (Core) and a final output block (Coda).
The encoder thus uses eight distinct blocks (156.8 million parameters) for a total of 32 block applications per forward pass. Both models return one embedding per nucleotide, its representation after the last block: a vector of numbers computed from the whole sequence. We compared them with eight existing RNA foundation models, referred to as benchmark models (see Methods). The pretrained encoders of all models were kept frozen throughout the downstream analyses.
In the zero-shot analyses, we directly compared embeddings or the probabilities assigned to the nucleotides. In the supervised tasks, we trained only a small task-specific head to assess which biological properties can be predicted from the frozen embeddings.

Both models were pretrained on a curated corpus of 47.65 million non-coding RNA sequences comprising 32.11 billion nucleotides, using a masked-nucleotide objective in which randomly selected nucleotides are hidden and predicted from the rest of the sequence (Supplementary Fig.~\ref{SI-fig:corpus}; Methods).

To examine whether RiboLoop embeddings distinguish RNA types, we used the frozen RiboLoop-Beta model to encode 100,000 RNA sequence windows from the pretraining corpus, each comprising up to 1,022 consecutive nucleotides. We averaged the nucleotide embeddings within each window, projected the resulting vectors into two dimensions using uniform manifold approximation and projection (UMAP)\cite{umap}, and colored the map by annotated RNA type (Fig.~\ref{fig:overview}c and Methods). Several RNA types, including tRNAs, rRNAs and miRNAs, formed distinct clusters, suggesting that information about RNA type emerges through masked-nucleotide pretraining without explicit supervision on RNA identity.

RiboLoop embeddings also capture evolutionary relationships between species.
We analysed 19 types of mitochondrial RNA
(12S rRNA and 18 tRNAs) across 4,998 vertebrate species and tested whether species that are more closely related in evolution are also closer in the embedding space.
For each of 20,000 sets of four species, we compared the grouping inferred from their embedding distances with that defined by the NCBI taxonomy\cite{ncbitaxonomy} (see Methods).
RiboLoop-Alpha recovered 86.6\% of these groupings correctly (compared with 33.3\% expected by random grouping), the highest among the RNA foundation models tested, followed by RiboLoop-Beta (86.1\%) and ERNIE-RNA (85.9\%).
An untrained RiboLoop-Beta with randomly initialized weights achieved 79.9\% (Fig.~\ref{fig:overview}d and Supplementary  Table~\ref{SI-tab:phylo}).
RNA embeddings also became more dissimilar as the time since two species diverged increased \cite{timetree} (Fig.~\ref{fig:overview}d), with a mean Spearman correlation of 0.735 for RiboLoop-Alpha, compared with 0.617 for RiboLoop-Beta with random weights.
Notably, increasing the number of loops improved the recovery of broader evolutionary relationships.
For 12S rRNA, agreement with the taxonomy for evolutionary divisions above the class level increased from 79.3\% with four loops to 83.1\% with 16 loops, whereas overall agreement remained at 79.4\% (Fig.~\ref{fig:overview}d).

We further explored the mechanism of iterative refinement by tracing how attention to RNA base pairs changed across loops. Because RiboLoop-Alpha reuses the same Transformer block at each loop, we could follow individual attention heads throughout a single forward pass. Using 400 bpRNA training sequences, we selected head 14 from the 32 attention heads because it had the largest regression coefficient for predicting known base pairs at 11 of the 12 loops (see Methods). On 1,304 bpRNA test sequences, its mean base-pair precision rose from 0.01 after the first loop to 0.60 by the sixth, whereas no other head exceeded 0.02 (Fig.~\ref{fig:overview}e and Fig.~\ref{fig:loop}d--f). AlphaFold2 also uses iterative refinement, recycling features derived from its predicted three-dimensional structure alongside its internal representations\cite{alphafold2}. In RiboLoop, however, each loop updates only the hidden representations derived from the RNA sequence (Fig.~\ref{fig:loop}a--c), a process akin to latent reasoning in looped language models\cite{recurrentdepth,latentthoughts}. Despite pretraining without structural supervision, head 14 assigned progressively greater attention weights to base-pairing partners across loops. Thus, RiboLoop repeatedly integrates information across nucleotide positions to update embeddings that capture diverse RNA features. More analyses can be found in Fig.~\ref{fig:loop}.

This iterative refinement increases computational depth without adding parameters. To assess how this design performs in practice, we compared the accuracy and throughput of zero-shot RNA variant scoring across 13 models (Fig.~\ref{fig:overview}f; Methods). Each model scored RNA variants without training on activity measurements.
For the masked language models (both RiboLoop variants and the eight benchmark models), we summed mutant-to-wildtype log-likelihood ratios across masked mutation sites. For the autoregressive models (EVA-1.4B-CLM\cite{eva} and both Evo~2 models\cite{evo2}), we used the mean per-nucleotide log-likelihood of each variant sequence.
We calculated the absolute Spearman correlation ($|\rho|$) between predicted scores and measured activity within each of 31 non-coding RNA assays from RNAGym\cite{rnagym} and averaged the correlations across assays. RiboLoop-Alpha and RiboLoop-Beta achieved the two highest mean correlations (0.255 and 0.273, respectively) and processed 120 and 117 RNAs per second, respectively, on a single H200 GPU at batch size 16. RiboLoop-Beta outperformed every larger model on both measures. Among those larger models, GB.RNA-1.6B achieved the highest mean correlation (0.210 at 69 RNAs per second), and EVA-1.4B-CLM had the highest throughput (0.109 at 95 RNAs per second). Evo~2 (7B) and Evo~2 (40B) achieved mean correlations of 0.189 and 0.192 at 23 and 4.8 RNAs per second, respectively, with the 40B model having approximately 260 times as many parameters as RiboLoop-Beta. Models with higher throughput than RiboLoop (122--1,484 RNAs per second) had lower mean correlations (0.093--0.213). Figure~\ref{fig:benchmarks}b shows the assay-level scores and their mean for each model, and detailed results are provided in Supplementary Table~\ref{SI-tab:fitness}.

Taken together, these results suggest that RiboLoop can capture diverse biological signals from RNA sequences through iterative refinement of its representations.

\subsection{RiboLoop captures information about RNA function, structure, and interactions}
\begin{figure}[p]
  \centering
  \includegraphics[width=0.95\textwidth]{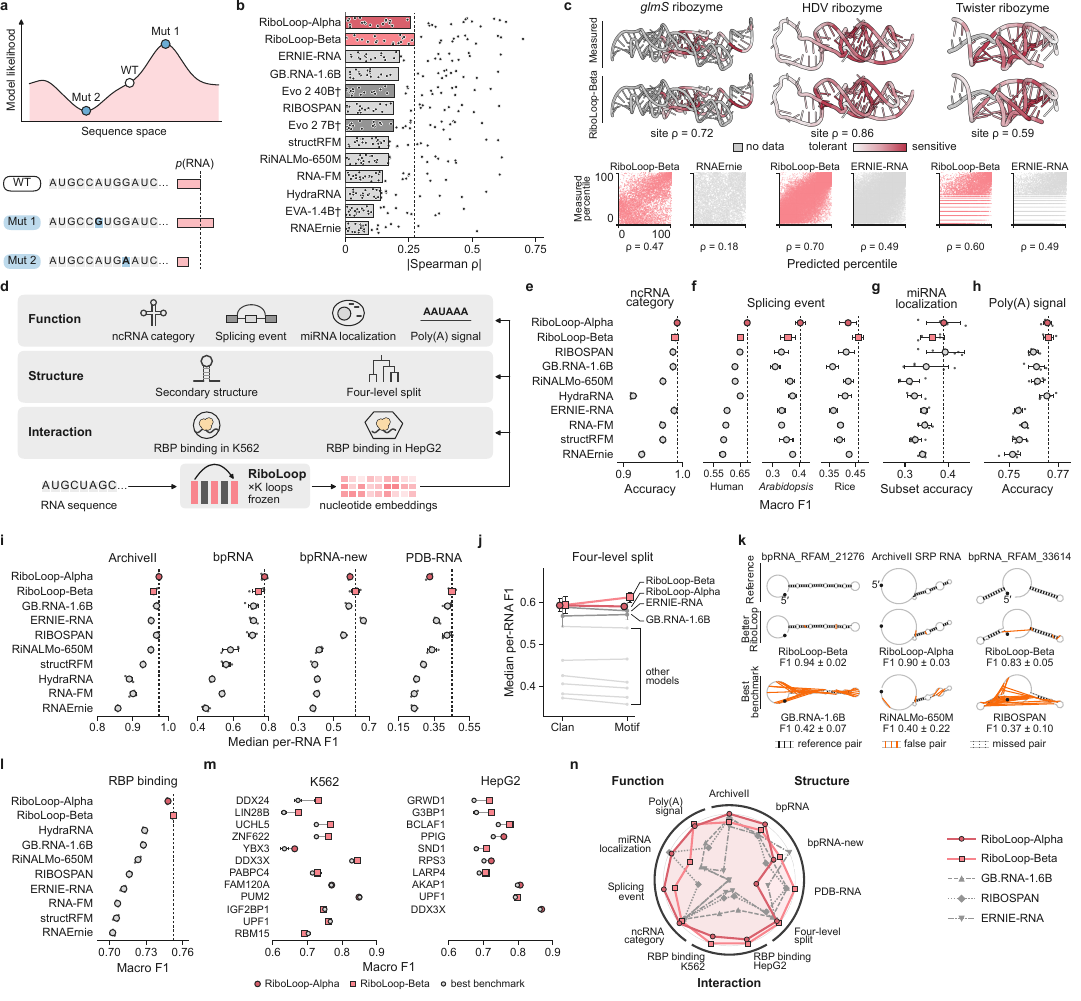}
  \captionsetup{font=footnotesize}
  \caption{\textbf{Performance of RiboLoop in predicting RNA fitness, function, secondary structure and protein binding.}
{\bfseries a}, Schematic of zero-shot fitness prediction. WT, wild type; Mut, mutant.
  {\bfseries b}, Mean $|$Spearman $\rho|$ between fitness scores and measured activity over 31 RNAGym ncRNA assays; points, individual assays. $\dagger$, scored by sequence log-likelihood.
  {\bfseries c}, Measured and RiboLoop-Beta-predicted mutational sensitivity along three ribozymes (top), and variant percentile ranks of RiboLoop-Beta and the best benchmark model of each assay (bottom). $\rho$, Spearman correlation.
  {\bfseries d}, Schematic of the supervised tasks on frozen embeddings. $K$, number of loops.
  {\bfseries e}--{\bfseries h}, Prediction of ncRNA category ({\bfseries e}), splicing event in three species after training on human ({\bfseries f}), miRNA localization ({\bfseries g}) and poly(A) signal ({\bfseries h}).
  {\bfseries i},{\bfseries j}, Median per-RNA F1 of secondary structure prediction on four standard test sets ({\bfseries i}) and on the clan and motif levels of the four-level split (4,577 test RNAs; {\bfseries j}).
  {\bfseries k}, Reference structures and predictions of the better RiboLoop model and the best benchmark model for three test RNAs (per-RNA F1, mean $\pm$ s.d.).
  {\bfseries l},{\bfseries m}, Macro F1 of RBP binding prediction over 22 binary RNA-Scope data sets in K562 and HepG2 cells ({\bfseries l}) and per data set ({\bfseries m}).
  {\bfseries n}, Summary of the eleven supervised comparisons, min--max scaled over ten models (three benchmark models shown).
  In {\bfseries e}--{\bfseries m}, data are presented as mean $\pm$ s.d. over five training seeds; dots, individual seeds. Dashed lines mark the better RiboLoop model. HDV, hepatitis delta virus; miRNA, microRNA; ncRNA, non-coding RNA; poly(A), polyadenylation; RBP, RNA-binding protein; SRP, signal recognition particle.}
  \label{fig:benchmarks}
\end{figure}

Given the biological signals captured by RiboLoop during pretraining, we next evaluated its predictive performance across three public benchmarks spanning RNA function, structure, and interactions (Fig.~\ref{fig:benchmarks}).

For zero-shot fitness prediction, we used RNAGym\cite{rnagym} to assess how well model scores correlate with the experimentally measured activities of RNA variants. For RNA function and RNA--protein binding, we used the supervised tasks in RNA-Scope\cite{rnascope}. For RNA secondary structure prediction, we used the benchmark of Zablocki et al.\cite{rnallmfolding}, which comprises four datasets of RNAs with known base pairs.

We first examined whether the overall ranking in Fig.~\ref{fig:overview}f held across individual assays (Fig.~\ref{fig:benchmarks}b). Among the 13 models of Fig.~\ref{fig:benchmarks}b, RiboLoop-Beta ranked first in 8 of the 31 assays and no other model in more than 4 (Supplementary Data~\ref{SI-data:fitness}). Its mean $|\rho|$ across all 31 assays was significantly higher than that of each of the 11 external models (paired bootstrap across assays, all Holm-adjusted $P < 0.01$, see Methods).
To examine whether this variant-level agreement was also evident at individual nucleotide positions, we analyzed three ribozymes for which the activity profiles could be mapped onto experimental structures: \textit{glmS}, hepatitis delta virus (HDV), and twister. For each nucleotide position, we identified all variants carrying a mutation at that position and calculated their mean measured activity and mean RiboLoop-Beta fitness score.
For each ribozyme, we mapped the two sets of position-specific means onto the corresponding structure and calculated the Spearman correlation between them across nucleotide positions (Fig.~\ref{fig:benchmarks}c, top). At the variant level, RiboLoop-Beta fitness scores showed a higher Spearman correlation with measured activity than did the scores of the best-performing baseline in each of the three assays (Fig.~\ref{fig:benchmarks}c, bottom).

To ensure a fair comparison of the pretrained representations on supervised tasks, we kept all foundation models frozen and trained a separate task-specific predictor on the embeddings from each model (RiboLoop-Alpha, RiboLoop-Beta, and eight benchmark models). For each task, we used the same predictor architecture and training settings across models (Fig.~\ref{fig:benchmarks}d and Supplementary Table~\ref{SI-tab:models}; Methods). We report performance as the mean $\pm$ s.d. across five fixed training seeds.

Across four RNA function tasks in RNA-Scope\cite{rnascope}, RiboLoop achieved the highest mean scores for non-coding RNA classification and for splicing-event classification in each of three species.
Its performance was comparable to that of the strongest benchmark models for microRNA localization and human polyadenylation-signal prediction (Fig.~\ref{fig:benchmarks}e--h).
RiboLoop-Alpha classified non-coding RNAs into 13 functional categories with an accuracy of 0.991 (s.d. below 0.001), compared with $0.985\pm0.001$ for ERNIE-RNA, the strongest benchmark model (Fig.~\ref{fig:benchmarks}e).
In splicing-event classification, predictors trained on human RNAs were tested on human, \textit{Arabidopsis} and rice sequences, and a RiboLoop model achieved the highest macro F1 in each species: $0.677\pm0.005$ in human (RiboLoop-Alpha), $0.404\pm0.020$ in \textit{Arabidopsis} (RiboLoop-Alpha) and $0.461\pm0.021$ in rice (RiboLoop-Beta), compared with $0.651\pm0.005$ for HydraRNA\cite{hydrarna} in human and $0.375\pm0.005$ and $0.425\pm0.005$ for RNAErnie\cite{rnaernie} in \textit{Arabidopsis} and rice, the strongest benchmark models (Fig.~\ref{fig:benchmarks}f).
RiboLoop was comparable to the strongest benchmark models on microRNA localization ($0.390\pm0.040$ subset accuracy for RiboLoop-Alpha and $0.393\pm0.044$ for RIBOSPAN\cite{ribospan}) and on human polyadenylation-signal prediction ($0.766\pm0.002$ accuracy for both RiboLoop models and $0.765\pm0.003$ for HydraRNA; Fig.~\ref{fig:benchmarks}g,h).

Across the additional RNA-Scope tasks, RiboLoop was competitive with benchmark models on mRNA localization, human coding potential prediction, guide RNA efficiency and ribosome loading. For splice acceptor site prediction, RiboLoop achieved the highest mean accuracy in each of the three species tested. Detailed results are provided in Supplementary Figs.~\ref{SI-fig:scope-function} and~\ref{SI-fig:scope-species} and Supplementary Data~\ref{SI-data:benchmarks}.

To evaluate RNA secondary structure prediction, we trained a convolutional predictor on pairwise nucleotide representations to identify base pairs and assessed the exact recovery of reference pairs using the median per-RNA F1 score on the four standard test sets of Zablocki et al.\cite{rnallmfolding} (see Methods). RiboLoop-Alpha ranked first on ArchiveII\cite{archiveii} ($0.974\pm0.002$) and bpRNA\cite{bprna} ($0.777\pm0.016$), and RiboLoop-Beta ranked first on PDB-RNA ($0.451\pm0.017$) and second on bpRNA-new ($0.623\pm0.022$) (Fig.~\ref{fig:benchmarks}i). To test whether this performance extended to RNA families unseen during predictor training, we pooled the four datasets and evaluated the clan and motif levels of our four-level split. At the clan level, RNAs linked by sequence similarity, a shared Rfam family or membership in the same Rfam clan\cite{rfam} were kept in the same partition. At the motif level, we retained the same 4,577 test RNAs and additionally excluded RNAs carrying selected RNA 3D Motif Atlas groups\cite{motifatlas} from training and validation. Both RiboLoop models performed comparably to the strongest benchmark at the clan level, and RiboLoop-Beta achieved the highest median per-RNA F1 at the motif level ($0.612\pm0.012$) (Fig.~\ref{fig:benchmarks}j, Supplementary Fig.~\ref{SI-fig:folding} and Supplementary Data~\ref{SI-data:benchmarks}). In three examples from bpRNA and ArchiveII, RiboLoop recovered most reference base pairs while predicting few false pairs (Fig.~\ref{fig:benchmarks}k). Together, these results show that RiboLoop supports generalizable RNA secondary structure prediction from sequence alone.

Finally, we evaluated RNA--protein binding prediction on 22 binary binding datasets from RNA-Scope\cite{rnascope}. Each dataset tests whether RNA sequences bind a specific protein in K562 cells (12 datasets) or HepG2 cells (10 datasets). Across these datasets, RiboLoop-Alpha and RiboLoop-Beta achieved the two highest mean macro F1 scores ($0.748\pm0.001$ and $0.752\pm0.001$, respectively), compared with $0.729\pm0.001$ for HydraRNA, the strongest benchmark model (Fig.~\ref{fig:benchmarks}l, Supplementary Fig.~\ref{SI-fig:scope-structure-interaction}i and Supplementary Data~\ref{SI-data:benchmarks}). RiboLoop-Alpha scored higher than all eight benchmark models on 18 of the 22 datasets, and RiboLoop-Beta did so on 17 (Fig.~\ref{fig:benchmarks}m, Supplementary Fig.~\ref{SI-fig:scope-binding} and Supplementary Data~\ref{SI-data:benchmarks}).
Across two binding affinity and three systematic binding tasks in RNA-Scope, RiboLoop-Alpha achieved the highest macro F1 on the TARDBP systematic binding task, while the RiboLoop models generally performed comparably to the strongest baselines on the remaining datasets (Supplementary Fig.~\ref{SI-fig:scope-structure-interaction}g,h,j--l and Supplementary Data~\ref{SI-data:benchmarks}).

Together, these results show that RiboLoop learns representations that support prediction of RNA function, secondary structure, and protein binding. In zero-shot fitness prediction, the two RiboLoop models achieved the two highest mean absolute Spearman correlations with measured activity across the 31 non-coding RNA assays. Fig.~\ref{fig:benchmarks}n summarizes performance across the main supervised tasks. One of the two RiboLoop models ranked first in nine of the eleven comparisons. Each ranked among the top three in ten comparisons, whereas no benchmark model did so in more than four. Predictors trained on RiboLoop representations also generalized across species for splicing-event classification and to previously unseen RNA families for secondary structure prediction.

\subsection{RiboLoop captures RNA interaction features across diverse molecular partners}
\begin{figure}[p]
  \centering
  \includegraphics[width=0.88\textwidth]{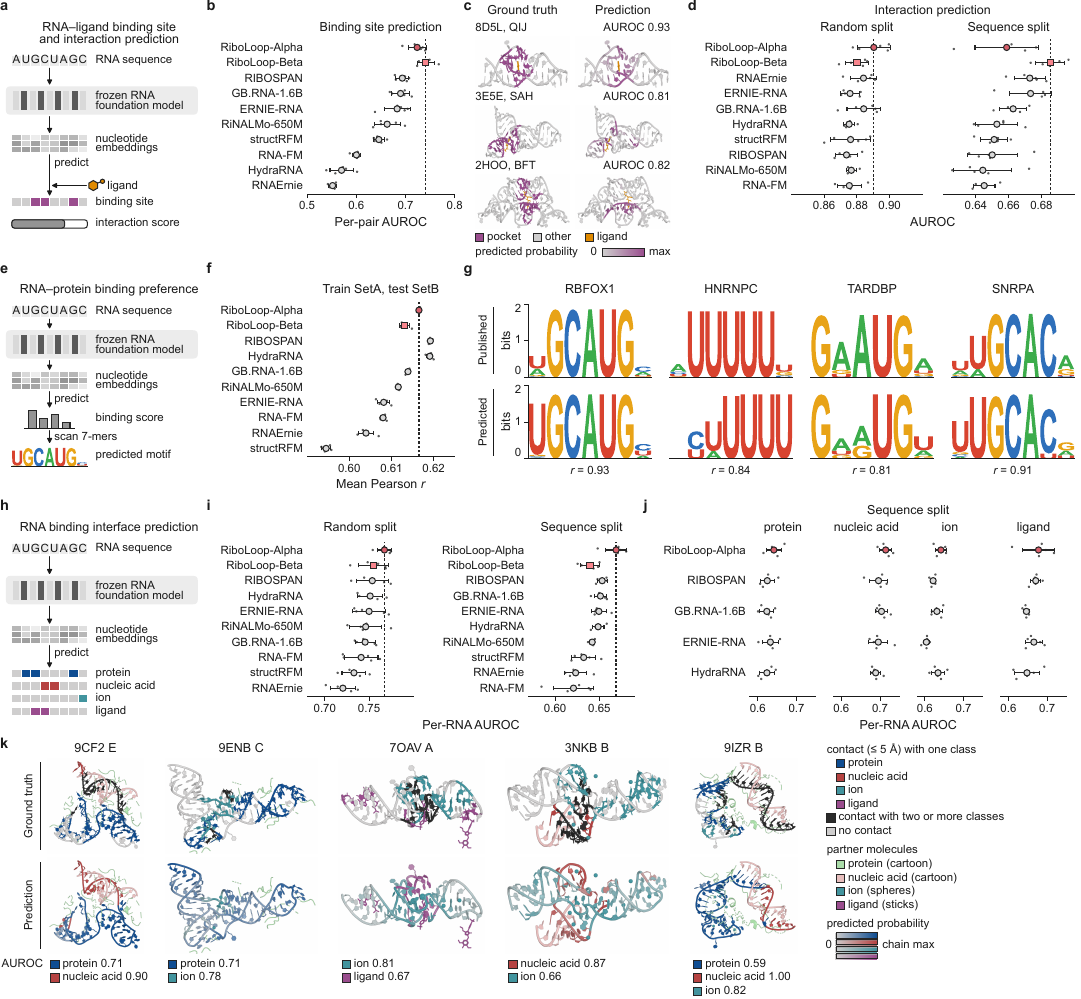}
  \captionsetup{font=footnotesize}
  \caption{\textbf{Prediction of RNA interactions with ligands, proteins, nucleic acids and ions.}
{\bfseries a}, Schematic of RNA--ligand binding site and interaction prediction.
  {\bfseries b}, Mean per-pair AUROC of binding site prediction on the sequence + ligand split (87 test pairs).
  {\bfseries c}, Ground-truth (left) and RiboLoop-Alpha-predicted (right) binding pockets for three test pairs.
  {\bfseries d}, AUROC of interaction prediction with the binding-score model of SMARTBind (binders against decoy ligands) in five-fold cross-validation on random (left) and sequence (right) splits.
  {\bfseries e}, Schematic of RNA--protein binding preference prediction.
  {\bfseries f}, Mean Pearson correlation between predicted and measured binding scores across 420 RNAcompete experiments (trained on SetA, tested on SetB).
  {\bfseries g}, Published (top) and RiboLoop-Alpha-predicted (bottom) binding motifs of four RNA-binding proteins. $r$, mean column Pearson correlation.
  {\bfseries h}, Schematic of RNA binding interface prediction.
  {\bfseries i}, Mean per-RNA AUROC across four molecular partner classes on the random (left) and sequence (right) splits.
  {\bfseries j}, Per-class AUROC on the sequence split for RiboLoop-Alpha and the four best benchmark models.
  {\bfseries k}, Ground-truth (top) and RiboLoop-Alpha-predicted (bottom) interfaces for five test RNA chains. Partner molecules are drawn for orientation only; each partner class is shown separately in Supplementary Fig.~\ref{SI-fig:multiclass}.
  In {\bfseries b}, {\bfseries d}, {\bfseries f}, {\bfseries i} and {\bfseries j}, data are presented as mean $\pm$ s.d. over five training seeds; small dots, individual seeds. Dashed lines mark the higher-scoring RiboLoop model. Results for the two smaller RiboLoop variants are in Supplementary Figs.~\ref{SI-fig:ligprot} and~\ref{SI-fig:interface}. AUROC, area under the receiver operating characteristic curve.}
  \label{fig:interact}
\end{figure}

The RNA-Scope\cite{rnascope} binding tasks assessed whether an RNA sequence binds a given protein.
To further examine how RiboLoop represents interactions with different molecular partners, we evaluated three tasks: RNA--ligand binding and interaction prediction, RNA--protein binding preference prediction, and RNA binding interface prediction. The third task jointly predicts nucleotide-level contacts with proteins, nucleic acids, ions and ligands using only RNA nucleotide-level embeddings. For all three tasks, we froze the RNA encoders and trained a small task-specific prediction head on the precomputed nucleotide-level embeddings (Fig.~\ref{fig:interact}a,e,h), using datasets constructed from publicly available structural and binding data (see Methods). Within each task, all models used the same prediction head architecture and training hyperparameters. Detailed results are provided in Supplementary Table~\ref{SI-tab:results}.

For RNA--ligand binding site prediction, we curated a subset of 435 RNA--ligand pairs from HARIBOSS~\cite{hariboss} in which the ligand interacts with a single RNA chain. The prediction head combines nucleotide-level RNA embeddings with a Morgan fingerprint of the ligand to identify ligand-binding nucleotides. We partitioned the pairs into training, validation, and test sets with no shared ligands and no test RNA matching a training or validation sequence at $\geq 30\%$ identity and $\geq 80\%$ coverage of both sequences (see Methods). On this sequence + ligand split, RiboLoop-Beta and RiboLoop-Alpha achieved mean per-pair AUROCs of $0.741\pm0.018$ and $0.724\pm0.019$ (mean $\pm$ s.d.), respectively. Both outperformed all eight benchmark models, of which RIBOSPAN had the highest mean AUROC ($0.694\pm0.013$; Fig.~\ref{fig:interact}b). In additional evaluations, RiboLoop-Alpha ranked first on the ligand split, and RiboLoop-Beta outperformed all eight benchmark models on both the ligand and sequence splits (Supplementary Fig.~\ref{SI-fig:ligprot}a). For three selected test pairs, RiboLoop-Alpha identified ligand-binding nucleotides with AUROCs of 0.93, 0.81 and 0.82 (Fig.~\ref{fig:interact}c). None of the three RNAs matched a training or validation sequence under the same sequence-similarity criterion, and each ligand had a Tanimoto similarity below 0.7 to every training and validation ligand. To test whether the RNA representations could also distinguish binding ligands from decoys, we replaced the original RNA encoder in SMARTBind~\cite{smartbind} with each frozen RNA foundation model in turn. Among the encoders tested, RiboLoop-Alpha achieved the highest mean AUROC on the random split and RiboLoop-Beta on the sequence split (Fig.~\ref{fig:interact}d).

We next evaluated frozen RiboLoop representations for RNA--protein binding preference prediction using RNAcompete data~\cite{rnacompete13,rnacompete25}. A prediction head aggregates the nucleotide-level embeddings of each 30--41-nucleotide RNA probe to predict one binding score per probe for each of 420 experiments (see Methods and Fig.~\ref{fig:interact}e). We trained and validated the head on SetA probes and tested it on non-overlapping SetB probes from the same experiments. RiboLoop-Alpha achieved a mean Pearson correlation of 0.617 between predicted and measured binding scores, comparable to the strongest benchmark models, with consistent performance across the two RNAcompete releases (Fig.~\ref{fig:interact}f and Supplementary Fig.~\ref{SI-fig:ligprot}b). To derive binding motifs, we used the trained model to score all possible 7-mers embedded in background RNA sequences and aligned the ten highest-scoring 7-mers for each selected experiment. Without motif supervision, this procedure recovered the published motifs of four RNA-binding proteins, with mean column-wise Pearson correlations of 0.81--0.93 (Fig.~\ref{fig:interact}g). The predicted motifs also agreed with the published motifs for most additional proteins examined (Supplementary Fig.~\ref{SI-fig:ligprot}c). These results indicate that frozen RiboLoop representations support the prediction of binding preferences for unseen RNA probes and the recovery of known binding motifs.

Finally, we evaluated whether frozen RiboLoop representations support the joint prediction of RNA binding interfaces across different molecular partners. We curated 3,187 RNA sequences from 5,099 Protein Data Bank entries~\cite{pdb}, including 2,187 sequences with contacts to multiple partner classes (see Methods and Supplementary Fig.~\ref{SI-fig:intfdata}). Using only nucleotide-level RNA embeddings, a single prediction head estimates whether each nucleotide contacts proteins, nucleic acids, ions or ligands (Fig.~\ref{fig:interact}h). RiboLoop-Alpha achieved the highest mean per-RNA AUROC on both the random split ($0.767\pm0.008$) and the sequence-based split ($0.669\pm0.012$), compared with 0.720--0.754 and 0.621--0.653 for the benchmark models, respectively (Fig.~\ref{fig:interact}i). Although performance decreased for all models when similar RNA sequences were excluded across the training and test sets, RiboLoop-Alpha retained its advantage and achieved the highest mean AUROC for each of the four partner classes on the sequence-based split (Fig.~\ref{fig:interact}j). Additional analyses supported its strong performance across partner classes, with variation across RNA sequence lengths (Supplementary Fig.~\ref{SI-fig:interface}a--c). We selected five test RNA chains that contact two or three molecular partner classes and have no similar or near-identical sequences in the corresponding training or validation sets, according to the sequence-screening criteria described in Methods. Three-dimensional visualizations illustrate how RiboLoop-Alpha distinguishes nucleotide-level contact patterns for different partner classes within the same RNA (Fig.~\ref{fig:interact}k; each partner class is shown separately in Supplementary Fig.~\ref{SI-fig:multiclass}). Additional examples show interface predictions for RNAs contacting a single partner class (Supplementary Fig.~\ref{SI-fig:interface}d).

Taken together, these results suggest that frozen RiboLoop representations capture information that task-specific prediction heads can use to predict RNA interactions across diverse molecular partners.

\subsection{Sparse autoencoders reveal interpretable features in RiboLoop representations}

\begin{figure}[p]
  \centering
  \includegraphics[width=0.88\textwidth]{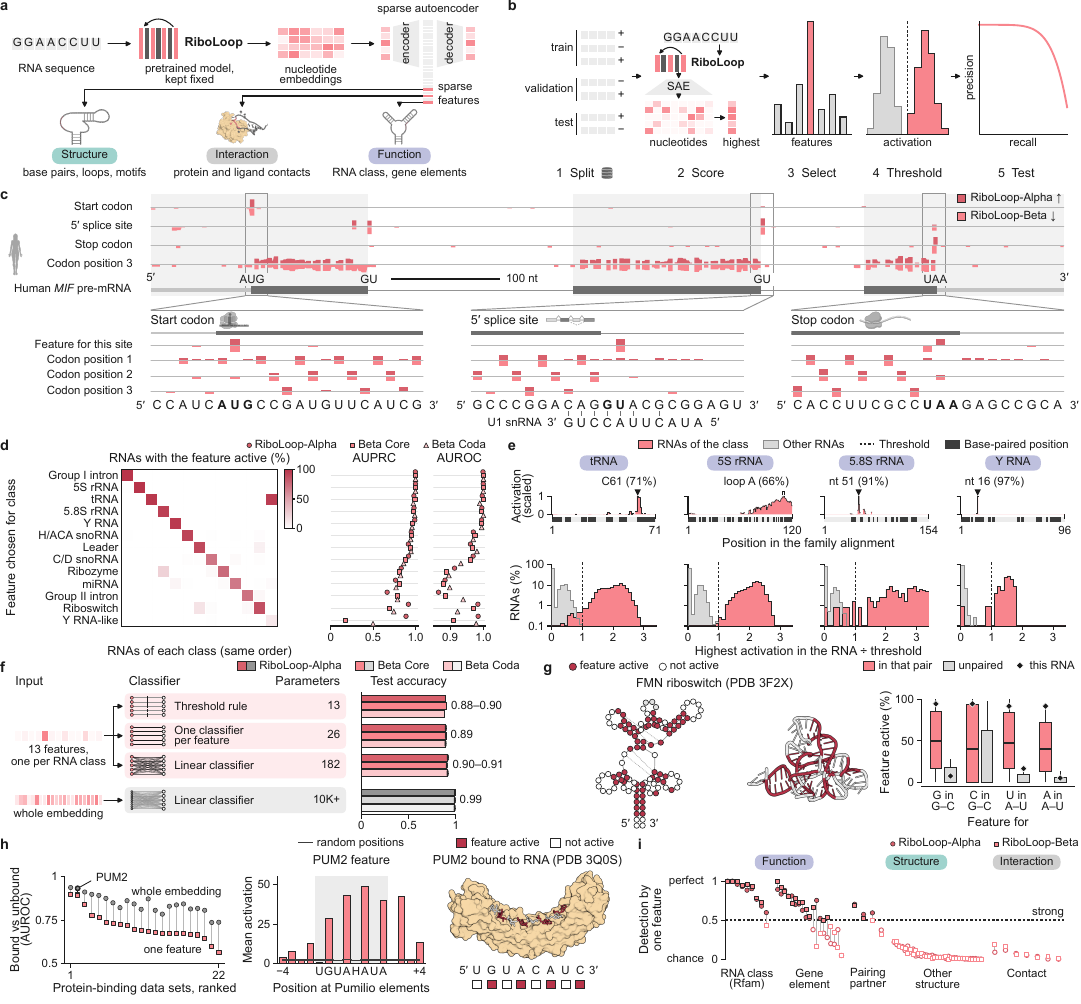}
  \captionsetup{font=footnotesize}
  \caption{\textbf{Interpretable RiboLoop features identified by sparse autoencoders.}
{\bfseries a}, Sparse autoencoders (SAEs) on the final embedding of RiboLoop-Alpha and on RiboLoop-Beta after its last Core loop (Beta Core) and at its Coda (Beta Coda).
  {\bfseries b}, Workflow for selecting and testing one feature per concept and SAE.
  {\bfseries c}, Start codon, 5$'$ splice site, stop codon and codon position features along the human \textit{MIF} pre-mRNA. Gray bands, exons; dark bar, coding sequence.
  {\bfseries d}, Activity of the Beta Core features chosen for each RNA class on 13,646 test RNAs (left), and their test AUPRC and AUROC for each SAE (right).
  {\bfseries e}, Mean activation of four Beta Core RNA-class features along the Rfam alignment (top; triangles, most frequent peak), and highest activation per test RNA relative to the threshold (bottom).
  {\bfseries f}, Test accuracy of classifiers of the 13 RNA classes built on the class features or on the whole embedding (gray); means of five seeds.
  {\bfseries g}, Four Beta Coda pairing-partner features, one per base of a G--C or A--U pair, on an FMN riboswitch (left), and the share of bases in each pair, or unpaired, with the feature active per test RNA (right; 237--385 RNAs per box). Boxes, median and quartiles; whiskers, 10th--90th percentiles.
  {\bfseries h}, Test AUROC of one feature and of a linear classifier on the whole embedding across protein-binding data sets (left); the PUM2 feature at 248 Pumilio elements in test RNAs (middle; H, A, C or U) and on a \textit{MAPK1} mRNA element bound by PUM2 (right).
  {\bfseries i}, Normalized test gain (AUPRC rescaled from chance to perfect) of one feature for each of 72 concepts; filled, strong ($\geq$0.5).
  AUPRC, area under the precision--recall curve; AUROC, area under the receiver operating characteristic curve; FMN, flavin mononucleotide; miRNA, microRNA; nt, nucleotides; snoRNA, small nucleolar RNA; snRNA, small nuclear RNA.}
  \label{fig:sae}
\end{figure}

Given the strong performance of RiboLoop embeddings across diverse prediction tasks, we further explored the range of biological information encoded in these representations. We used sparse autoencoders (SAEs)\cite{sae} to decompose each nucleotide embedding into a sparse combination of learned features, with only 64 of tens of thousands of features active at each nucleotide (Fig.~\ref{fig:sae}a). We trained separate SAEs on the final embeddings of RiboLoop-Alpha and on RiboLoop-Beta embeddings from two stages, after the final Core loop and after the Coda (see Methods).
We evaluated the resulting features against the 13 ncRNA classes in RNA-Scope\cite{rnascope} and a set of 72 binary annotations of RNA structure, interactions and function that we assembled from experimental structures (RNA chains of the Protein Data Bank\cite{pdb} in the representative sets of the BGSU RNA 3D Hub\cite{bgsunr}, annotated with FR3D\cite{fr3d}, bpRNA\cite{bprna} and the RNA 3D Motif Atlas\cite{motifatlas}), genome annotations (GENCODE\cite{gencode} with MANE Select\cite{mane}, RefSeq\cite{refseq} and GtRNAdb\cite{gtrnadb}) and Rfam\cite{rfam} seed sequences (Supplementary Data~\ref{SI-data:concepts} and Methods). For each class or annotation, we selected one feature per SAE using training and validation data and evaluated its predictive performance on held-out test data (Fig.~\ref{fig:sae}b). Individual features marked gene elements at nucleotide resolution and distinguished RNA classes (Fig.~\ref{fig:sae}c--f). We also identified individual features associated with base pairing and RNA--protein binding preferences (Fig.~\ref{fig:sae}g,h). Overall, we found that individual features captured functional properties more frequently than structural or interaction properties across the 72 annotations examined (Fig.~\ref{fig:sae}i).

Individual features captured gene elements at nucleotide resolution. On held-out human chromosomes, RiboLoop-Beta features distinguished the three codon positions with test AUPRCs of 0.81--0.82 and identified stop codons and 5$'$ splice sites with AUPRCs of 0.78 and 0.92, respectively (Fig.~\ref{fig:sae}c; Supplementary Fig.~\ref{SI-fig:sae-loops}). A feature selected for its association with ribosome load in 5$'$ untranslated region reporters also identified start codons, matching the performance obtained by selecting a feature directly for start-codon detection (AUPRC of 0.87). In the pre-mRNA of \textit{MIF}, individual features marked the annotated start codon, 5$'$ splice sites and stop codon, and tracked the reading frame across all three exons (Fig.~\ref{fig:sae}c). These coding-related features were identified despite pretraining on ncRNAs, although 9.9\% of the pretraining sequences were circular RNAs, which consist predominantly of back-spliced exons \cite{circrnareview}.

At the sequence level, a single SAE feature selected for each ncRNA class could distinguish members of that class from other RNAs. For each class, we scored each test RNA by the maximum activation of its selected feature across all nucleotide positions.
Across the 13 classes, which accounted for 0.3\% to 11\% of the test RNAs each, the median area under the precision--recall curve (AUPRC) was 0.92 for RiboLoop-Alpha and 0.94 for both RiboLoop-Beta SAEs (Fig.~\ref{fig:sae}d). Most features were preferentially active in their respective classes. The tRNA feature of the RiboLoop-Beta Core SAE also exceeded its activation threshold in 95\% of bacterial Y RNA-like sequences, consistent with their known mimicry of tRNA\cite{bacterialyrna}. We then examined where these class-associated features reached their peak activation. For four classes corresponding to individual Rfam families, the selected Core features peaked at characteristic positions or loops in the family alignments in 66--97\% of test RNAs, depending on the family (Fig.~\ref{fig:sae}e). Classifiers that read only the 13 selected class features, one SAE feature per ncRNA class, achieved 13-class test accuracies of 0.88--0.91 with 13 to 182 parameters (a threshold rule, 13; one-against-the-rest logistic regressions, 26; a multinomial logistic regression, 182), compared with 0.99 for a multinomial logistic regression on the whole embedding, averaged over nucleotides, with more than 10,000 parameters (Fig.~\ref{fig:sae}f; Supplementary Note~\ref{SI-note:concepts}). Thus, a small set of interpretable features retained much of the information needed to distinguish RNA classes.

Among structural concepts, all those strongly captured by individual features described the base identity of a nucleotide's pairing partner. In the crystal structure of an FMN riboswitch\cite{fmnriboswitch}, the four pairing-partner features of the RiboLoop-Beta Coda SAE, two of which, those for G--C pairs, are strong, were together active on 57 of the 64 paired and 5 of the 45 unpaired nucleotides (Fig.~\ref{fig:sae}g). Because base-pairing rules constrain partner identity, these features could partly reflect information about the nucleotide's own base. Across test RNAs, however, each feature was active on a median of 40--50\% of the bases in its pair and 0\% of the same bases when unpaired (Fig.~\ref{fig:sae}g); the feature for cytidines was the least specific. Other features were associated with specific structural contexts, including adenosines involved in A--U pairs and positions within GNRA and UNCG hairpin loops (Supplementary Fig.~\ref{SI-fig:sae-structure}a--c).

Across 22 RNA--protein binding data sets, individual RiboLoop-Beta features achieved a median test AUROC of 0.69, compared with 0.84 for a linear classifier on the whole embedding (Fig.~\ref{fig:sae}h) and 0.70 for the best individual embedding dimension (Supplementary Fig.~\ref{SI-fig:sae-structure}d). The feature selected for the protein PUM2 reached 0.89; it responded to runs of alternating U and A, which include the Pumilio recognition element, and was active on four of the eight nucleotides of an element bound by PUM2 in a crystal structure\cite{pumiliostructure} (Fig.~\ref{fig:sae}h).

Overall, single features captured functional concepts more often than structural or interaction concepts (Fig.~\ref{fig:sae}i). For each concept, we rescaled the test AUPRC of its selected feature so that 0 is chance and 1 is perfect (Methods), and called a feature strong at 0.5 or more. In each model, 21 of the 28 functional concepts, such as Rfam RNA classes, start codons and splice sites, had a strong feature. Among the 37 structural concepts, three (RiboLoop-Alpha) and two (RiboLoop-Beta), each describing a nucleotide's pairing partner, had one; none of the seven interaction concepts (contacts with other molecules or ions in 3D structures) did. The two models largely agreed: of the 27 concepts with a strong feature in either model, 20 had one in both. Because the whole embedding supports accurate prediction of structure and binding (Figs.~\ref{fig:benchmarks}, \ref{fig:interact} and~\ref{fig:sae}h), structural and interaction information is present but rarely captured by a single feature. This contrast prompted us to examine how functional and structural information develop across successive loops of the model's computation.

\subsection{RiboLoop progressively refines RNA structural representations through looping}

\begin{figure}[p]
  \centering
  \includegraphics[width=0.88\textwidth]{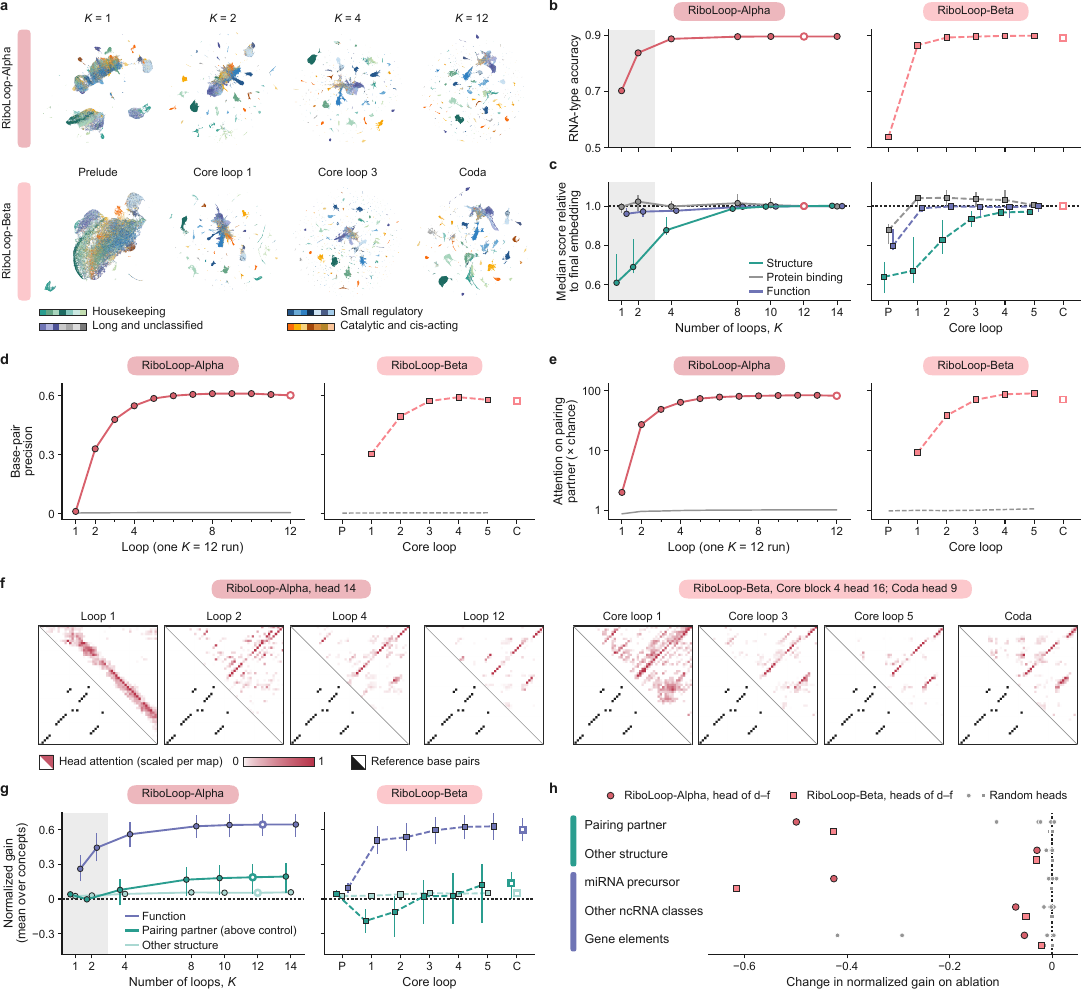}
  \captionsetup{font=footnotesize}
  \caption{\textbf{Functional and structural information across loops.}
{\bfseries a}, UMAP of the 100,000 windows of Fig.~\ref{fig:overview}c for RiboLoop-Alpha with $K$ loops and RiboLoop-Beta after its Prelude (P), Core loops and Coda (C).
  {\bfseries b}, RNA-type accuracy of a 10-nearest-neighbor vote.
  {\bfseries c}, Median score of the structure, protein-binding and function readouts of Fig.~\ref{fig:benchmarks}, relative to the final embedding; bars, interquartile range.
  {\bfseries d},{\bfseries e}, Base-pair precision ({\bfseries d}) and attention to each nucleotide's pairing partner relative to chance ({\bfseries e}) of head 14 of RiboLoop-Alpha and head 16 of Core block 4 of RiboLoop-Beta (at C, Coda head 9) on bpRNA test RNAs; gray lines, mean of the other heads.
  {\bfseries f}, Attention of the same heads on the twister ribozyme (PDB 4OJI), with reference base pairs.
  {\bfseries g}, Mean normalized test gain (Fig.~\ref{fig:sae}i) of the feature chosen per concept at each step; for pairing partners, gain above a base-only control. Error bars, 95\% bootstrap intervals over concepts.
  {\bfseries h}, Change in normalized gain at the final embedding when the heads of {\bfseries d}--{\bfseries f}, or each of five random heads (gray), are mean-ablated at every loop. Points, means over the concepts of each row; left bars, structure (teal) and function (slate) concepts.
  Steps are loops of RiboLoop-Alpha, or P, Core loops and C of RiboLoop-Beta; shaded, $K$ = 1 and 2, below the main training range of RiboLoop-Alpha. Open symbols, final embedding; dashed lines, RiboLoop-Beta; dotted lines, final level ({\bfseries c}), chance ({\bfseries g}) and no change ({\bfseries h}). miRNA, microRNA; ncRNA, non-coding RNA; PDB, Protein Data Bank; UMAP, uniform manifold approximation and projection.}
  \label{fig:loop}
\end{figure}

Having identified individual features associated with RNA functional concepts, we next asked how repeated application of shared computational components shapes the representation of RNA structure and function. We found that RNA identity, function and protein-binding information became accessible early in the computation, whereas structural information became progressively easier to read out (Fig.~\ref{fig:loop}a--c). In each model variant, an individual attention head increasingly attended to base-pairing partners across successive loops, preceding the emergence of sparse features that captured information about these partners beyond that provided by a nucleotide's own base (Fig.~\ref{fig:loop}d--h).

Different types of biological information became accessible at different stages of computation. We examined representations from separate RiboLoop-Alpha runs with different numbers of loops and from successive computational stages of RiboLoop-Beta (Methods). RNA types separated early: the accuracy of RNA-type prediction by nearest neighbors increased from 0.70 to 0.89 between one and four loops in RiboLoop-Alpha and from 0.54 after the Prelude to 0.86 after the first Core loop in RiboLoop-Beta, approaching their final values (Fig.~\ref{fig:loop}a,b). Similarly, functional and protein-binding readouts already achieved median scores of 97--104\% relative to their final-embedding scores after two loops in RiboLoop-Alpha and after the first Core loop in RiboLoop-Beta. Structural information, by contrast, became progressively more accessible: the median structure score increased from 61\% to 99\% of its final value between one and eight loops in RiboLoop-Alpha, and from 67\% to 94\% between the first and third Core loops in RiboLoop-Beta (Fig.~\ref{fig:loop}c; Supplementary Fig.~\ref{SI-fig:loop-readouts}).

To investigate the computational basis of this structural refinement, we traced individual attention heads across successive loops. Logistic regressions trained to predict base pairs from attention maps consistently assigned the largest weight to the same reused head in each model (head 14 in RiboLoop-Alpha and head 16 of Core block 4 in RiboLoop-Beta), except at the first loop of RiboLoop-Alpha. In a 12-loop run of RiboLoop-Alpha, the base-pair precision of this head increased from 0.01 after the first loop to 0.55 after the fourth and 0.60 from the sixth onwards. In RiboLoop-Beta, precision increased from 0.30 after the first Core loop to 0.57--0.59 after the third to fifth loops (Fig.~\ref{fig:loop}d). Attention to base-pairing partners relative to uniform attention increased from 2-fold to 82-fold in RiboLoop-Alpha and from 9-fold to 90-fold in RiboLoop-Beta (Fig.~\ref{fig:loop}e). In the twister ribozyme, successive applications of the same attention head progressively concentrated attention on paired nucleotides within helices (Fig.~\ref{fig:loop}f).

We next asked whether the refinement of pairing-related attention was reflected in individual sparse features. Consistent with the supervised readouts, individual features captured functional concepts within the first few loops. Among structural concepts, however, only those describing the base identity of a nucleotide's pairing partner were strongly captured by individual features (Fig.~\ref{fig:loop}g; Supplementary Fig.~\ref{SI-fig:sae-loops}). Because base-pairing rules constrain partner identity, we compared these features with a control based solely on the nucleotide's own base. The additional information captured by these features, measured as the gain above this control, emerged later than pairing-related attention. In RiboLoop-Alpha, the excess gain increased from 0.08 at four loops, when the attention head already achieved a precision of 0.54 in the corresponding run, to 0.19 at 12 loops. In RiboLoop-Beta, the excess gain remained at or below 0.03 through the fourth Core loop, despite the attention head approaching its highest precision, before increasing to 0.12 after the fifth loop and 0.14 at the Coda.

To test whether these attention heads contribute to the formation of pairing-related features, we replaced their outputs with their mean values across loops, additionally ablating the pairing-related Coda head in RiboLoop-Beta (Methods). This reduced the mean normalized gain of the four pairing-partner features to 0.06 and 0.08 in RiboLoop-Alpha and RiboLoop-Beta, respectively, well below the base-only control of 0.37. Even the best features selected anew after ablation remained below this control (Fig.~\ref{fig:loop}h). Ablation also impaired features associated with microRNA precursors, which are characterized by their hairpin structure, reducing their gain from 0.93 in both models to 0.50 and 0.31, respectively. Other functional features lost only 0.02--0.07 on average, and ablations of five randomly selected heads in each model had substantially smaller effects on the pairing-partner and microRNA-precursor features.

Together, these findings reveal distinct computational trajectories for RNA structure and function. Whereas functional information is accessible early, repeated application of shared attention heads progressively refines attention to base-pairing partners, and pairing-related attention contributes to the emergence of interpretable structural features.

\FloatBarrier

\section{Discussion}
The structural flexibility of RNA poses a challenge to molecular prediction and therapeutic discovery.
Many RNAs populate ensembles of conformations rather than adopting a single stable fold, and transitions between these conformations are central to molecular recognition and riboswitch function\cite{ganserdynamics,mortimer}.
Moreover, messenger RNAs are actively unfolded in cells relative to their conformations in vitro\cite{rouskindms}, and the prediction of three-dimensional structures from sequence remains considerably  less accurate for RNA than for proteins\cite{casp15rna,alphafold3}.
These considerations motivate approaches that can extract biologically informative representations directly from RNA  sequences, without requiring an explicit structural model.
Here we show that RiboLoop, through iterative computation with  shared parameters, learns sequence representations that capture diverse aspects of RNA structure, function and molecular interactions.
Without structural supervision during pretraining,  its frozen representations support base-pair prediction in unseen RNA clans and three-dimensional motifs\cite{rfam,motifatlas}, the identification of ligand-binding pockets and molecular interfaces, and the recovery of RNA-binding protein motifs\cite{rnacompete13,rnacompete25}.
Such representations provide a foundation for sequence-based approaches to RNA discovery and design, particularly when experimentally determined structures are unavailable or a single conformation is insufficient to describe the functional state of an RNA molecule.

The ability to learn such representations need not come at the expense of model size.
By decoupling computational depth from
parameter count, RiboLoop achieves competitive predictive performance with substantially fewer parameters than existing foundation models.
Across the 31 non-coding RNA assays in
RNAGym\cite{rnagym}, RiboLoop-Beta achieved the highest mean correlation with measured activity (0.273), and its smaller variant, 33M-Beta, achieved a correlation of 0.244 with only
33.7 million parameters, compared with 0.192 for
Evo~2 (40B)\cite{evo2}, a model with more than a thousand times as many parameters (Fig.~\ref{fig:overview}f).
The learned representations also transfer across biological tasks without fine-tuning the foundation models: at least one of the two RiboLoop architectures ranked first in nine of eleven supervised comparisons, and both ranked among the top three in ten.
These findings suggest that increasing computational depth through weight reuse offers an alternative to increasing parameter count for learning generalizable RNA representations.

Beyond predictive performance, understanding what foundation models learn is particularly relevant to therapeutic applications, in which identifying the molecular determinants of a prediction can inform subsequent experimental investigation.
Sparse autoencoder analysis\cite{sae} revealed individual features associated with RNA classes, reading frames, start codons, splice sites and the nucleotide identity of base-pairing partners.
Some of these features correspond to biological elements relevant to existing therapeutic strategies, including splice sites and their associated regulatory mechanisms, which are targeted by small-molecule splicing modifiers\cite{risdiplam} and antisense oligonucleotides\cite{antisense}.
Interestingly, functional concepts were captured by individual features more frequently than structural and interaction concepts, despite the ability of the underlying representations to support predictions across all three categories.
This distinction suggests that different
types of biological information may be encoded in different ways.
Identifying interpretable features and establishing their contributions to model predictions could therefore provide a means of connecting sequence-based predictions to biologically meaningful hypotheses, and potentially guide the design of RNA
molecules with desired properties.

The iterative architecture of RiboLoop further enables us to examine how these biological representations emerge during computation.
Information about RNA class and function becomes accessible within the first few loops, whereas structural information is progressively refined through repeated computation.
A single reused attention head reached a base-pair
precision of 0.60 by the sixth loop, and structural readouts reached 99\% of their final performance by the eighth loop.
This difference is consistent with the observation that many functional signals are encoded in local sequence patterns, whereas base pairing often requires the integration of information across distant nucleotide positions and the resolution of competing pairing configurations.
Although the emergence of information with depth is not unique to iterative models, the reuse of computational components\cite{albert,utransformer,recurrentdepth,latentthoughts} allows their contributions to be tracked and experimentally perturbed across successive computational steps.
Our interventions support a role for individual attention heads in the progressive formation of pairing-related representations.
Whether such iterative representations capture the conformational heterogeneity of RNA, and whether their interpretable features can be exploited to improve therapeutic design, remain important questions for future investigation.
Together, these findings establish iterative foundation modeling as a framework for both learning RNA representations and investigating how biological information is extracted from sequence.

\section{Acknowledgements}

This work was supported in part by the Mohamed bin Zayed  University of Artificial Intelligence (MBZUAI Startup Fund
to L. H.), the University of Florida (UF Startup Fund, UF Health Cancer Institute Pilot Grant \#CAT-2026-20, and UF-NVIDIA Artificial Intelligence and Complex Computational Research Award to Y. L.), and the National Institutes of Health (R21EB037868 to Y. L.).
A. W. acknowledges support from The Alan Turing Institute and the Leverhulme Trust through CFI.

We used ChatGPT and Claude to suggest edits to improve the clarity, readability and organization of the manuscript.
The authors reviewed these suggestions, revised the manuscript and take full responsibility for its final content.

\section{Declaration of Interests}
The authors have no conflicts to declare.

\section{Methods}
\subsection{Overview of RiboLoop}

RiboLoop is a family of RNA foundation models that repeatedly apply the same Transformer\cite {vaswani} weights to refine the representation of an RNA. Each model returns one embedding per nucleotide of an RNA.

RiboLoop increases computation without adding parameters through more iterative computation via a looping architecture.
RiboLoop-Alpha loops a single Transformer block, and RiboLoop-Beta loops a Core of six blocks between a Prelude and a Coda block (Fig.~\ref{fig:overview}b and Supplementary Fig.~\ref{SI-fig:architecture}; Model architecture). Each architecture was trained at two sizes: the larger models, RiboLoop-Alpha and RiboLoop-Beta, are used in the main text, and the two smaller ones in the Supplementary Information (Supplementary Table~\ref{SI-tab:models}).

All four models were pretrained from scratch by masked-nucleotide modeling on non-coding RNA sequences alone (Pretraining dataset; Pretraining objective) and kept frozen in all downstream analyses: zero-shot analyses used the pretrained models directly, and supervised tasks trained only a small head on the nucleotide embeddings (Downstream tasks and evaluation).

\subsection{Pretraining dataset}
The pretraining corpus was assembled from non-coding RNA (ncRNA) sequences in RNAcentral\cite{rnacentral} (release 27.0; active sequences), Rfam\cite{rfam} (release 15.1; family sequences), Ensembl (release 116) and Ensembl Genomes (release 63)\cite{ensembl}. The two Ensembl resources contributed ncRNA sequences from 33,256 genomes spanning vertebrates, bacteria, fungi, metazoa, plants and protists.

Each source was curated independently. We kept sequences of 16--8,192 nucleotides, required records from the two Ensembl resources to carry one of 36 structured non-coding transcript biotypes and excluded pseudogene-derived records. The 15 IUPAC nucleotide codes were kept and all other symbols replaced with N. The corpus comprised 47,654,777 ncRNA sequences totaling 32.11 billion nucleotides. Each sequence carried the RNA type annotated by its source databases, harmonized to 33 types; for the 1.3\% of sequences whose database records disagreed, the most frequent type was used. To reduce redundancy, we clustered it with MMseqs2\cite{mmseqs} (linear-time clustering\cite{linclust}; identity $\geq 0.7$ and coverage $\geq 0.8$ of both sequences) into 21,000,095 clusters, which served as the sampling index (Pretraining objective). Corpus statistics are given in Supplementary Table~\ref{SI-tab:pretrain}.

Taxonomic groups (Supplementary Fig.~\ref{SI-fig:corpus}) were taken from the NCBI Taxonomy\cite{ncbitaxonomy} identifiers of the source records. Whole clusters were assigned at random to training (98.5\%), validation (0.5\%) and test (1\%) splits. Sequences longer than the 1,022-nucleotide context (21.6\% of the sequences, holding 62.3\% of the nucleotides) were cropped to a window at a uniformly random position each time they were drawn; with the start and end tokens, every input had at most 1,024 tokens.

\subsubsection{Map of RNA types}
For the map of Fig.~\ref{fig:overview}c, we took one window of at most 1,022 nucleotides from each of 100,000 corpus RNAs, covering 32 of the 33 RNA types, including rare ones, with at most 1,500 windows per Rfam family. The RiboLoop-Beta embeddings of each window were averaged over its nucleotides, reduced to 50 dimensions by truncated singular value decomposition, L2-normalized and projected to two dimensions with UMAP\cite{umap} (cosine distance, 15 neighbors, minimum distance 0.1). RNA types only color the map; the five types with fewer than 50 windows share one color.

\subsection{Model architecture}

The vocabulary of 25 tokens is that of RNA-FM\cite{rnafm}: the 15 IUPAC nucleotide codes, a gap symbol, the start, end, padding, unknown and mask tokens, and four unused entries. Sequences are uppercased, T is replaced by U, and a start and an end token are added. For a sequence of $L$ nucleotides, an embedding table maps the $L + 2$ tokens to $E$, one $d$-dimensional vector per token, and the encoder returns $H$ of the same shape, whose rows at the nucleotide positions are the nucleotide embeddings $h_1,\dots,h_L$. Both encoders end in a masked-language-model (MLM) head of the same design: a linear layer, a GELU activation, layer normalization and a decoder whose weights are tied to the token embeddings. The MLM head was used for pretraining and zero-shot scoring; the other analyses used $H$ unless otherwise stated. Supplementary Fig.~\ref{SI-fig:architecture} shows both architectures, Supplementary Tables~\ref{SI-tab:models} and~\ref{SI-tab:pretrainhp} list their dimensions and Supplementary Table~\ref{SI-tab:notation} the notation. Below, LN is layer normalization (each occurrence has its own parameters), Attn is bidirectional multi-head self-attention, and $\odot$ is the element-wise product, with $d$-dimensional vectors broadcast over positions.

\paragraph{RiboLoop-Alpha.} One shared Transformer block $f_\theta$ with pre-layer normalization is applied $K$ times (Supplementary Fig.~\ref{SI-fig:architecture}a). The initial state is $Z_0=\mathrm{LN}(E+E_{\mathrm{pos}})$, where $E_{\mathrm{pos}}$ holds learned absolute position embeddings. Loop $k$ ($k=0,\dots,K-1$) computes the next state as
\begin{equation}\label{eq:alpha-block}
\begin{aligned}
Z'&=Z_k+s_{\mathrm{attn}}\odot\gamma_1\odot\mathrm{Attn}\!\left(\mathrm{LN}(Z_k)\right),\\
Z''&=Z'+s_{\mathrm{mlp}}\odot\gamma_2\odot\mathrm{MLP}\!\left(\mathrm{LN}(Z')\right),\\
Z_{k+1}&=s_{\mathrm{state}}\odot Z'',
\end{aligned}
\end{equation}
and the output is $H=\mathrm{LN}(Z_K)$. MLP is a two-layer perceptron with a GELU activation, and $\gamma_1$ and $\gamma_2$ are learned $d$-dimensional per-channel scales (LayerScale\cite{cait}). The attention, MLP and state gates $s_{\mathrm{attn}}$, $s_{\mathrm{mlp}}$ and $s_{\mathrm{state}}$, also $d$-dimensional, are set by an interval conditioner from the loop interval $(k/K,(k+1)/K)$. Sinusoidal embeddings of the two ends of the interval are concatenated and passed through a separate MLP with a SiLU activation; its last layer is initialized to zero, and 1 is added to its output, so that every gate equals 1 at initialization. Because the conditioner receives the fraction of loops completed rather than the loop index, the same weights can run with different $K$. $K$ was drawn at random for each optimizer step in pretraining (Pretraining objective); all analyses used $K=12$ except SAE training (Sparse autoencoders) and where loop counts were compared (Figs.~\ref{fig:overview}d and \ref{fig:loop}; Supplementary Fig.~\ref{SI-fig:sae-loops}).

\paragraph{RiboLoop-Beta.} The token embeddings $E$ pass through a Prelude block $f_{\mathrm{pre}}$, a Core of six blocks $f_{\theta_1},\dots,f_{\theta_6}$ with separate parameters and a Coda block $f_{\mathrm{coda}}$ (Supplementary Fig.~\ref{SI-fig:architecture}b). The Core is looped five times as a group,
\begin{equation}
\begin{aligned}
Z_0&=f_{\mathrm{pre}}(E),\qquad Z_{k+1}=\left(f_{\theta_6}\circ\cdots\circ f_{\theta_1}\right)(Z_k),\quad k=0,\dots,4,\\
H&=\mathrm{LN}\!\left(f_{\mathrm{coda}}(Z_5)\right),
\end{aligned}
\end{equation}
so that the eight stored blocks are applied 32 times per forward pass. The blocks have no LayerScale and no gates: each follows equation~(\ref{eq:alpha-block}) with $\gamma_1$, $\gamma_2$ and the three gates fixed at 1. As in the dense RNA encoder of GB.RNA\cite{gbrna}, the MLP is a SwiGLU MLP\cite{swiglu}, and rotary position embeddings\cite{roformer} act on the queries and keys of every attention layer; no position embeddings are added to $E$. The Core receives no information about the loop index and is looped five times in pretraining and in all analyses. The two smaller variants use the same designs with narrower blocks and, for Beta, a Core of two blocks.

\subsection{Pretraining objective}

All four models were pretrained using masked-nucleotide modeling, the masked-language-modeling objective of BERT\cite{bert} applied at nucleotide resolution. Masking was dynamic: each time a sequence was drawn, each nucleotide position was independently selected with probability 0.15, with one position selected at random if none had been selected. Of the selected positions, 80\% were replaced by the mask token, 10\% by a nucleotide code or the gap symbol drawn uniformly at random, and 10\% were left unchanged. Let $x_n$ denote sequence $n$ in a mini-batch, $\tilde{x}_n$ its masked counterpart, and $\mathcal{M}$ the set of selected positions $(n,i)$ across the mini-batch. The loss was the mean cross-entropy over the selected positions,
\begin{equation}
\mathcal{L}=-\frac{1}{|\mathcal{M}|}\sum_{(n,i)\in\mathcal{M}}\log p\!\left(x_{n,i}\mid\tilde{x}_n\right),
\end{equation}
where $p(\cdot\mid\tilde{x}_n)$ is the vocabulary distribution predicted by the masked-language-modeling head at position $i$ from the encoder output $H$ (Model architecture). The loss was computed only from the final encoder output, after the last loop, and gradients were back-propagated through all loops without truncation.

RiboLoop-Alpha was trained with a variable number of loops. At each optimizer step, the number of loops $K$ was sampled as $K_{\min}+u\,(K_{\max}-K_{\min})$, rounded to the nearest integer, where $u \sim \mathrm{Beta}(2,2)$. All sequences within the same optimizer step used the same value of $K$ (Supplementary Table~\ref{SI-tab:pretrainhp}). RiboLoop-Beta was trained with a fixed number of five Core loops.

To reduce the overrepresentation of highly similar sequences during training, we used cluster-balanced sampling. In each cluster-balanced epoch (CBE), one sequence was sampled uniformly at random from each training cluster. For sequences longer than 1,022 nucleotides, a contiguous segment of 1,022 nucleotides was sampled uniformly at random; shorter sequences were retained in full. The sampled sequences were shuffled and grouped into batches of similar length. Each CBE comprised approximately 20.7 million sequences and 10.6 billion nucleotides after cropping. Supplementary Table~\ref{SI-tab:pretrainhp} lists the number of CBEs, batch sizes and optimizer settings for each model.

\subsection{Downstream datasets}
We used vertebrate mitochondrial RNAs, three public benchmarks (the fitness assays of RNAGym\cite{rnagym}, an RNA secondary structure benchmark\cite{rnallmfolding} and RNA-Scope\cite{rnascope}), three data sets that we curated for RNA--ligand binding site, RNA--protein binding preference, and RNA binding interface prediction, and a concept data set for the sparse autoencoder (SAE) analyses.

\subsubsection{Vertebrate mitochondrial RNAs}

We took 19 orthologous mitochondrial RNAs (12S rRNA and 18 tRNAs; the duplicated tRNA-Leu and tRNA-Ser genes and the 16S rRNA, longer than the model context, were left out) from the vertebrate mitochondrial genomes of RefSeq\cite{refseq} (release 237) and kept 4,998 species that have all 19 genes, at most three per genus. The species were split by NCBI Taxonomy\cite{ncbitaxonomy} family into 1,523 development and 3,475 test species.

\subsubsection{RNAGym fitness assays}
Because RiboLoop is pretrained on non-coding RNA, we used the 31 non-coding RNA fitness assays of RNAGym\cite{rnagym} (26 ribozymes, 3 tRNAs and 2 aptamers): deep mutational scans, each of many variants of one RNA.

The $|\rho|$ of every model on every assay is listed in Supplementary Data~\ref{SI-data:fitness}. Fitness is the activity measured in each assay and differs between assays. The wild type of each assay is the released construct sequence, with T replaced by U and other characters outside A, C, G, and U replaced by N. Variants whose mutations do not match the wild type were left unscored. All constructs have at most 425 nucleotides, so every model read them whole. The benchmark has no training data or split, and the assay RNAs or their homologs may occur in the pretraining corpora.

\subsubsection{RNA secondary structure benchmark}
We used the data of Zablocki et al.\cite{rnallmfolding}, who compared RNA language models on ArchiveII (3,864 RNAs from nine RNA families), bpRNA (13,419 RNAs, non-redundant at 80\% sequence identity), bpRNA-new (5,401 RNAs from Rfam families absent from bpRNA) and PDB-RNA (high-resolution X-ray structures).

For the standard evaluation we kept the partitions released by Zablocki et al.\cite{rnallmfolding}: ArchiveII\cite{archiveii} in five cross-validation folds (3,864 test RNAs over the folds); bpRNA\cite{bprna} with 12,114 training and validation RNAs and 1,305 test RNAs (the partition of SPOT-RNA\cite{spotrna}); bpRNA-new with 5,401 test RNAs, evaluated with the model trained on bpRNA; and PDB-RNA with 141 training and 62 test RNAs.

We pooled the four data sets (22,887 RNAs) and annotated each RNA with its Rfam\cite {rfam} family and clan (release 15.1).
Because the original splits separate related RNAs to different degrees (bpRNA is filtered at 80\% identity, whereas bpRNA-new withholds whole families), we redistributed the pooled RNAs with a split that controls leakage at four nested levels: sequence, family, clan, and RNA 3D motif (the four-level split), and evaluated the last two.
At the clan level, two RNAs were linked by a BLASTN\cite{blast} hit covering at least half of the shorter sequence, an MMseqs2\cite{mmseqs} hit with identity $\geq 0.3$ and coverage $\geq 0.8$ of both sequences, or a shared Rfam family or families of the same clan; each group of linked RNAs was assigned whole to training, validation, or test (70\%, 10\% and 20\% of the RNAs).
The motif level further removed from training and validation every RNA with a hairpin or internal loop whose sequence matched an instance of a held-out group of the RNA 3D Motif Atlas\cite{motifatlas} (release 4.14).
The groups were greedily held out from those found in at least two test RNAs and in training or validation, each time selecting the group that added the most test RNAs, with an unseen group per training or validation RNA removed, until no further group fit within 20\% of the training and validation RNAs.
The two levels share the same 4,577 test RNAs, 99\% of which come from bpRNA and bpRNA-new: the clan level has 16,021 RNAs for training and 2,289 for validation, and the motif level has 12,840 training and 1,812 validation RNAs after the removal of 3,658 RNAs.
No Rfam family or clan is shared between the test RNAs and the training or validation RNAs.

\subsubsection{RNA-Scope benchmark}

We used 13 tasks comprising 40 data sets from RNA-Scope\cite{rnascope}, covering RNA structure, molecular binding and function. The secondary structure task predicts whether each nucleotide is paired or unpaired, using three data sets (bpRNA\cite{bprna}, SetA and SetB; the latter two are distinct from the RNAcompete data sets of the same names). Three tasks assess molecular binding: binary RNA--protein binding (22 data sets representing protein--cell line combinations, 12 in K562 and 10 in HepG2 cells), binding affinity (GFP and NELF), and systematic binding (ISLETS, TARDBP and DAse). The systematic binding datasets were derived from SELEX experiments with targets spanning cells, proteins, and small molecules. The task classifies RNAs according to their enrichment in the selection (0, 1, 2, or at least 3 for ISLETS and TARDBP; 0, 1, or at least 2 for DAse). Nine tasks assess RNA function: non-coding RNA (ncRNA) classification, mRNA subcellular localization, microRNA subcellular localization, guide RNA efficiency, polyadenylation signal prediction, classification of four types of splicing events (including exon skipping and intron retention), coding potential prediction, prediction of mean ribosome load for 50-nucleotide 5$'$ untranslated region (UTR) reporters, and splice-site prediction (separate data sets for acceptor and donor sites).

We used the released training, validation, and test sets without additional filtering (Supplementary Data~\ref{SI-data:testsets}). Several tasks evaluate generalization across species, experimental cohorts, or RNA families. For polyadenylation signal, splicing event, splice-site, and coding potential prediction, models were trained and validated on human data and evaluated separately on each test set. The test sets comprise human and two mouse data sets for polyadenylation signal prediction; human, \textit{Arabidopsis thaliana} and rice for splicing event and splice-site prediction; and human, mouse, zebrafish, fruit fly and \textit{Saccharomyces cerevisiae} for coding potential prediction. Guide RNA efficiency was evaluated on six experimental cohorts, with scores averaged across five cohorts and reported separately for the Shkumatava cohort. Each secondary structure data set contains an intra-family test set comprising RNAs from families represented in the training set and an inter-family test set comprising RNAs from other families.

The ncRNA classification task comprises 45,447 RNA sequences from the NCYPred data set\cite{ncypred}, derived from Rfam 14.3, and uses a random data split. The 13 classes are 5S rRNA, 5.8S rRNA, tRNA, Y RNA, Y RNA-like RNA, H/ACA-box snoRNA, C/D-box snoRNA, miRNA, leader, riboswitch, ribozyme, group I intron, and group II intron. The Y RNA-like class comprises bacterial YrlA RNAs (Rfam RF02553), which mimic tRNA\cite{bacterialyrna}.

\subsubsection{RNA-ligand binding site prediction}
The RNA--ligand benchmark was curated from HARIBOSS\cite{hariboss}, a database of RNA--small-molecule complexes from the Protein Data Bank\cite{pdb}, retrieved on October 27, 2026. To support sequence-based prediction, we retained PDB entries that lacked protein or DNA chains and contained a single RNA sequence to which the binding pocket could be unambiguously mapped. Each sample was defined by an RNA sequence and a ligand. Structures sharing the same RNA sequence and ligand were merged into one pair. A nucleotide was labelled as a pocket residue if it was part of the binding pocket in at least one of these structures. The resulting dataset comprised 435 RNA--ligand pairs from 483 PDB entries, representing 252 unique RNA sequences and 215 unique ligands.

We constructed three splits, termed the sequence, ligand, and sequence + ligand splits, that kept homologous RNA sequences, identical ligands, or both within the same partition, respectively. For sequence-based grouping, we built a homology graph linking sequences with BLASTN\cite{blast} hits ($E \leq 10^{-3}$, identity $\geq 30\%$ and alignment coverage $\geq 80\%$ of the shorter sequence). Connected components were assigned intact to training, validation, or test sets according to the largest shortfall from the target proportions of 70\%, 10\%, and 20\%, respectively. We then screened test sequences against training and validation sequences using MMseqs2\cite{mmseqs} \texttt{easy-search} (identity $\geq 0.3$, query and target coverage both $\geq 0.8$, sensitivity 7.5 and $k=4$). Any detected matches were added as graph edges, and partitioning and screening were repeated until no test sequence matched a training or validation sequence under these criteria.

\subsubsection{RNA-protein binding preference prediction}
The RNA--protein benchmark was constructed from RNAcompete, which measures the binding of RNA-binding protein constructs to designed RNA probes. We combined 244 experiments from the 2013 release\cite{rnacompete13} and 176 from the 2025 release\cite{rnacompete25}. The experiments span 33 species and share an array design comprising 241,357 probe spots, divided into SetA (120,326 spots) and SetB (121,031 spots), with no identical RNA sequences between sets. Each 30--41-nucleotide probe is associated with up to 420 measured binding scores, one per experiment. We randomly partitioned distinct SetA sequences into training (90\%) and validation (10\%) sets and reserved SetB for testing.

\subsubsection{RNA binding interface prediction}
The RNA binding interface dataset provides nucleotide-level contact labels for four classes of molecular partners: proteins, nucleic acids (other RNA, DNA or hybrid chains), ions and ligands. A nucleotide was labelled positive for a partner class if any of its heavy atoms lay within 5~\AA{} of a heavy atom of that class, and negative if the nucleotide was resolved and a partner of that class was present, but no contact was detected. For identical RNA sequences observed in multiple structures, contact annotations were combined, with a position labelled positive if a contact was observed in at least one structure, negative if it was observed in at least one structure and not in any other, and unknown otherwise.

We collected RNA-containing PDB structures\cite{pdb} released by October 28, 2026. Eligible entries contained an RNA chain, or a uridine-containing DNA/RNA hybrid chain, of 10--1,000 nucleotides and at most six distinct protein entities to exclude ribosomes and other large assemblies. We used the first biological assembly and, for NMR structures, the first model, including symmetry-related partners within the assembly. Modified nucleotides were mapped to their parent bases, unrecognized symbols were replaced with N, and nine sequences containing at least 50\% N were excluded. Merging identical sequences yielded 3,594 unique RNAs, which were partitioned into training, validation, and test sets at target proportions of 80\%, 10\%, and 10\% using random and sequence-based splits, each generated with five seeds. We subsequently removed 407 RNAs without positive contact labels, retaining 3,187 sequences comprising 206,055 nucleotides from 5,099 PDB entries without changing their partition assignments (Supplementary Fig.~\ref{SI-fig:intfdata}). Random splits permitted similar sequences across partitions. For sequence-based splits, RNAs were clustered using the SMARTBind criterion\cite{smartbind}: sequence identity $\geq 0.3$ and query and target coverage were both $\geq 0.8$, assessed with MMseqs2\cite{mmseqs} release 18 (nucleotide search, sensitivity 7.5, $k=4$). Clusters were assigned intact to partitions and iteratively merged whenever screening identified a cross-partition match until no test RNA matched a training or validation RNA under this criterion in any of the five seeds.

\subsubsection{Concept data set for interpretability}

To test whether single SAE features match known RNA biology, we assembled a concept data set of 72 binary RNA concepts, 37 of structure, 7 of interaction with other molecules, and 28 of function (Supplementary Data~\ref{SI-data:concepts}). Labels come from curated databases, genome annotations, and fixed rules applied to experimental structures. The concepts are defined on three sets of RNAs, each of which is split into training, validation, and test RNAs (Supplementary Note~\ref{SI-note:concepts}).

The PDB set holds 3,330 RNA chains of the representative sets of the Bowling Green State University (BGSU) RNA 3D Hub\cite{bgsunr} (release 4.64), which keep one structure for each class of equivalent chains in the Protein Data Bank\cite{pdb}; we removed DNA, DNA/RNA hybrid, short, and poorly resolved chains. Base pairs and their Leontis--Westhof families\cite{leontiswesthof} were taken from FR3D\cite{fr3d}, secondary-structure elements from bpRNA\cite{bprna} applied to the canonical base pairs, loops and their names from release 4.16 of the RNA 3D Motif Atlas\cite{motifatlas}, and contacts with proteins, other nucleic acids, metal ions and ligands from the heavy atoms of the biological assembly (within 5.0~\AA{} for four of the seven interaction concepts; Supplementary Data~\ref{SI-data:concepts} and Supplementary Note~\ref{SI-note:concepts}). Because the Motif Atlas annotates loops almost only in X-ray structures, the 14 Motif Atlas loop concepts are evaluated only on the 655 chains that contain at least one Atlas loop (94 of them test chains). Chains that shared an MMseqs2\cite{mmseqs} cluster (identity $\geq 0.7$ and coverage $\geq 0.8$ of both sequences) or an Rfam\cite{rfam} family formed one group (a weaker sequence criterion than the 30\% identity of the benchmark splits, partly offset by keeping whole Rfam families together), and the 1,371 groups were assigned whole to training, validation, and test (2,331, 500 and 499 chains).

The window set holds 27,629 windows of annotated genes, each with its annotated site at a random offset: human mRNAs and pre-mRNAs (MANE Select transcripts\cite{mane} of GENCODE\cite{gencode} release 50) and poly(A) sites (GENCODE), \textit{Escherichia coli} genes (RefSeq\cite{refseq}), and human tRNA (GtRNAdb\cite{gtrnadb}) and C/D-box small nucleolar RNA (snoRNA) genes. Its 19 gene-element concepts include start and stop codons, codon positions, splice sites, the poly(A) signal, the Shine--Dalgarno sequence, and the tRNA anticodon; a site that meets the definition is positive, and every other candidate site of the same length in the window, including the same sequence elsewhere, is negative (for codon positions, every other coding nucleotide), except sites that overlap a positive site or another occurrence of the sequence without coinciding with it (such as sites shifted by one nucleotide from an AUG), which are not evaluated. Human mRNA, pre-mRNA and poly(A) windows were split by chromosome (1 to 16, 17 to 20, and 21, 22 and X), \textit{E. coli} windows by genome coordinate, tRNA genes by isoacceptor and snoRNA genes by family, into 15,081, 5,808 and 6,740 windows; no homology filter was applied across splits.

The Rfam set holds 36,684 Rfam 15.1 seed sequences of 40 to 1,022 nucleotides, labeled for nine ncRNA classes (one Rfam family or type each, against all other sequences); MMseqs2 clusters, but not Rfam families, were assigned whole to training, validation and test, about 70\%, 15\% and 15\% of each class (25,658, 5,519 and 5,507 sequences). Seeds of 5.8S rRNA, Y RNA, and group I introns are negative only.

\subsection{Downstream tasks and evaluation}

We compared RiboLoop-Alpha and RiboLoop-Beta with the eight benchmark models (Methods for comparison). No head was trained for the evolutionary analysis or zero-shot fitness prediction. In the supervised benchmarks of Fig.~\ref{fig:benchmarks}, all models used the same head and training settings (Supplementary Table~\ref{SI-tab:benchconfig}); heads were trained with five seeds, and we report the mean $\pm$ s.d. The radar in Fig.~\ref{fig:benchmarks}n scales each of its eleven scores min--max across the ten RNA models of the figure; the four-level split axis is the mean of the clan and motif levels, the two binding axes average the K562 or the HepG2 data sets, splicing event averages the three species and polyadenylation signal is the human test set. It is a summary, not an aggregate score.

For the three interaction tasks, the RNA foundation model was kept frozen, one embedding per nucleotide was computed once, and a small task-specific head was trained on the stored embeddings (Fig.~\ref{fig:interact}a,e,h). We used the RiboLoop-FM models (RiboLoop-Alpha and RiboLoop-Beta in the main figures, the two smaller models in the Supplementary Information) and the eight published models listed in Methods for comparison. Within each task, all models used the same head and training parameters (Supplementary Table~\ref{SI-tab:config}), and each configuration was run with five seeds. The formulation of the three tasks is given in Supplementary Note~\ref{SI-note:formulation}.

\subsubsection{Inference throughput}
Throughput is the number of RNAs per second that a model takes from sequence to predicted nucleotide probabilities, timed on one H200 GPU with its zero-shot scoring code (Zero-shot fitness prediction) in bfloat16 (RNAErnie in float32) on batches of 16 RNAs of 1,022 nucleotides (510 for RNAErnie and 512 for structRFM; Supplementary Table~\ref{SI-tab:benchconfig}). We report the median over repeated timings (Fig.~\ref{fig:overview}f and Supplementary Table~\ref{SI-tab:fitness}); EVA-1.4B and Evo~2 were timed with their autoregressive scoring on the forward strand only.

\subsubsection{Evolutionary analysis}
The evolutionary analysis tests, on the vertebrate mitochondrial RNAs, whether embedding distances between the same gene of different species reflect how the species are related. For each model, the way distances were read from the embeddings (mean over all nucleotides, or means over eight equal segments, concatenated; with or without centering, standardization or whitening; cosine or Euclidean distance) was chosen on the development species, separately for tree topology and the molecular clock, and the test species were scored once. The distances of the 19 genes were scaled to a mean of 1 and averaged.

For tree topology, a test quartet of species counts as correct when its pairing with the smallest sum of within-pair distances matches the NCBI taxonomy (chance, 1/3). We report the agreement averaged over four strata of 5,000 quartets that the NCBI taxonomy resolves into two pairs (within a family, an order or a class, and above the class level), with 95\% confidence intervals from 2,000 bootstrap resamples of quartets. For the molecular clock, we used 242 test species, one per family, and averaged the Spearman correlation between each species' embedding distance to the others and their divergence times in TimeTree\cite {timetree}. The tree of Fig.~\ref{fig:overview}d is a neighbor-joining tree\cite{neighborjoining} of these 242 species from RiboLoop-Alpha distances (topology readout), rooted on cartilaginous fishes. As a control, we scored RiboLoop-Beta using random weights (mean across five initializations, with the confidence interval for this mean). To compare loop counts, we ran RiboLoop-Alpha with $K$ = 1, 2, 4, 6, 8, 12 and 16 on 12S rRNA alone, with its topology readout fixed across $K$, and scored all test quartets and those above the class level (deep splits); $K$ = 1 and 2 lie outside its main training range of 4 to 16.

\subsubsection{Zero-shot fitness prediction}
Zero-shot fitness prediction tests whether the probabilities of a pretrained model track the measured activity of RNA variants. For a masked language model, each mutated position of a variant is masked on its own in the wild-type sequence, and the fitness score of the variant is the sum, over its mutated positions, of the log-probability of the mutant nucleotide minus that of the wild-type nucleotide (the wild-type-filled masked log-likelihood ratio; Fig.~\ref{fig:benchmarks}a). We used this fitness score for RiboLoop and the eight benchmark models. For Evo~2\cite{evo2}, an autoregressive DNA language model, the fitness score of a variant is the mean log-likelihood of its sequence (with U written as T), averaged over the forward and reverse-complement strands. For EVA-1.4B\cite{eva}, a generative RNA foundation model, it is the mean log-likelihood of the RNA sequence (forward direction, without RNA-type or species tags). We ran both Evo~2 models in 16-bit floating-point (bfloat16) and the input projection layers of Evo~2 (40B) in 8-bit floating-point (FP8), as their released code requires, and EVA-1.4B in bfloat16.

As in RNAGym, we took the absolute Spearman correlation $|\rho|$ between fitness scores and measured activity for each assay. For Figs.~\ref{fig:overview}f and~\ref{fig:benchmarks}b, we averaged $|\rho|$ over the 31 assays. With the absolute value, a model that ranks the variants of an assay in the reverse order of their measured activity (negative $\rho$) receives the same credit as a model that ranks them in the measured order. We therefore give the sign of every $\rho$ (Supplementary Data~\ref{SI-data:fitness}). Scoring is deterministic and was run once. The 95\% confidence intervals in Supplementary Table~\ref{SI-tab:fitness} come from 10,000 paired bootstrap resamples of assays, stratified by RNA type. On the same resamples, we compared the mean $|\rho|$ of RiboLoop-Beta over the 31 assays with that of each of the 12 other models of Fig.~\ref{fig:benchmarks}b. For each comparison, we counted the resamples in which the difference between the two means was at most zero, and those in which it was at least zero, and computed the two-sided $P$ value as $2(k+1)/(B+1)$, where $k$ is the smaller of the two counts and $B = 10{,}000$ is the number of resamples. We then applied the Holm adjustment over the 12 comparisons. The adjusted $P$ values were 0.002 to 0.009 for the eight benchmark models, EVA-1.4B and the two Evo~2 models and 0.16 for RiboLoop-Alpha. For Fig.~\ref{fig:benchmarks}c, we averaged the measured activity and the fitness scores over the variants mutated at each position and compared the two sets of positional means by the Spearman correlation over positions (site $\rho$). The correlations of Fig.~\ref{fig:benchmarks}c are given with their sign, and all of them are positive. We mapped the positional means onto the structures by local alignment of the wild-type construct to the modeled residues: for \textit{glmS}\cite{glmsdms}, onto a homologous ribozyme (Protein Data Bank 2Z75; 59 of 74 positions aligned, 47 identical), and for HDV\cite{hdvdms} and twister\cite{twisterdms} onto 1DRZ (72 of 87, 69 identical) and 4OJI (52 of 54, 51 identical). Residues without an aligned position are gray. The lower plots show the percentile ranks of the measured activity and of the fitness score of every variant of an assay, for RiboLoop-Beta and for the benchmark model with the highest $|\rho|$ on that assay.

\subsubsection{RNA secondary structure prediction}
Secondary structure prediction asks which nucleotides of an RNA pair with each other. We used the code and protocol of Zablocki et al.\cite{rnallmfolding} unchanged: a two-dimensional convolutional (ResNet) head turns the embeddings of every pair of nucleotides of an RNA of length $L$ into an $L \times L$ map of pairing scores. The head was trained with a class-weighted cross-entropy over nucleotide pairs for a fixed number of epochs, without model selection, so training and validation RNAs were both used for training. We trained it on the standard partitions and on the clan and motif levels of the four-level split.

Predicted base pairs were scored against the reference pairs of each test RNA by strict F1, which counts only exact matches; an RNA with neither reference nor predicted pairs scores 1. A test set was summarized by the median per-RNA F1 of each seed, and we report the mean $\pm$ s.d. over the five seeds (Fig.~\ref{fig:benchmarks}i,j and Supplementary Data~\ref{SI-data:benchmarks}). For ArchiveII, the RNAs of the five test folds were pooled. Each structure of Fig.~\ref{fig:benchmarks}k is the prediction of the training seed whose F1 on that RNA is the median of its five.

\subsubsection{Per-nucleotide pairing state}
The RNA-Scope secondary structure task asks, for every nucleotide, whether it is paired, without naming its partner. The RNA-Scope multilayer perceptron maps each nucleotide's embedding to the probability that it is paired. It was trained with binary cross-entropy on the nucleotides of the training RNAs, excluding padding. Inputs were cut to the first 1,022 nucleotides (510 for RNAErnie and 512 for structRFM), and labels beyond the cut were not used. For this and the other RNA-Scope tasks, the released trainers were run with three corrections (Supplementary Table~\ref{SI-tab:benchconfig}).

A nucleotide is predicted as paired when its sigmoid output exceeds 0.5; F1 was pooled over the nucleotides of a test set that the model read. With the head of the best validation epoch, we report the intra-family and inter-family test sets of each data set separately (Supplementary Fig.~\ref{SI-fig:scope-structure-interaction}a--f and Supplementary Data~\ref{SI-data:benchmarks}).

\subsubsection{RNA--protein binding in RNA-Scope}
Three RNA-Scope tasks concern protein binding: binary binding asks whether an RNA-binding protein binds a given RNA, binding affinity is a regression of measured binding, and systematic binding assigns each sequence to one of three or four classes. Each RNA was cut as for the pairing task and represented by the average of its nucleotide embeddings, and the RNA-Scope multilayer perceptron was trained with its default settings, with cross-entropy for classification and mean squared error for affinity.

With the head of the best validation epoch, binary and systematic binding were scored by macro F1 and binding affinity by the Spearman correlation between predicted and measured values. For binary binding, the macro F1 was averaged over the 22 data sets within each seed before the mean $\pm$ s.d. over seeds (Fig.~\ref{fig:benchmarks}l and Supplementary Data~\ref{SI-data:benchmarks}). Fig.~\ref{fig:benchmarks}m compares, for each data set, the better of RiboLoop-Alpha and RiboLoop-Beta with the best benchmark model, both chosen by their five-seed test means; it describes the results and is not a validated model selection.

\subsubsection{RNA function prediction}
The nine functional tasks predict properties of whole RNA (RNA-Scope benchmark): mRNA and microRNA localization are multi-label, guide RNA efficiency and ribosome load are regression tasks, and the others are single-label classification tasks. Each RNA was cut and averaged as for protein binding. The RNA-Scope multilayer perceptron, with its default settings for every model, maps this vector to the task output. It was trained with the released loss (Supplementary Table~\ref{SI-tab:benchconfig}).

Training stopped early when the validation score no longer improved, and the head from the best validation epoch was evaluated once on the test set. Metrics followed RNA-Scope: accuracy for non-coding RNA class, polyadenylation signal, coding potential and splice sites; macro F1 for mRNA localization (labels predicted where the sigmoid output exceeds 0.5) and splicing events; subset accuracy for microRNA localization (raw outputs thresholded at 0.5, as released); the Spearman correlation for guide RNA efficiency, averaged over five of its six cohorts; and the coefficient of determination ($R^2$) for ribosome load. Tasks with several test sets are reported per test set (Fig.~\ref{fig:benchmarks}e--h). All scores are in Supplementary Fig.~\ref{SI-fig:scope-function} and Supplementary Data~\ref{SI-data:benchmarks}.

\subsubsection{RNA-ligand binding site prediction}
The task is to predict which nucleotides of an RNA lie in the binding pocket of a given ligand. A sample is a pair of an RNA sequence and a ligand. The head takes the nucleotide embeddings of the RNA and a 2,048-bit Morgan fingerprint of the ligand (radius 2, computed with RDKit\cite{rdkit}); a cross-attention block lets every nucleotide attend to the ligand, and the head outputs one pocket probability per nucleotide. The head was trained with the binary cross-entropy between the predicted probabilities and the pocket labels, averaged over the nucleotides.

For each test pair, we computed the AUROC of the predicted probabilities over its nucleotides (per-pair AUROC) and averaged it over the test pairs (87 for the sequence + ligand split of Fig.~\ref{fig:interact}b), so that each pair has the same weight regardless of its length. We report the mean $\pm$ s.d. over five seeds on the sequence, ligand and sequence + ligand splits.

\subsubsection{RNA-protein binding preference prediction}
The task is to predict the strength of binding for each of 420 RNA-binding protein experiments to an RNA probe. The input is a probe sequence of 30--41 nucleotides, represented as nucleotide embeddings; the protein is not an input, and the same set of 420 experiments was used for both training and testing (see Downstream datasets). The head pools the embeddings of the whole probe with attention and outputs 420 scores, one per experiment, so it predicts one score per experiment for the whole probe and not per nucleotide. For each experiment, intensities were transformed as $\ln(S-S_{\min}+1)$, where $S_{\min}$ is the minimum across all spots in that experiment, and standardized using the mean and standard deviation of the transformed training scores\cite{residualbind}. The head was trained as a multi-task regression by minimizing the mean squared error between the predicted and the standardized measured scores across all (probe, experiment) pairs with a measurement; missing scores were not imputed and were excluded from training and evaluation.

For each experiment, we computed the Pearson correlation between predicted and measured scores over the test (SetB) probes, and averaged it over the five seeds and then over the 420 experiments (Supplementary Fig.~\ref{SI-fig:ligprot}{}b). The head was not trained on motifs. We derived the motif of an experiment from the scores that the trained head assigned to synthetic sequences: each of the 16,384 7-mers was embedded in four random 41-nucleotide backgrounds, its score was the output of the seed-0 head of RiboLoop-Alpha for the experiment averaged over the backgrounds, and the ten best-scoring 7-mers were aligned and converted into a position frequency matrix. We compared it with the published motif by the mean column Pearson correlation at the best ungapped alignment. In the figures, the predicted matrix is cropped to the columns that overlap the published one. Fig.~\ref{fig:interact}g compares the predicted and published motifs of RBFOX1, HNRNPC, TARDBP and SNRPA, and Supplementary Fig.~\ref{SI-fig:ligprot}{}c those of eight more proteins.

\subsubsection{RNA binding interface prediction}
The task is to predict, for every nucleotide of an RNA, whether it is in contact with a protein, a nucleic acid, an ion, or a ligand in a three-dimensional structure. The input is an RNA sequence of 10--932 nucleotides, given as its nucleotide embeddings. A bidirectional GRU head outputs four contact probabilities per nucleotide, one for each partner class, in one pass; some labels are unknown (see Downstream datasets). The head was trained with binary cross-entropy over the known (nucleotide, class) pairs; unknown labels were masked out of the loss so they contributed no gradient and were excluded from evaluation.

For every test RNA and class with at least one known positive and one known negative nucleotide, we computed the AUROC over its known nucleotides (per-RNA AUROC). The class value is the mean over such RNAs, and the value of a run is the mean over the four classes (Fig.~\ref{fig:interact}i,j). We report the mean $\pm$ s.d. over five seeds on the random and the sequence-based split; Fig.~\ref{fig:interact}j shows RiboLoop-Alpha and the four benchmark models with the highest per-RNA AUROC on the sequence-based split.

\subsection{Sparse autoencoder features}

\subsubsection{Sparse autoencoders}
We decomposed the frozen nucleotide states with TopK SAEs\cite{sae,topksae}. For the $d$-dimensional state $h$ of a nucleotide, an SAE computes a sparse code $z$ and a reconstruction $\hat{h}$,
\begin{equation}
z=\mathrm{ReLU}\!\left(\mathrm{Top}_{64}\!\left(W_{\mathrm{enc}}(h-b_{\mathrm{dec}})+b_{\mathrm{enc}}\right)\right),\qquad \hat{h}=W_{\mathrm{dec}}\,z+b_{\mathrm{dec}},
\end{equation}
where $\mathrm{Top}_{64}$ keeps the 64 largest entries and sets all others to zero. Each of the $D=16d$ entries of $z$ is a feature: 20,480 for RiboLoop-Beta and 32,768 for RiboLoop-Alpha. For RiboLoop-Beta, we trained one SAE at each of seven sites (after the Prelude, after each of the five Core loops and at the Coda); for RiboLoop-Alpha, one SAE on the final embedding, with the loop count drawn for each batch from 4 to 16. Fig.~\ref{fig:sae} uses the RiboLoop-Beta SAEs after the fifth Core loop (Core) and at the Coda and the RiboLoop-Alpha SAE applied to the final embedding of $K = 12$ runs. Each SAE was trained once, in one pass over the bfloat16 states of 409.6 million nucleotides from the training partition of the pretraining corpus (Supplementary Table~\ref{SI-tab:sae-training}). On the validation nucleotides, the Core and Coda SAEs explained 72\% and 89\% of the variance, and the RiboLoop-Alpha SAE 84\% at $K = 12$; features of the Core SAE therefore describe only part of the Core state.

\subsubsection{Alignment of single features with concepts}
Algorithm~\ref{alg:feature} chooses one feature of an SAE for each concept, including the 13 ncRNA classes, without test data. A unit is what a concept labels (a nucleotide, a site, or a whole sequence), and a feature's pooled activation on a unit is its maximum over the unit's nucleotides (Supplementary Note~\ref{SI-note:concepts}). Because the area under the precision--recall curve (AUPRC) depends on the share $\pi$ of positive units (the prevalence), we report the normalized gain $(\mathrm{AUPRC}-\pi)/(1-\pi)$, 0 in expectation for a random and 1 for a perfect ranking, and call a feature strong when its test gain is at least 0.5. Supplementary Fig.~\ref{SI-fig:sae-loops} applies this procedure to every SAE and to each RiboLoop-Alpha run of Fig.~\ref{fig:loop}a--c.

\begin{TRalgorithm}[alg:feature]{Choosing and scoring one SAE feature per concept.}
\begin{algorithmic}[1]
\Require an SAE with features $j = 1,\dots,D$ and activations $z_j(i)$ at nucleotide $i$; a concept with training, validation and test units $u$, each labeled positive or negative
\For{every feature $j$ and unit $u$}
\State $s_j(u) \gets \max_{i \in u} z_j(i)$ \Comment{pooled activation; 0 if $j$ is silent on $u$}
\EndFor
\State $C \gets$ the 20 features with the highest AUPRC of $s_j$ on the training units
\State $j^{\ast} \gets$ the feature in $C$ with the highest AUPRC on the validation units
\If{a binary call is needed (Fig.~\ref{fig:sae}d--h; Supplementary Fig.~\ref{SI-fig:sae-structure})}
\State $t \gets$ the threshold on $s_{j^{\ast}}$ that maximizes F1 on the validation units
\EndIf
\State on the test units, once: $A \gets$ AUPRC of $s_{j^{\ast}}$ (and AUROC for the ncRNA classes); $\pi \gets$ share of positive units
\Ensure feature $j^{\ast}$, threshold $t$, test AUPRC $A$ and normalized gain $(A-\pi)/(1-\pi)$
\end{algorithmic}
\end{TRalgorithm}

All features of Fig.~\ref{fig:sae}c--g,i but one were chosen by Algorithm~\ref{alg:feature}, in each SAE separately (Supplementary Data~\ref{SI-data:features} and Supplementary Note~\ref{SI-note:concepts}). For the 13 ncRNA classes of the RNA-Scope benchmark (Fig.~\ref{fig:sae}d--f; the rule drawn in Fig.~\ref{fig:sae}b), each class was scored one against the rest and its feature thresholded on the validation RNAs; we report test AUPRC and, as a secondary metric, AUROC (area under the receiver operating characteristic curve). In Fig.~\ref{fig:sae}c,i, RiboLoop-Beta was read at the site (Core or Coda) whose feature had the higher validation AUPRC. The exception is the RiboLoop-Beta start-codon feature of Fig.~\ref{fig:sae}c, selected for the mean ribosome load of the RNA-Scope reporters (highest absolute training Spearman correlation; site chosen on validation data) and then scored once on the human start-codon concept. For Fig.~\ref{fig:sae}g, the four pairing-partner features of the RiboLoop-Beta Coda SAE were read on each chain of the test split of the PDB set; for each chain with at least five such bases, we computed the share of the bases in the named canonical pair, and of the same base without a canonical pair, on which the feature was active. The binding features of Fig.~\ref{fig:sae}h are those of Supplementary Fig.~\ref{SI-fig:sae-structure}d; the PUM2 feature was called active at or above the threshold that maximized balanced accuracy on the training RNAs of that data set, Pumilio elements were all occurrences of UGUAHAUA in its test RNAs, and for the crystal structure the feature was read on the element within its messenger RNA (Supplementary Note~\ref{SI-note:concepts}). Supplementary Fig.~\ref{SI-fig:sae-structure} uses the variants given in Supplementary Note~\ref{SI-note:concepts}.

\subsubsection{Class features}

For Fig.~\ref{fig:sae}e, test RNAs from four classes corresponding to individual Rfam families were aligned to their respective covariance models using Infernal\cite{infernal}. The logistic classification heads and dense linear probe (the classifiers of Fig.~\ref{fig:sae}f) were trained with five random seeds, with early stopping and regularization determined on the validation set (Supplementary Table~\ref{SI-tab:sae-training}). We report 13-class test accuracy as the mean $\pm$ s.d. across seeds (Fig.~\ref{fig:sae}f).

\subsection{Analysis across loops}

All analyses used frozen model weights. For representation and sparse feature analyses (Fig.~\ref{fig:loop}a--c,g), we ran RiboLoop-Alpha independently with $K = 1, 2, 4, 8, 10, 12$ and $14$ loops and extracted the normalized final state of each run, as for the released model ($K = 12$). The main training range of RiboLoop-Alpha and its sparse autoencoder (SAE) was 4--16 loops. For attention analysis (Fig.~\ref{fig:loop}d--f), we extracted attention maps at each loop of a single $K = 12$ run. Because the gates depend on the fraction of completed loops, the intermediate state at loop $k$ differs from the final state of an independent $K = k$ run.

For RiboLoop-Beta, we extracted representations after the Prelude, after each of the five Core loops and at the Coda from a single forward pass. Prelude and Core representations were extracted before final normalization, at the locations used for SAE analysis (Fig.~\ref{fig:sae}a).

\subsubsection{Embeddings and readouts across loops}

We computed UMAP projections of the same 100,000 RNA windows using the settings described in \textit{Pretraining dataset} (Fig.~\ref{fig:overview}c). RNA-type classification accuracy was measured by leave-one-out 10-nearest-neighbor voting in the 50-dimensional space obtained by truncated singular value decomposition before UMAP projection. Representational similarity between computational stages was measured by linear centered kernel alignment (CKA)\cite{cka} across the same windows (Supplementary Fig.~\ref{SI-fig:loop-maps}c). Before computing CKA, we scaled each embedding dimension to unit variance to reduce the dominance of the first principal component, which accounted for 37--88\% of the variance in the Prelude and Core states of RiboLoop-Beta and 15--28\% in RiboLoop-Alpha.

We evaluated 24 supervised readouts at each computational stage using the benchmark protocols of Fig.~\ref{fig:benchmarks}. These comprised eight structural readouts (four standard test sets, the clan and motif levels of the four-level split, and intra-family and inter-family per-nucleotide pairing prediction, each averaged across three data sets); six binding readouts (binary binding averaged across 22 data sets, two binding affinity data sets and three systematic binding data sets); and ten functional readouts (nine functional tasks, with splice acceptor and donor prediction evaluated separately and each averaged across three species). Polyadenylation signal, splicing event, and coding potential prediction were evaluated on human test sets, and guide RNA efficiency was averaged across five cohorts.

For each readout, we divided the score by its corresponding final-embedding score from the same seed (RiboLoop-Alpha, $K = 12$; RiboLoop-Beta, Coda) and averaged the normalized scores across five seeds. Fig.~\ref{fig:loop}c reports the median and interquartile range across readouts within each task group. Zero-shot fitness prediction across loops was evaluated only for RiboLoop-Alpha because the masked language modeling (MLM) head of RiboLoop-Beta operates on the Coda output.

\subsubsection{Base-pair attention heads}

We reconstructed attention weights from the query and key projections after rotary position encoding in RiboLoop-Beta. Attention maps were restricted to nucleotide positions, symmetrized, and adjusted using average product correction (APC). Base-pair precision (R-precision) was defined as the fraction of the $P$ highest-scoring nucleotide pairs with $|i-j| \geq 4$ that were reference base pairs, where $P$ is the number of reference pairs satisfying the same separation criterion. Precision was averaged over RNAs containing at least one such pair. Pairing-partner attention was calculated from uncorrected attention maps as the mean attention assigned by paired nucleotides to their reference partners, divided by the corresponding value under uniform attention.

Following Rao et al.\cite{raocontacts}, we fitted a logistic regression at each computational stage to predict base pairs from standardized attention maps of all heads (32 per RiboLoop-Alpha loop, 120 per RiboLoop-Beta Core loop and 20 at the Prelude or Coda). Each regression used 400 bpRNA training sequences of 30--400 nucleotides, with all reference base pairs as positives and 20 randomly sampled non-pairing position pairs per positive as negatives. The largest regression coefficient identified head 14 in RiboLoop-Alpha at every loop except the first, and head 16 of Core block 4 in RiboLoop-Beta at every Core loop. We tracked these heads across successive loops and selected Coda head 9 separately using the same criterion. Head and block indices are one-based.

We evaluated the selected heads on 1,304 bpRNA test RNAs containing reference pairs with $|i-j| \geq 4$ and 62 PDB-RNA test RNAs with crystal structures. To match the independent inference runs used for sparse feature analysis (Fig.~\ref{fig:loop}g), we additionally evaluated the final loop of a $K = 4$ run of RiboLoop-Alpha. Baselines were calculated by averaging the remaining heads at each computational stage (all heads at the Prelude). For visualization (Fig.~\ref{fig:loop}f), we used the twister ribozyme (PDB 4OJI, chain A) from the PDB-RNA training partition, which was not used to fit the regressions. Symmetrized, APC-corrected attention maps were clipped at zero, scaled by their 99th percentile and displayed on a power-law color scale with an exponent of 0.6. Fig.~\ref{fig:overview}e shows the mean base-pair precision of all 32 RiboLoop-Alpha heads on bpRNA test RNAs after each loop of one $K = 12$ pass (band, interquartile range for head 14) and colors reference pairs among head 14's $P$ highest-scoring pairs on the crystal structure of a 61-nucleotide 5S rRNA fragment (PDB 1UN6, chain E; PDB-RNA set; three-way junction by DSSR\cite{dssr}).

\subsubsection{Features across loops}

We used the 72 concepts and data splits described in \textit{Concept data set for interpretability}, selecting one feature per concept at each computational stage using Algorithm~\ref{alg:feature} (Supplementary Fig.~\ref{SI-fig:sae-loops}). We grouped the concepts into 28 functional concepts, 33 structural concepts excluding pairing-partner concepts, and four pairing-partner concepts. For the first two groups, we computed the mean normalized test gain; for pairing-partner concepts, we computed the mean excess gain defined below (Fig.~\ref{fig:loop}g). The seven interaction concepts were not included in these group summaries. The 95\% percentile bootstrap intervals were estimated from 2,000 resamples of concepts within each group.

Pairing-partner concepts identify nucleotides whose partner in a canonical cis Watson--Crick pair (including G$\cdot$U wobble pairs) has a specified base identity. The base-only control ranked nucleotides by the fraction of training nucleotides of the same base carrying the concept. Excess gain was defined as the normalized test gain of the selected feature minus that of the base-only control (0.26, 0.47, 0.59 and 0.17 for partners A, C, G and U, respectively). Because nucleotide identity strongly constrains pairing-partner identity, excess gain measures information about pairing partners beyond that provided by the nucleotide's own base.

Bootstrap intervals for pairing-partner concepts were wide because the group comprised only four concepts. They included zero at $K = 2$ and $4$ in RiboLoop-Alpha and after the second through fifth Core loops in RiboLoop-Beta.

\subsubsection{Ablation of attention heads}

We performed mean ablation by replacing the output channels of an attention head, before the attention output projection, with their mean in the intact model at the corresponding computational stage. Means were estimated over all tokens of 900 training RNAs (300 from each of the PDB, window and Rfam sets described in \textit{Concept data set for interpretability}), truncated to their first 1,022 nucleotides.

We ablated head 14 at every loop of RiboLoop-Alpha ($K = 12$), and head 16 of Core block 4 at every Core loop of RiboLoop-Beta, together with Coda head 9. Five randomly selected heads or head combinations, sampled with a fixed seed, served as controls: heads 22, 7, 32, 9 and 13 in RiboLoop-Alpha, and heads 14, 10, 4, 2 and 12 of Core block 4 in RiboLoop-Beta, paired with Coda heads 16, 18, 19, 7 and 2, respectively.

For each ablation condition, we applied the SAE trained on the intact final embedding (Coda SAE for RiboLoop-Beta) and evaluated the features selected on the intact model. We computed the change in normalized test gain for each concept and averaged these changes within each group shown in Fig.~\ref{fig:loop}h. The seven interaction concepts, not shown, had a mean change of $-0.01$ in both models. To assess whether alternative features captured the same concepts after ablation, we repeated feature selection using Algorithm~\ref{alg:feature} on the ablated representations and compared the test gains of the newly selected pairing-partner features with the base-only control.

Without ablation, the procedure reproduced the original SAE activations exactly. To assess SAE reconstruction fidelity after ablation, we measured the explained variance on the concept data set. Ablation of the base-pair attention heads reduced the explained variance from 81\% to 80\% in RiboLoop-Alpha and from 86\% to 85\% in RiboLoop-Beta (compared with 84\% and 89\% on pretraining validation nucleotides; \textit{Sparse autoencoders}). Under random-head ablation, the explained variance was 81\% for four of the five RiboLoop-Alpha controls, 70\% for head 9 and 85\% for the RiboLoop-Beta controls. Changes following ablation of RiboLoop-Alpha head 9 may therefore partly reflect reduced SAE reconstruction fidelity.

\subsection{Methods for comparison}
We compared RiboLoop with eight published RNA foundation models, the benchmark models: RNA-FM\cite{rnafm}, ERNIE-RNA\cite{ernierna}, RiNALMo-650M\cite{rinalmo}, GB.RNA-1.6B\cite{gbrna}, HydraRNA\cite{hydrarna}, RIBOSPAN\cite{ribospan}, RNAErnie\cite{rnaernie} and structRFM\cite{structrfm}. RNA-FM, ERNIE-RNA and RiNALMo-650M were run through MultiMolecule ports\cite{multimolecule,multimoleculereport}, GB.RNA-1.6B and RIBOSPAN (checkpoint 10K-15) with their official code, and RNAErnie and structRFM with their official weights. HydraRNA was re-implemented in PyTorch\cite{pytorch} because its official kernels cannot run in float32 when TF32 is disabled. Architectures and pretraining data are listed in Supplementary Table~\ref{SI-tab:models}. For zero-shot fitness prediction and throughput, we also ran the generative RNA foundation model EVA-1.4B\cite{eva} (official checkpoint EVA-1.4B-CLM, 1.4 billion parameters) and the 7- and 40-billion-parameter versions of the DNA language model Evo~2\cite{evo2} (Zero-shot fitness prediction; Inference throughput).

We checked each implementation against the official code and weights (Supplementary Table~\ref{SI-tab:models}). The ambiguous base N was kept as a token for all models except RNAErnie, which maps it to its unknown token; for ERNIE-RNA, keeping N departs from the official extraction script.

\subsection{Implementation details}

\paragraph{Pretraining.} The four RiboLoop models were pretrained with PyTorch\cite{pytorch} in bfloat16 mixed precision with distributed data parallelism on about 64 NVIDIA A100 GPUs, with AdamW\cite{adamw} and gradient-norm clipping; the settings of each run are listed in Supplementary Table~\ref{SI-tab:pretrainhp}. Pretraining took about three days for RiboLoop-Alpha and RiboLoop-Beta and about one day for each of the two smaller variants.

\paragraph{Model training.} The heads of Fig.~\ref{fig:interact} were implemented in PyTorch\cite{pytorch} and trained with AdamW\cite{adamw} on a single NVIDIA L4 GPU, each configuration with five seeds. The seeds set the head initialization, the batch order and dropout; for the RNA-protein and RNA binding interface benchmarks, run $k$ also used split $k$. The default head architecture and training parameters of each benchmark, used for all 12 models, are listed in Supplementary Table~\ref{SI-tab:config}. The test set was read once per final run, with the weights of the epoch with the best validation score, and the trained head of every run was stored. The heads of Fig.~\ref{fig:benchmarks} and the sparse autoencoders were trained on a single NVIDIA A100 GPU.

\paragraph{Embeddings.} An encoder gives one embedding per nucleotide (the dimensions are listed in Supplementary Table~\ref{SI-tab:models}); we computed it in fp32 from the last hidden state of the final layer, removed the special tokens and stored it in float16.

\paragraph{Software.} Python 3.12, PyTorch\cite{pytorch} 2.15.0, SciPy\cite{scipy} 1.18.1, scikit-learn 1.9.1, RDKit\cite{rdkit} 2026.09.1, BLAST+\cite{blast} 2.10.1, MMseqs2\cite{mmseqs} 18, Infernal\cite{infernal} 1.1.5, bpRNA\cite{bprna} (commit e775a61, 2 November 2022) and umap-learn 0.5.12 (UMAP\cite{umap,umapjoss}); the environments of GB.RNA-1.6B, RIBOSPAN and HydraRNA are listed in Supplementary Table~\ref{SI-tab:models}.

\section*{Release checklist}
\addcontentsline{toc}{section}{Release checklist}
\label{sec:release}
Table~\ref{tab:release} lists the model checkpoints, project pages and data sets released with this work.

\begin{table}[!t]
\caption{\textbf{Release checklist.}}
\label{tab:release}
\small
\renewcommand{\arraystretch}{1.25}
\begin{tabularx}{\textwidth}{@{}>{\raggedright\arraybackslash}p{0.17\textwidth}>{\raggedright\arraybackslash}X>{\raggedright\arraybackslash}p{0.34\textwidth}@{}}
\toprule
\textbf{Item} & \textbf{What it holds} & \textbf{Link}\\
\midrule
\multicolumn{3}{@{}l}{\textcolor{LARGBlue}{\faCube}~\textbf{\textcolor{LARGBlue}{Model checkpoints}}}\\
Foundation models & Weights of RiboLoop-Alpha and RiboLoop-Beta and of the smaller 10M-Alpha and 33M-Beta. & {\footnotesize \TRurl{https://huggingface.co/collections/mbzuai-pai-lab/riboloop-foundation-models}{huggingface.co/collections/mbzuai-pai-lab/riboloop-foundation-models}}\\
Sparse autoencoders & Eleven SAEs, one per read-out site: the final embedding of each Alpha model; the Core and Coda of 33M-Beta; the Prelude, each of the five Core loops and the Coda of RiboLoop-Beta. & {\footnotesize \TRurl{https://huggingface.co/collections/mbzuai-pai-lab/riboloop-sparse-autoencoders}{huggingface.co/collections/mbzuai-pai-lab/riboloop-sparse-autoencoders}}\\
Trained task heads & The heads of the four RiboLoop models (65 tasks, five seeds each; 1,300 heads), and an archive with the heads of the benchmark models, of the intermediate loops and of the probes. & {\footnotesize \TRurl{https://huggingface.co/mbzuai-pai-lab/RiboLoop-Heads}{huggingface.co/mbzuai-pai-lab/RiboLoop-Heads}}\\
\midrule
\multicolumn{3}{@{}l}{\textcolor{LARGBlue}{\faGlobe}~\textbf{\textcolor{LARGBlue}{Project page}}}\\
Model project page & Overview of RiboLoop, its benchmark results and the demo. & {\footnotesize \TRurl{https://pa-interp.github.io/riboloop/}{pa-interp.github.io/riboloop}}\\
\midrule
\multicolumn{3}{@{}l}{\textcolor{LARGBlue}{\faDatabase}~\textbf{\textcolor{LARGBlue}{Datasets}}}\\
Benchmarking & Eight benchmark data sets with their splits: vertebrate mitochondrial RNAs, RNAGym fitness assays, RNA type, the RNA secondary structure benchmark and its four-level split, RNA-Scope, RNA--ligand binding sites, and RNA binding interfaces. & {\footnotesize \TRurl{https://huggingface.co/collections/mbzuai-pai-lab/riboloop-benchmark-datasets}{huggingface.co/collections/mbzuai-pai-lab/riboloop-benchmark-datasets}}\\
SAE concepts & The concept data set (72 binary concepts, with training, validation and test splits) and the sequences on which the sparse autoencoders were trained. & {\footnotesize \TRurl{https://huggingface.co/collections/mbzuai-pai-lab/riboloop-sae-datasets}{huggingface.co/collections/mbzuai-pai-lab/riboloop-sae-datasets}}\\
\bottomrule
\end{tabularx}

\smallskip\noindent{\footnotesize Model checkpoints, sparse autoencoders, heads, the four-level split, the RNA binding interface data set and the SAE data sets are released under CC BY-NC 4.0, for non-commercial use. Benchmark data built from public sources keep the licence of their source where one is stated, and each card cites its sources.}
\end{table}

\section*{Data availability}
\addcontentsline{toc}{section}{Data availability}
The RNA-ligand and RNA binding interface benchmark datasets with their splits and the four-level split of the RNA secondary structure benchmark are available on Hugging Face with the other benchmark data sets at \WebLink{https://huggingface.co/collections/mbzuai-pai-lab/riboloop-benchmark-datasets} and the trained heads at \WebLink{https://huggingface.co/mbzuai-pai-lab/RiboLoop-Heads} (Table~\ref{tab:release}). The pre-training corpus was built from the following public sources: RNAcentral release 27.0\cite{rnacentral}: \WebLink{https://ftp.ebi.ac.uk/pub/databases/RNAcentral/releases/27.0/}; Rfam release 15.1\cite{rfam}: \WebLink{https://ftp.ebi.ac.uk/pub/databases/Rfam/15.1/}; Ensembl release 116\cite{ensembl}: \WebLink{https://ftp.ensembl.org/pub/release-116/}; and Ensembl Genomes release 63\cite{ensembl}: \WebLink{https://ftp.ensemblgenomes.ebi.ac.uk/pub/release-63/}. The benchmark data sets were built from the following public sources: HARIBOSS\cite{hariboss} (data release of October 15, 2026, retrieved on October 27, 2026): \WebLink{https://github.com/COSBlab/HARIBOSS-data} and \WebLink{https://hariboss.pasteur.cloud}; RNAcompete 2013 release\cite{rnacompete13}: \WebLink{https://hugheslab.ccbr.utoronto.ca/supplementary-data/RNAcompete\_eukarya/} and Gene Expression Omnibus (GEO) accession GSE41235; RNAcompete 2025 release\cite{rnacompete25}: \WebLink{https://hugheslab.ccbr.utoronto.ca/supplementary-data/RBPZoo/} and GEO accession GSE192895, together with the experiment metadata and the clusters of experiments released with that resource (\WebLink{https://github.com/morrislab/jple} and \WebLink{https://github.com/morrislab/RBPbinding}; Zenodo \WebLink{https://doi.org/10.5281/zenodo.17246481}, version nat-biotech-2025), all retrieved on October 27, 2026; and the Protein Data Bank\cite{pdb} (entries released up to October 28, 2026; entry list retrieved through the RCSB Search API on October 29, 2026; coordinate files of biological assembly 1 downloaded between October 28 and November 1, 2026): \WebLink{https://www.rcsb.org/}. Modified residues were mapped with the wwPDB Chemical Component Dictionary (\WebLink{https://www.wwpdb.org/data/ccd}), and RNA families were annotated with Rfam release 15.1. The weights of the external models are those released by their authors. The public benchmarks were obtained from RNAGym\cite{rnagym} (\WebLink{https://github.com/MarksLab-DasLab/RNAGym}, retrieved on August 26, 2026; fitness assays: \WebLink{https://marks.hms.harvard.edu/rnagym/fitness\_prediction/fitness\_processed\_assays.zip}), RNA-Scope\cite{rnascope} (\WebLink{https://rnascope-board.github.io}, retrieved on October 12, 2026) and the RNA secondary structure data of Zablocki et al.\cite{rnallmfolding} (\WebLink{https://github.com/sinc-lab/rna-llm-folding}). For the four-level split we used the families and clans of Rfam release 15.1 (\WebLink{https://ftp.ebi.ac.uk/pub/databases/Rfam/15.1/}) and the hairpin and internal loop groups of release 4.14 of the RNA 3D Motif Atlas\cite{motifatlas} (\WebLink{https://rna.bgsu.edu/rna3dhub/motifs/release/hl/4.14} and \WebLink{https://rna.bgsu.edu/rna3dhub/motifs/release/il/4.14}). The structure concepts of Supplementary Fig.~\ref{SI-fig:sae-structure} use the hairpin loop groups of release 4.16 of the Motif Atlas (\WebLink{https://rna.bgsu.edu/rna3dhub/motifs/release/hl/4.16}), with which their data set was built; the four-level split had been fixed earlier with release 4.14. The concept data set was built from the representative sets of the BGSU RNA 3D Hub\cite{bgsunr} (release 4.64) with their FR3D\cite{fr3d} annotations, release 4.16 of the RNA 3D Motif Atlas\cite{motifatlas}, GENCODE\cite{gencode} release 50 with MANE Select\cite{mane}, the RefSeq\cite{refseq} assembly GCF\_000005845.2 of \textit{Escherichia coli} K-12 MG1655, GtRNAdb\cite{gtrnadb} and the seed sequences of Rfam release 15.1\cite{rfam}. These sources are at \WebLink{https://rna.bgsu.edu/rna3dhub/nrlist/release/4.64} (representative sets), \WebLink{https://www.gencodegenes.org/human/release\_50.html} (GENCODE), \WebLink{https://www.ncbi.nlm.nih.gov/refseq/MANE/} (MANE), \WebLink{https://www.ncbi.nlm.nih.gov/datasets/genome/GCF\_000005845.2/} (RefSeq assembly) and \WebLink{https://gtrnadb.ucsc.edu/genomes/eukaryota/Hsapi38/} (GtRNAdb); the Motif Atlas and Rfam releases are linked above. The representative sets were retrieved between November 5 and 6, 2026, release 4.16 of the Motif Atlas on November 5, 2026, GENCODE, MANE, the RefSeq assembly and GtRNAdb on November 10, 2026, and the Rfam seed sequences on November 22, 2026. The concept data set (72 binary concepts) and its splits are released at \WebLink{https://huggingface.co/collections/mbzuai-pai-lab/riboloop-sae-datasets}. The RNA secondary structure data of Zablocki et al. (commit 278f5e3 of their repository) were retrieved by August 31, 2026, and the release 4.14 loop groups of the Motif Atlas by October 26, 2026. All source data are publicly available and were accessed without registration. The four-level split, the RNA binding interface data set, the concept data set and the sequences on which the sparse autoencoders were trained are released under CC BY-NC 4.0, as are the model checkpoints, the sparse autoencoders and the trained heads. Benchmark data built from public sources keep the licence of their source where one is stated (RNA-Scope, CC BY-NC-SA 4.0; RNAGym, MIT), and each data set card cites its sources.

\section*{Code availability}
\addcontentsline{toc}{section}{Code availability}
The model code, the inference implementation and the loader of the trained heads, with cookbooks, are available at \WebLink{https://github.com/mbzuai-pai/RiboLoop}. The benchmark code is at \WebLink{https://github.com/mbzuai-pai/RiboLoop-Bench}, and the code that trains, extracts and annotates the sparse autoencoders is at \WebLink{https://github.com/mbzuai-pai/RiboLoop-SAE}, with its training backend SAEFlow at \WebLink{https://github.com/mbzuai-pai/saeflow}. The code is released under the PolyForm Noncommercial License 1.0.0. The trained sparse autoencoders of RiboLoop-Alpha and RiboLoop-Beta are available at \WebLink{https://huggingface.co/collections/mbzuai-pai-lab/riboloop-sparse-autoencoders}, and the model checkpoints at \WebLink{https://huggingface.co/collections/mbzuai-pai-lab/riboloop-foundation-models}, under CC BY-NC 4.0 (see the \hyperref[sec:release]{Release checklist}).

\clearpage

\bibliography{references,discussion_refs}

\clearpage
\phantomsection
\addcontentsline{toc}{section}{Appendix: Supplementary Information}
\section*{Appendix: Supplementary Information}
\input{si_appendix}%
\section{SUPPLEMENTARY FIGURES \& TABLES}

\subsubsection{Supplementary Fig. 1 | Architectures of RiboLoop-Alpha and RiboLoop-Beta.}
\SIfigure[SI-fig:architecture]{\includegraphics[width=\linewidth,height=0.92\textheight,keepaspectratio]{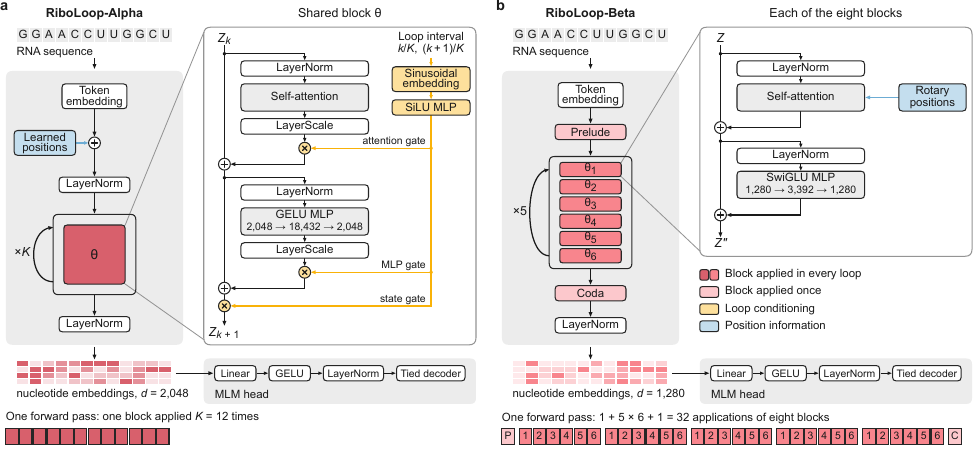}}{}
 {Symbols as in Methods: $Z_k$ is the state after $k$ loops, and one block maps $Z$ to $Z''$. \SIpanel{a} RiboLoop-Alpha. The sum of token and learned position embeddings (Learned positions) is normalized, one Transformer\cite{vaswani} block $\theta$ is applied $K$ times and a final LayerNorm gives the nucleotide embeddings. Right, the block: pre-LayerNorm self-attention (32 heads of dimension 64) and a GELU MLP, whose outputs are scaled by LayerScale\cite{cait} and by per-channel gates before they are added to the residual stream; a third gate scales the updated state. An interval conditioner, a sinusoidal embedding of the loop interval $(k/K, (k+1)/K)$ followed by a SiLU MLP, computes the three gates, so that the shared weights can act differently at each loop $k$; in pre-training, $K$ was drawn at random for each batch. \SIpanel{b} RiboLoop-Beta. Token embeddings pass through a Prelude block, a Core of six blocks $\theta_1$ to $\theta_6$ applied five times as a group, a Coda block and a final LayerNorm. Right, $\theta_1$ magnified; all eight blocks have this form: pre-LayerNorm self-attention (20 heads of dimension 64) with rotary position embeddings\cite{roformer} (Rotary positions) on queries and keys, and a SwiGLU\cite{swiglu} MLP, without LayerScale, gates or loop conditioning. In a and b, gray boxes are the models and light gray modules are attention and MLPs; blocks in the model color (darker salmon in a, salmon in b) are applied in every loop and pale salmon blocks once; gold marks loop conditioning and blue position information (key in b, for both panels); the numbers in the MLP boxes are the embedding dimension $d$ and the hidden width; the MLM (masked language modeling\cite{bert}) head ends in a tied decoder, which shares its weights with the token embedding. Bottom, block applications in one forward pass at the settings of this paper: one block of 92.3 million parameters applied 12 times ($K$ = 12) and eight blocks of 19.6 million parameters each, applied 32 times in total (P, Prelude; 1--6, $\theta_1$ to $\theta_6$; C, Coda). 10M-Alpha and 33M-Beta have the same architectures with the sizes given in \SItabref{\ref{SI-tab:models}}. GELU, Gaussian error linear unit; MLP, multilayer perceptron; SiLU, sigmoid linear unit; SwiGLU, Swish-gated linear unit.}

\subsubsection{Supplementary Fig. 2 | Composition of the pre-training corpus.}
\SIfigure[SI-fig:corpus]{\includegraphics[width=\linewidth,height=0.92\textheight,keepaspectratio]{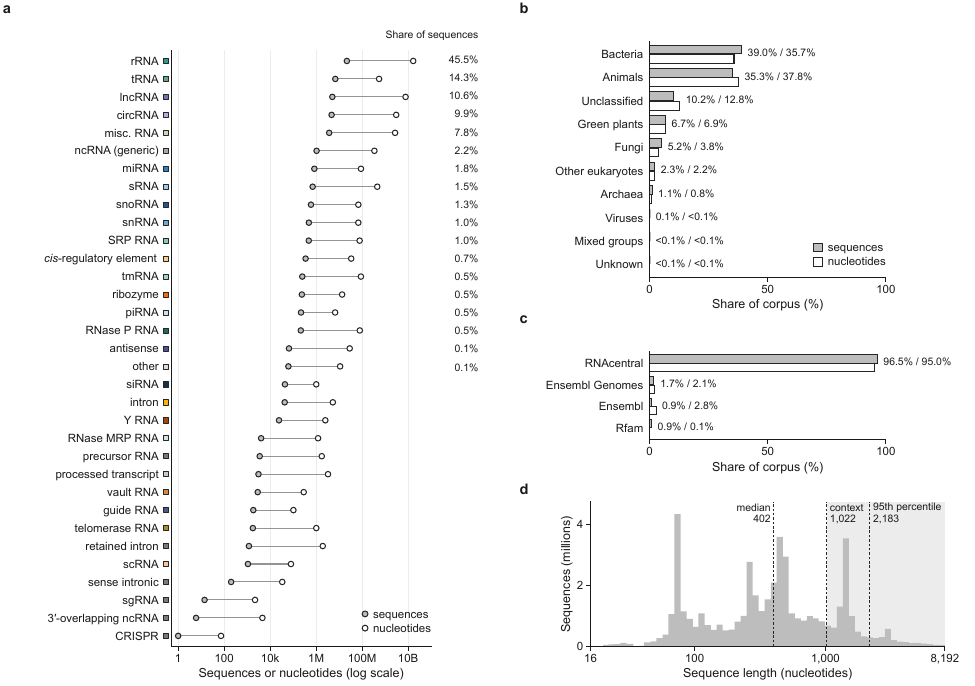}}{}
 {The one pre-training corpus of the four RiboLoop models: 47,654,777 non-coding RNA sequences with 32.11 billion nucleotides. In all panels, filled gray marks show sequences and open marks nucleotides. \SIpanel{a} Number of sequences and of nucleotides for each of the 33 annotated RNA types, on a log scale; the share of sequences is given on the right for types with at least 0.1\%. The square next to each type gives its color in Fig.~\ref{fig:overview}c; the darkest gray squares mark the rare types pooled there. \SIpanel{b} Shares of sequences and of nucleotides by taxonomic group, assigned through the NCBI Taxonomy\cite{ncbitaxonomy} identifiers of the source records; mixed groups, records that map to several groups; unknown, records without a taxonomy identifier. \SIpanel{c} Shares by source database: RNAcentral\cite{rnacentral}, Ensembl Genomes, Ensembl\cite{ensembl} and Rfam\cite{rfam}. In b and c, the labels give the share of sequences, then of nucleotides. \SIpanel{d} Length distribution, as the number of sequences in each of 59 logarithmic length bins from the shortest (16 nucleotides) to the longest sequence (8,192 nucleotides). Dashed lines mark the median length (402 nucleotides), the training context of 1,022 nucleotides (context) and the 95th percentile (2,183 nucleotides); sequences in the shaded range (21.6\% of the sequences, holding 62.3\% of the nucleotides) were cropped to a window of 1,022 nucleotides at a random position each time they were drawn in training. k, thousand; M, million; B, billion.}

\subsubsection{Supplementary Fig. 3 | RNA secondary structure prediction on the standard test sets and the four-level split.}
\SIfigure[SI-fig:folding]{\includegraphics[width=\linewidth,height=0.92\textheight,keepaspectratio]{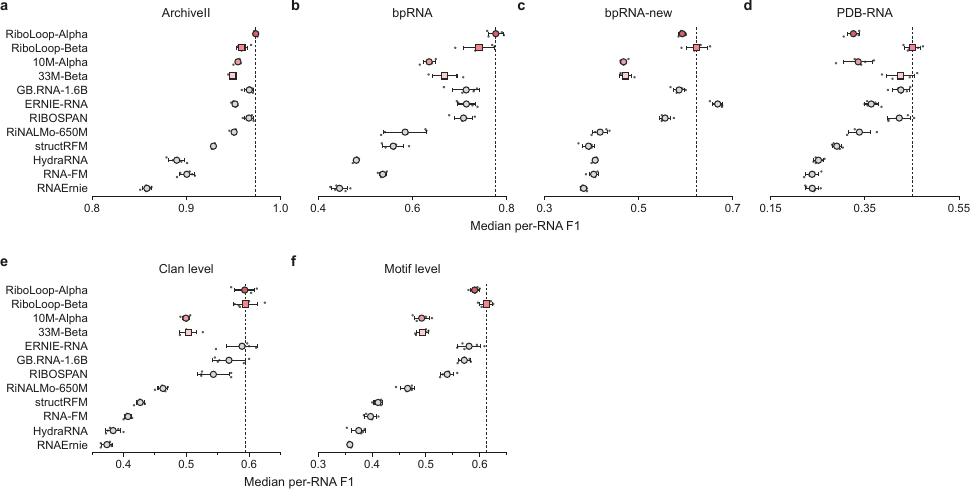}}{}
 {Median per-RNA F1 of the predicted base pairs, from a ResNet head trained on the frozen embeddings of each model (Methods). \SIpanel{a--d} Standard test sets of the RNA secondary structure benchmark\cite{rnallmfolding}: ArchiveII\cite{archiveii} (3,864 RNAs, five test folds pooled), bpRNA\cite{bprna} (1,305), bpRNA-new (5,401) and PDB-RNA (62). \SIpanel{e,f} Four-level split, on the same 4,577 test RNAs, with leakage controlled up to the Rfam\cite{rfam} clan level (e) and with groups of the RNA 3D Motif Atlas\cite{motifatlas} also held out (f). Large symbols, mean over five training seeds; horizontal bars, s.d. (hidden where shorter than the symbol); small dots, individual seeds. Dark red circle, RiboLoop-Alpha; red square, RiboLoop-Beta; paler circle and square, the smaller RiboLoop models 10M-Alpha and 33M-Beta; gray circles, benchmark models. Dashed lines, the better of RiboLoop-Alpha and RiboLoop-Beta. The panels of a row share one model order: the four RiboLoop models first, then the benchmark models by their mean rank over the panels of that row. Each x axis spans the data of its panel (a--d as in Fig.~\ref{fig:benchmarks}i). Values, including the mean per-RNA F1, are listed in Supplementary Data~\ref{SI-data:benchmarks}.}

\subsubsection{Supplementary Fig. 4 | Per-nucleotide secondary structure and RNA--protein interaction tasks of RNA-Scope.}
\SIfigure[SI-fig:scope-structure-interaction]{\includegraphics[width=\linewidth,height=0.92\textheight,keepaspectratio]{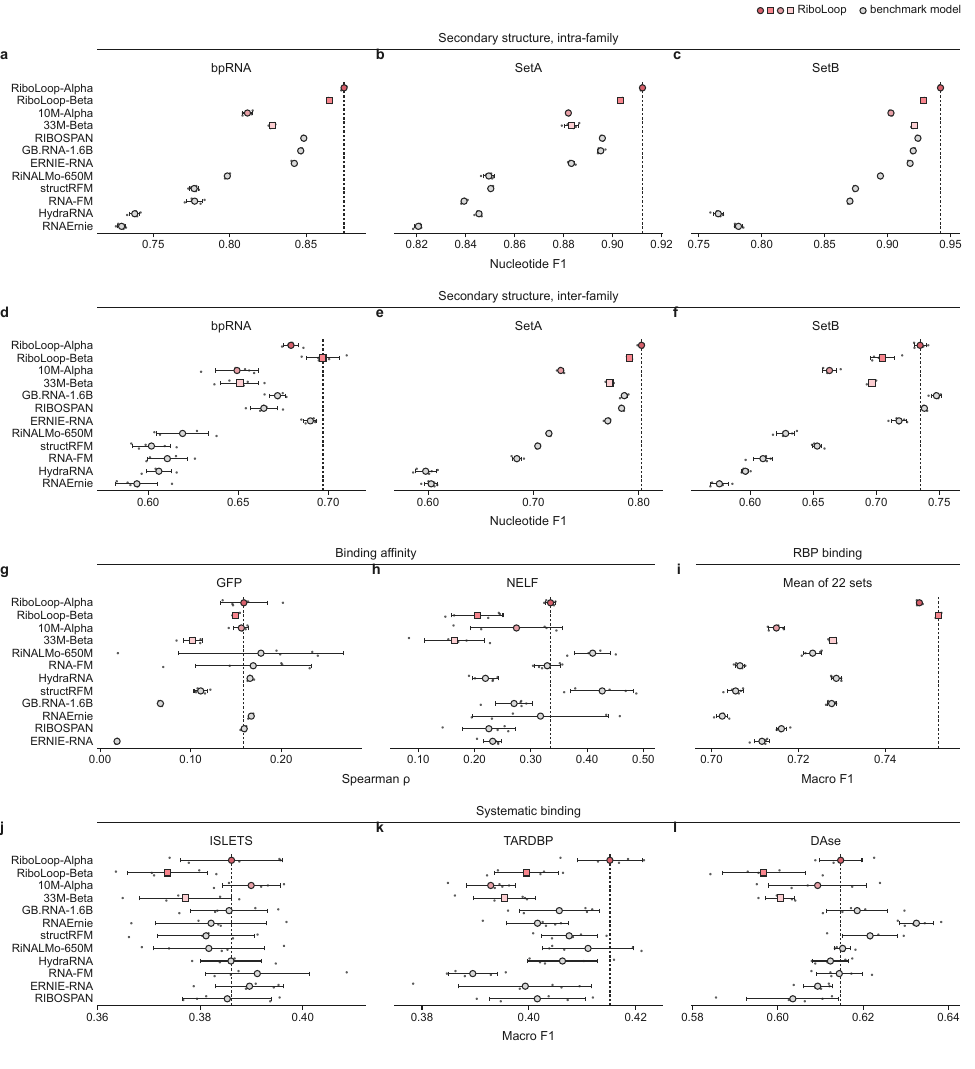}}{}
 {Scores of the default multilayer perceptron head of RNA-Scope\cite{rnascope} trained on the frozen embeddings of each model (Methods). \SIpanel{a--f} Per-nucleotide secondary structure: nucleotide F1 (F1 of paired nucleotides) on the bpRNA, SetA and SetB test RNAs from families seen in training (a--c, intra-family) and from families held out of training (d--f, inter-family). \SIpanel{g,h} Binding affinity on the GFP and NELF data sets (Spearman $\rho$). \SIpanel{i} Binary binding by RNA-binding proteins (RBPs): macro F1 averaged over the 22 data sets within each seed; the data sets are shown one by one in \SIfigref{\ref{SI-fig:scope-binding}}. \SIpanel{j--l} Systematic binding to the ISLETS, TARDBP and DAse targets (macro F1; four, four and three classes). Large markers, mean over five training seeds; error bars, one sample s.d.; small dark dots, individual seeds (spread vertically; error bars and seeds that fall within the marker are hidden behind it); dashed lines, the better of RiboLoop-Alpha and RiboLoop-Beta. Salmon markers, RiboLoop models (circles, Alpha; squares, Beta; paler, the small models 10M-Alpha and 33M-Beta); gray circles, benchmark models. X axes are scaled to each panel's data and start at zero only in g; compare distances only within a panel. All panels in a row share one model order: the four RiboLoop models first, then the benchmark models best first by their mean rank over that row's panels (ties broken by the higher mean score over those panels). Values are listed in Supplementary Data~\ref{SI-data:benchmarks}.}

\subsubsection{Supplementary Fig. 5 | RNA--protein binding on the 22 binary binding data sets of RNA-Scope.}
\SIfigure[SI-fig:scope-binding]{\includegraphics[width=\linewidth,height=0.92\textheight,keepaspectratio]{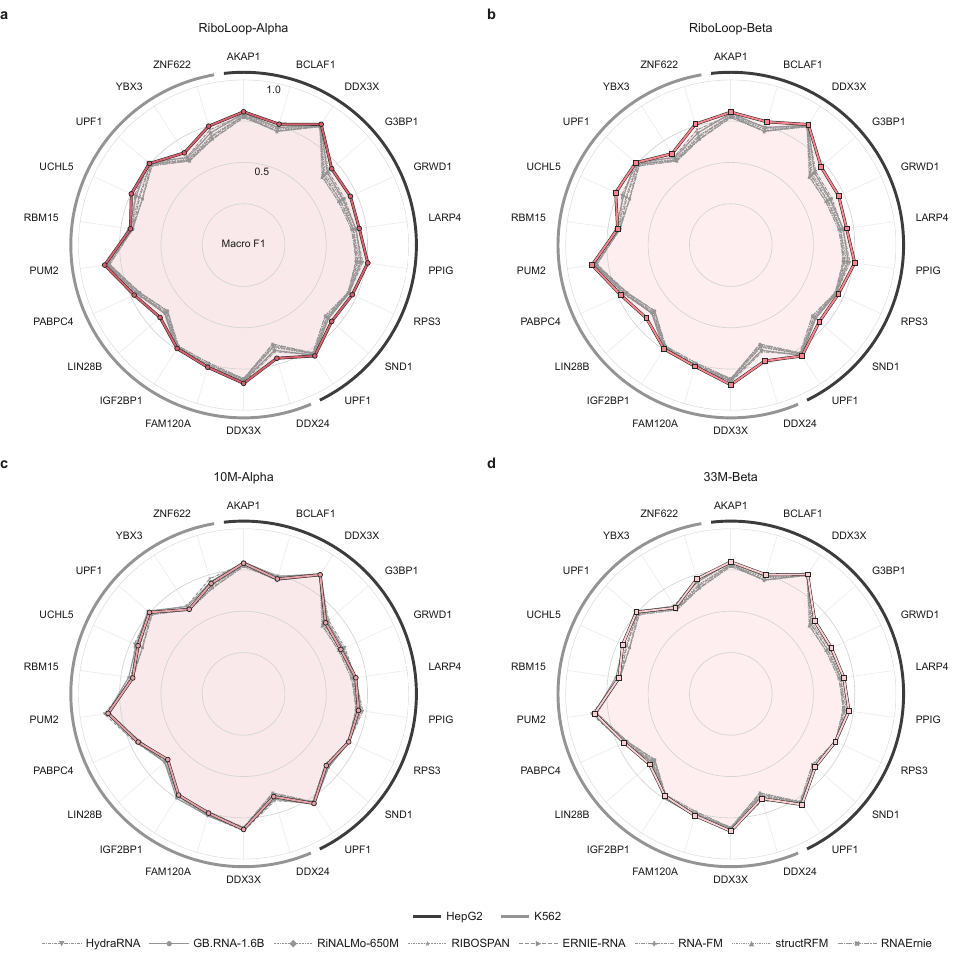}}{}
 {Macro F1 of each model on each binary binding data set of RNA-Scope\cite{rnascope} (mean over five training seeds). Each spoke is one data set, labeled by RNA-binding protein; the arcs outside the radar group the spokes by cell line (dark, HepG2, human hepatocellular carcinoma cells, clockwise from the top; mid gray, K562, human chronic myelogenous leukemia cells), proteins in alphabetical order within each group. The radial axis runs from 0 (center) to 1 (outer ring), with gray rings at 0.25, 0.5 and 0.75; the scale is labeled in a and is the same in b--d. \SIpanel{a--d} RiboLoop-Alpha (a, dark salmon, circles), RiboLoop-Beta (b, salmon, squares), 10M-Alpha (c, pale tint of dark salmon, circles) and 33M-Beta (d, pale tint of salmon, squares), each drawn as a filled polygon with a dark outline, together with the eight benchmark models as thin gray lines. The benchmark models lie within a few hundredths of each other on most data sets, so the gray lines mainly show their common range; the key, read left to right, gives the line style and marker of each benchmark model, best first by their mean over the 22 data sets. Seed s.d. is not drawn; means and s.d. for every model and data set are listed in Supplementary Data~\ref{SI-data:benchmarks}.}

\subsubsection{Supplementary Fig. 6 | RNA function tasks of RNA-Scope.}
\SIfigure[SI-fig:scope-function]{\includegraphics[width=\linewidth,height=0.92\textheight,keepaspectratio]{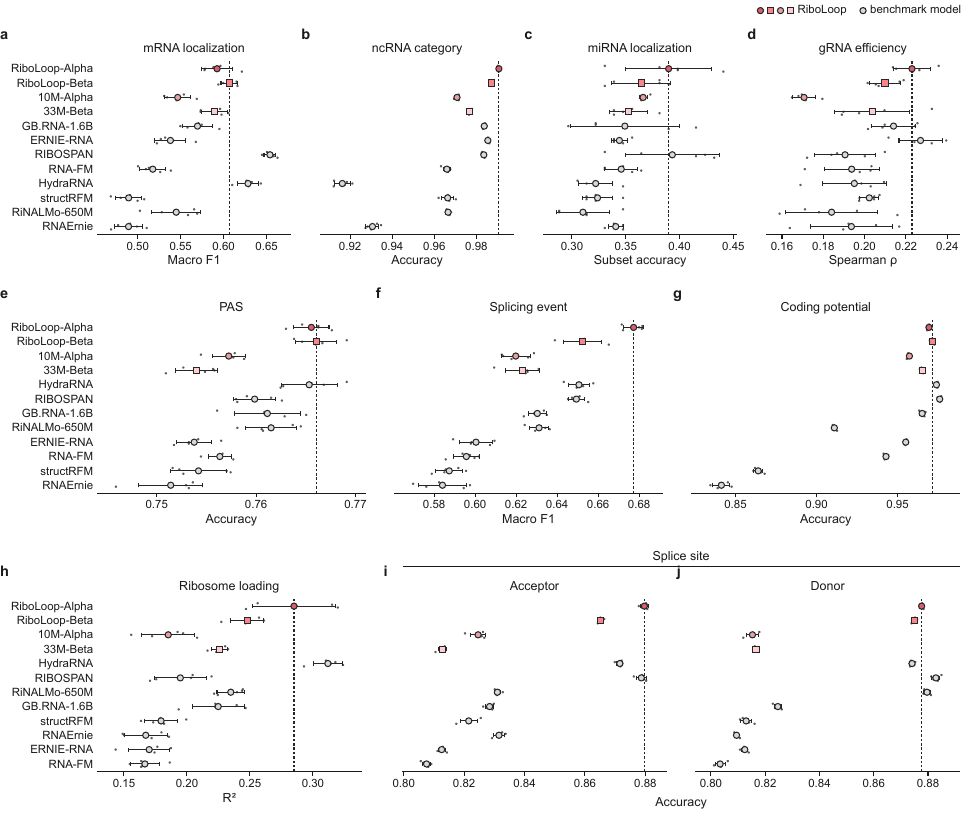}}{}
 {Scores of the default multilayer perceptron head of RNA-Scope\cite{rnascope} on the averaged frozen embeddings of each model (Methods). \SIpanel{a} mRNA subcellular localization (macro F1). \SIpanel{b} Non-coding RNA (ncRNA) category (accuracy). \SIpanel{c} MicroRNA (miRNA) subcellular localization (subset accuracy). \SIpanel{d} Guide RNA (gRNA) efficiency (Spearman $\rho$, mean over five cohorts within each seed). \SIpanel{e} Polyadenylation signal (PAS; accuracy). \SIpanel{f} Splicing event (macro F1). \SIpanel{g} Coding potential (accuracy). \SIpanel{h} Ribosome loading (coefficient of determination, $R^2$, for the mean ribosome load). \SIpanel{i,j} Splice site: acceptor and donor (accuracy). Panels e--g, i and j show the human test sets of heads trained on human data; The other species are in \SIfigref{\ref{SI-fig:scope-species}}a--q and the individual gRNA cohorts in \SIfigref{\ref{SI-fig:scope-species}}r--w; the Shkumatava cohort (w) is not part of the mean in d. Plot conventions as in \SIfigref{\ref{SI-fig:scope-structure-interaction}}; each row of panels (a--d, e--g, h--j) shares one model order, computed by the same rule. Values are listed in Supplementary Data~\ref{SI-data:benchmarks}.}

\subsubsection{Supplementary Fig. 7 | RNA function tasks of RNA-Scope by species and by cohort.}
\SIfigure[SI-fig:scope-species]{\includegraphics[width=\linewidth,height=0.92\textheight,keepaspectratio]{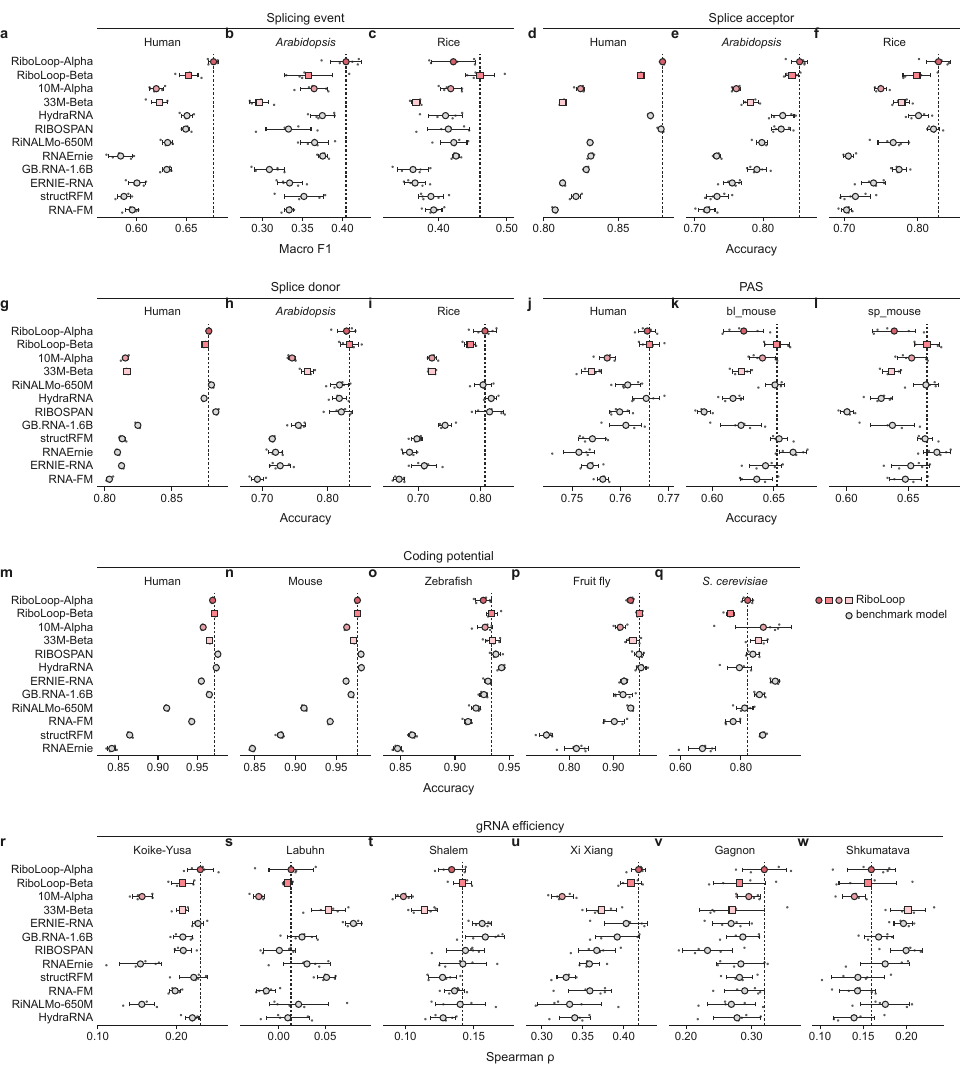}}{}
 {Prediction heads trained on human RNA-Scope\cite{rnascope} data and tested on human and other species (a--q), and guide RNA (gRNA) efficiency per cohort (r--w) (Methods). \SIpanel{a--i} Splicing event (a--c; macro F1), splice acceptor (d--f; accuracy) and splice donor (g--i; accuracy) on the human, \textit{Arabidopsis} and rice test sets. \SIpanel{j--l} Polyadenylation signal (PAS) accuracy on the human test set and on two mouse test sets, named bl\_mouse and sp\_mouse in RNA-Scope. \SIpanel{m--q} Coding potential accuracy on the human, mouse, zebrafish, fruit fly and \textit{Saccharomyces cerevisiae} (\textit{S. cerevisiae}) test sets. \SIpanel{r--w} Spearman $\rho$ between predicted and measured gRNA efficiency on the five test cohorts averaged in \SIfigref{\ref{SI-fig:scope-function}d} (r--v) and on the Shkumatava cohort (w; 162 guides), which is not part of that mean. Plot conventions as in \SIfigref{\ref{SI-fig:scope-structure-interaction}}. Models are ordered by the same rule, computed separately for each row of panels (a--f, g--l, m--q, r--w). Values are listed in Supplementary Data~\ref{SI-data:benchmarks}.}

\subsubsection{Supplementary Fig. 8 | RNA-ligand binding site prediction and RNA-protein binding preference.}
\SIfigure[SI-fig:ligprot]{\includegraphics[width=\linewidth,height=0.92\textheight,keepaspectratio]{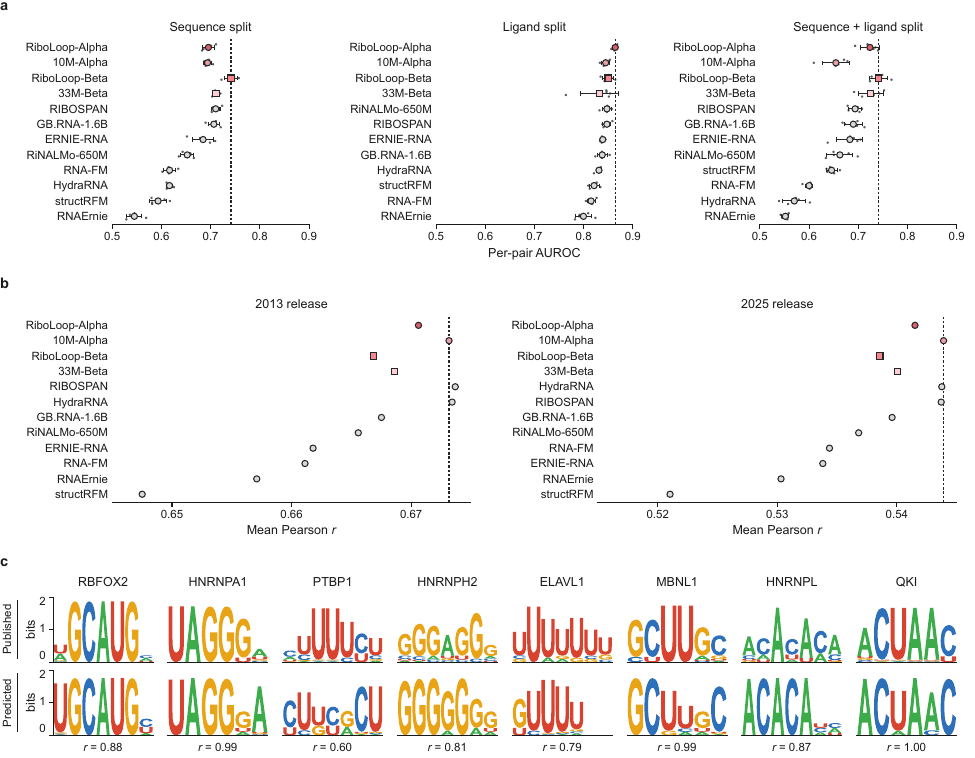}}{}
 {\SIpanel{a} Per-pair AUROC of the 12 models on the sequence, ligand and sequence + ligand splits of the RNA-ligand benchmark; models as in Fig.~\ref{fig:interact}b. \SIpanel{b} Mean Pearson correlation of the RNAcompete predictions over the 244 experiments of the 2013 release and the 176 experiments of the 2025 release; each model was trained once on all 420 experiments and evaluated on the SetB probes. \SIpanel{c} Published (top) and predicted (bottom) motifs of the eight proteins not shown in Fig.~\ref{fig:interact}g, with their correlation $r$. In a, large symbols show the mean over five training seeds, error bars the s.d. (hidden where shorter than the symbol) and small dots individual seeds; b shows one mean per model and release, without s.d. Circles, RiboLoop-Alpha (dark salmon) and 10M-Alpha (pale); squares, RiboLoop-Beta (salmon) and 33M-Beta (pale); gray circles, benchmark models. Dashed lines mark the highest-scoring of the four RiboLoop models of each plot. The two plots of b have their own x ranges, of equal width.}

\subsubsection{Supplementary Fig. 9 | The RNA binding interface data set: curation and distributions.}
\SIfigure[SI-fig:intfdata]{\includegraphics[width=\linewidth,height=0.92\textheight,keepaspectratio]{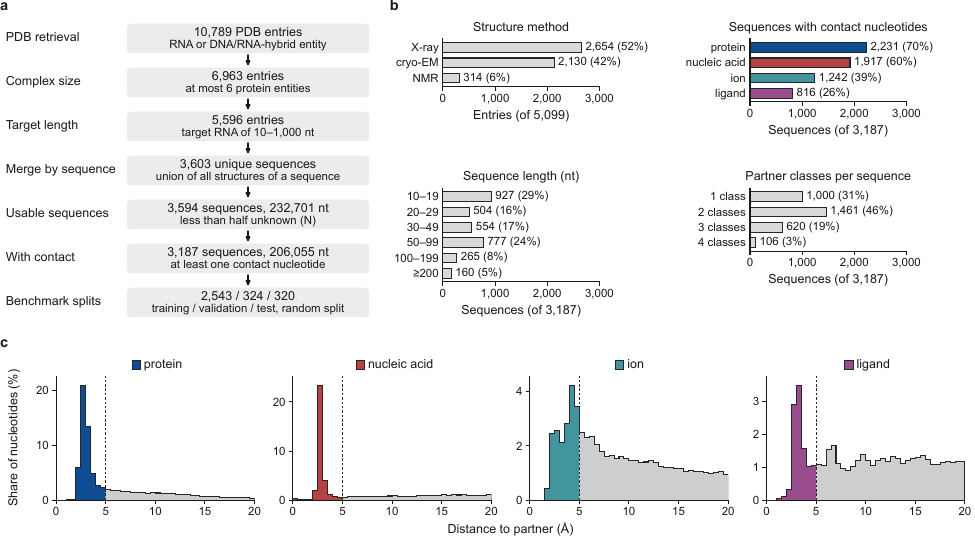}}{}
 {\SIpanel{a} Curation of the data set from the Protein Data Bank\cite{pdb}; each box gives the number of sequences left after the step. \SIpanel{b} Structure method of the PDB entries, sequence length, sequences with contact nucleotides for each partner class and number of partner classes per sequence. \SIpanel{c} Distance between a nucleotide and the nearest atom of a partner of the class, for the known nucleotides of each class; the dashed line is the 5~\AA{} contact cutoff. Panels b and c show the 3,187 sequences (206,055 nucleotides) of the benchmark set.}

\subsubsection{Supplementary Fig. 10 | RNA binding interface prediction.}
\SIfigure[SI-fig:interface]{\includegraphics[width=\linewidth,height=0.92\textheight,keepaspectratio]{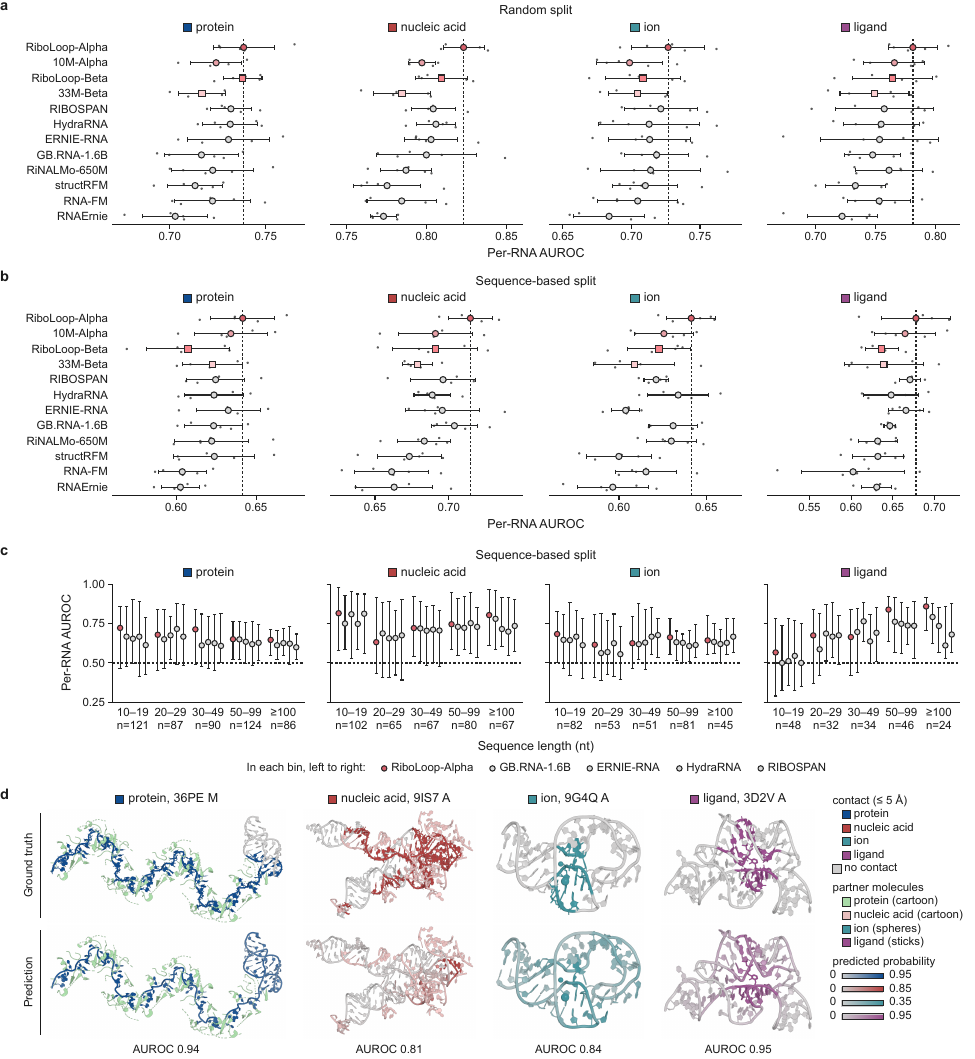}}{}
 {\SIpanel{a,b} Per-RNA AUROC of each partner class for the 12 models on the random (a) and the sequence-based (b) split; the runs of Fig.~\ref{fig:interact}i,j. Large markers show the mean over five training seeds, error bars the s.d. and small dots individual seeds; salmon markers, RiboLoop models (circles, Alpha; squares, Beta; paler, the small models 10M-Alpha and 33M-Beta); gray circles, benchmark models. Dashed lines mark the highest-scoring of the four RiboLoop models of each plot. Each plot has its own x range; compare models within a plot. \SIpanel{c} Per-RNA AUROC of RiboLoop-Alpha and the four best benchmark models against sequence length on the sequence-based split, one plot per partner class (averaged over the seeds in which the RNA is a test RNA): markers show the median per length bin (salmon, RiboLoop-Alpha; gray, the benchmark models, left to right in the order of the key) and error bars the interquartile range; n, number of RNAs. Dashed line, chance (AUROC 0.5). \SIpanel{d} Four test chains, one for each partner class: ground-truth contacts (top) and probability predicted by RiboLoop-Alpha (bottom), colored as in Fig.~\ref{fig:interact}k; the AUROC of the chain is given below it. Each prediction is colored from gray (0) to the class color at the chain's highest predicted probability rounded up to 0.05, the value at the right end of its ramp in the key (ramps from top to bottom: protein, nucleic acid, ion, ligand), so color intensity is not comparable between chains. Molecules in contact with the RNA are drawn for orientation in the colors of the key, identically in both rows, and are not predicted.}

\subsubsection{Supplementary Fig. 11 | Predictions per partner class for the chains in Fig.~\ref{fig:interact}k.}
\SIfigure[SI-fig:multiclass]{\includegraphics[width=\linewidth,height=0.92\textheight,keepaspectratio]{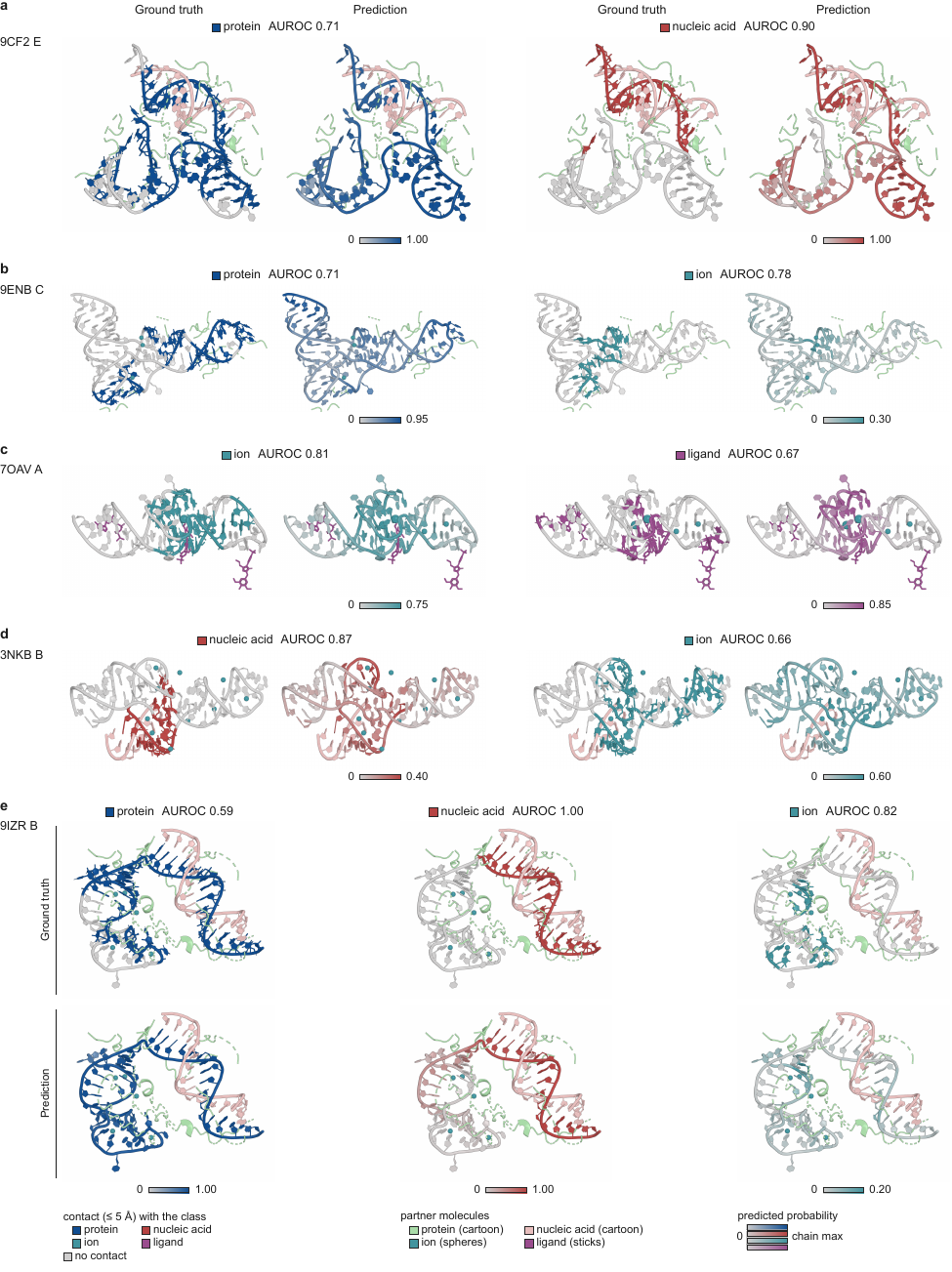}}{}
 {\SIpanel{a--d} Test chains with partners of two classes, one chain per panel. \SIpanel{e} Test chain with partners of three classes. For each partner class: the nucleotides in contact with a partner of the class (ground truth; heavy-atom distance $\leq$ 5~\AA{}) and the probability predicted by RiboLoop-Alpha for the class (prediction), side by side in a--d (the column titles at the top of a apply to a--d) and one above the other in e. Above each class are its name and the area under the receiver operating characteristic curve (AUROC) of the prediction for that class in that chain. A nucleotide that contacts several classes is colored in the panel of each of its classes; nucleotides without contact (ground truth) or with probability 0 (prediction) are gray. The molecules that the RNA is in contact with are drawn for orientation in fixed colors (legend below the panels) and are not predicted. Colors as in Fig.~\ref{fig:interact}k. Each class has its own color scale in each chain, from 0 to the value printed under the prediction (``chain max'' in the legend: the highest predicted probability of the class in that chain, rounded up to the next 0.05), so color intensities cannot be compared between panels.}

\subsubsection{Supplementary Fig. 12 | Function concepts gain strong single features within the first loops; structure and interaction concepts rarely do.}
\SIfigure[SI-fig:sae-loops]{\includegraphics[width=\linewidth,height=0.92\textheight,keepaspectratio]{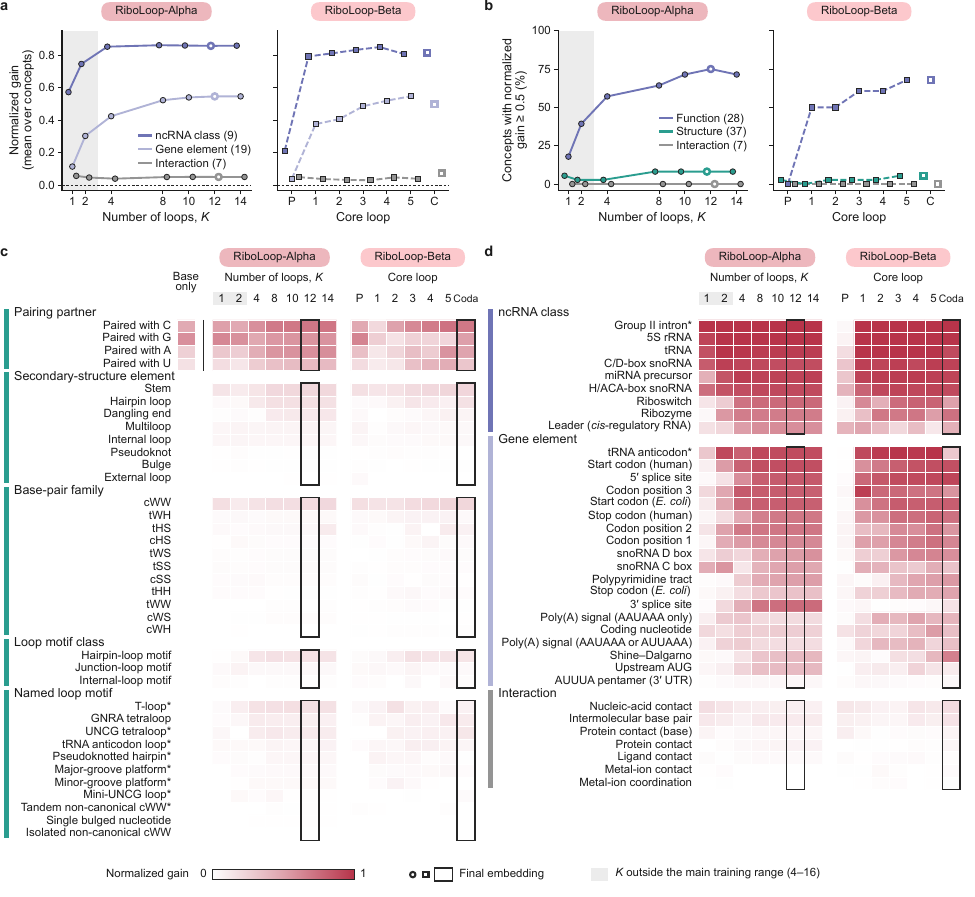}}{}
 {For each of the 72 concepts (Supplementary Data~\ref{SI-data:concepts}), one sparse autoencoder (SAE)\cite{sae} feature was chosen at each loop step and scored once on test data (Algorithm 1 in Methods; \SInoteref{\ref{SI-note:concepts}}). Normalized gain, (test AUPRC $-$ prevalence)/(1 $-$ prevalence): 0, a random ranking (dashed line in \SIpanel{a}); 1, a perfect ranking. RiboLoop-Alpha (left part of each panel; solid lines, circles): one SAE applied to runs with $K$ loops; light gray shading (in \SIpanel{c} and \SIpanel{d}, behind the column labels), $K$ outside the main training range of 4 to 16 loops. RiboLoop-Beta (right part; dashed lines, squares): one SAE after the Prelude (P), after each Core loop (1 to 5) and at the Coda (C). Open symbols and framed columns, final embedding (RiboLoop-Alpha $K = 12$; RiboLoop-Beta Coda). Colors mark concept groups: function, slate (gene elements, pale slate); structure, teal; interaction, gray. \SIpanel{a} Mean gain over the concepts of each category: ncRNA class and gene element (the two parts of the function group) and interaction (number of concepts in parentheses). \SIpanel{b} Percentage of the concepts of each group with a gain of at least 0.5. In \SIpanel{a} and \SIpanel{b}, lines are offset sideways. \SIpanel{c}, \SIpanel{d} Gain of every structure concept (\SIpanel{c}) and every function and interaction concept (\SIpanel{d}) at every step, in the categories of Supplementary Data~\ref{SI-data:concepts}; the strip beside each category marks its group; white, a gain of 0 or less. Base only, the base-only control of Methods. *, exploratory concept. Concept names and abbreviations are as in Supplementary Data~\ref{SI-data:concepts}; AUPRC, area under the precision--recall curve.}

\subsubsection{Supplementary Fig. 13 | Single sparse autoencoder features of RiboLoop-Beta for RNA structure, protein binding and the Shine--Dalgarno sequence.}
\SIfigure[SI-fig:sae-structure]{\includegraphics[width=\linewidth,height=0.92\textheight,keepaspectratio]{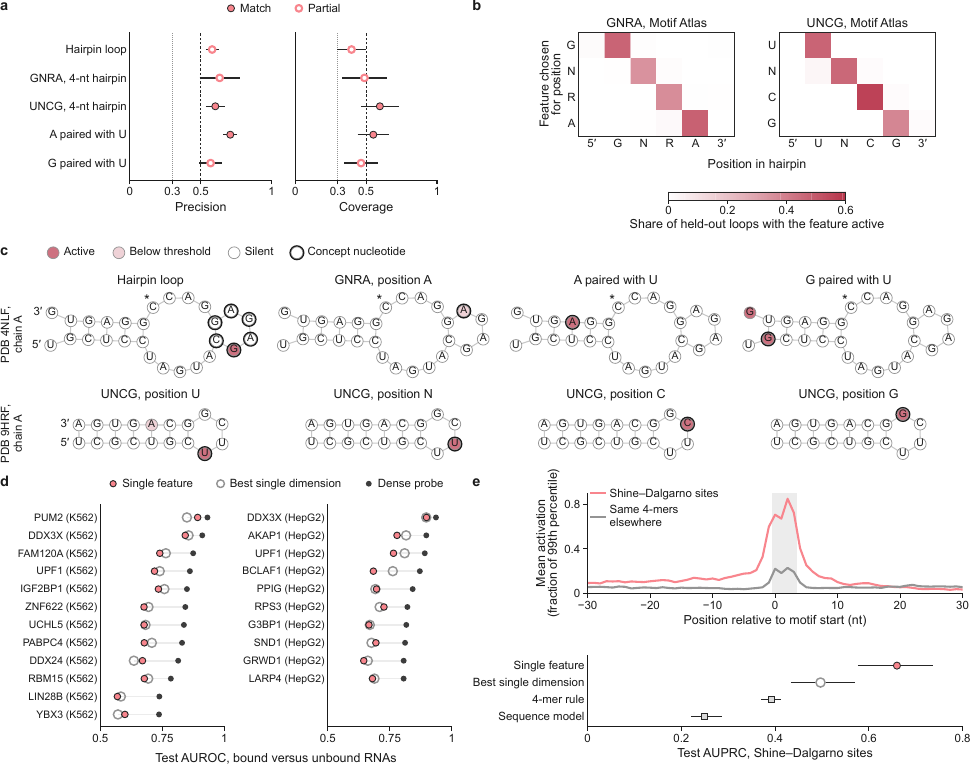}}{}
 {Features of the RiboLoop-Beta Core and Coda sparse autoencoders (SAEs)\cite{sae} of Fig.~\ref{fig:sae}a, chosen without test data and scored once on test data (\SInoteref{\ref{SI-note:concepts}}; features in Supplementary Data~\ref{SI-data:features}). \SIpanel{a} Five structure concepts on chains of the Protein Data Bank (PDB)\cite{pdb}, by five-fold cross-validation: points, mean precision and coverage of the chosen feature; bars, s.d. over the five test folds; filled, match; open, partial; dashed and dotted lines, 0.5 and 0.3. GNRA and UNCG, four-nucleotide hairpin loops with these sequences. \SIpanel{b} GNRA and UNCG hairpin loops of the RNA 3D Motif Atlas\cite{motifatlas} (453 and 71 held-out loops), with one feature chosen for each loop position (rows): share of held-out loops in which the feature is active at each position (columns; 5$'$ and 3$'$, the closing base pair), mean over the five test folds. \SIpanel{c} The features of \SIpanel{a} and \SIpanel{b} on two example chains: dark, active; light, below threshold; white, silent; rings, concept nucleotides; asterisk, a modified cytidine, drawn as C. \SIpanel{d} Test AUROC in 22 RNA-Scope\cite{rnascope} binding data sets of 20 RNA-binding proteins (Fig.~\ref{fig:benchmarks}l), ordered by the dense linear probe. \SIpanel{e} The Shine--Dalgarno sequence in \textit{Escherichia coli} gene windows (797 sites in 829 test windows). Top, mean activation of the feature around the sites and around the same 4-mers elsewhere; gray band, the motif. Bottom, test AUPRC; 4-mer rule, every occurrence of AGGA, GGAG or GAGG; sequence model, a logistic model of the 8 nucleotides on each side; whiskers, 95\% intervals from 1,000 resamples of genes. AUROC, area under the receiver operating characteristic curve; AUPRC, area under the precision--recall curve; HepG2 and K562, human hepatocellular carcinoma and chronic myelogenous leukemia cell lines; N, any nucleotide; R, A or G.}

\subsubsection{Supplementary Fig. 14 | RNA types separate within the first loop steps of both RiboLoop models.}
\SIfigure[SI-fig:loop-maps]{\includegraphics[width=\linewidth,height=0.92\textheight,keepaspectratio]{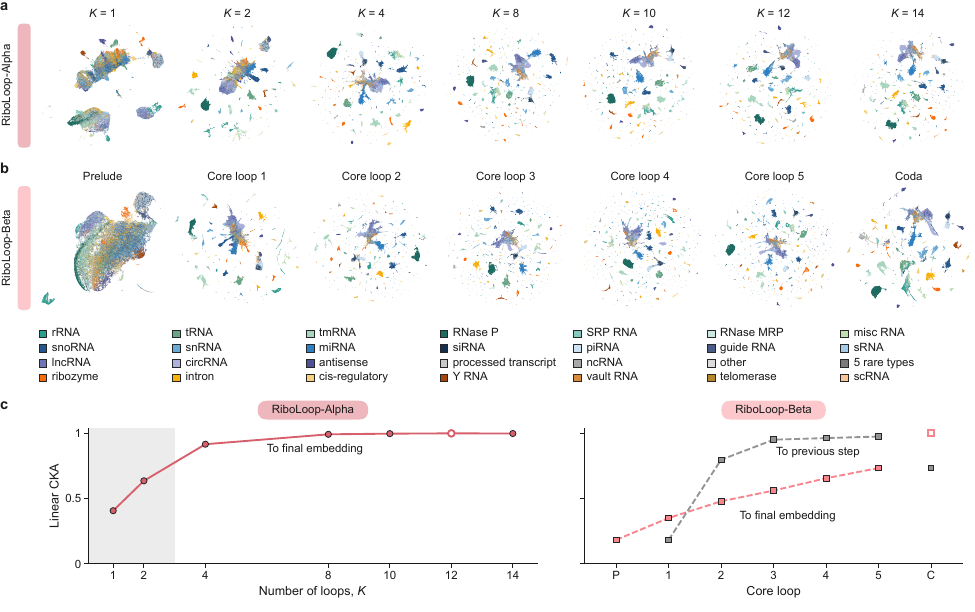}}{}
 {Uniform manifold approximation and projection (UMAP)\cite{umap} maps of the 100,000 corpus windows and RNA-type colors of Fig.~\ref{fig:overview}c, computed as in Fig.~\ref{fig:loop}a. \SIpanel{a} RiboLoop-Alpha, run separately with $K$ = 1, 2, 4, 8, 10, 12 and 14 loops; $K$ = 1 and 2 lie outside its main training range of 4 to 16. \SIpanel{b} RiboLoop-Beta, read in one pass after its Prelude, after each of its five Core loops and at its Coda. \SIpanel{c} Similarity of the embedding at each step to the final embedding (RiboLoop-Alpha at $K = 12$, RiboLoop-Beta at its Coda) and, for RiboLoop-Beta, to the embedding of the previous step (not for RiboLoop-Alpha, whose runs with different $K$ are separate): linear centered kernel alignment (CKA)\cite{cka} over the 100,000 windows, after scaling each embedding dimension to unit variance (a CKA of 1 means agreement up to a rotation and a common scale); shaded, $K$ outside the training range of RiboLoop-Alpha.}

\subsubsection{Supplementary Fig. 15 | Structure scores rise over more loop steps than protein-binding and function scores.}
\SIfigure[SI-fig:loop-readouts]{\includegraphics[width=\linewidth,height=0.92\textheight,keepaspectratio]{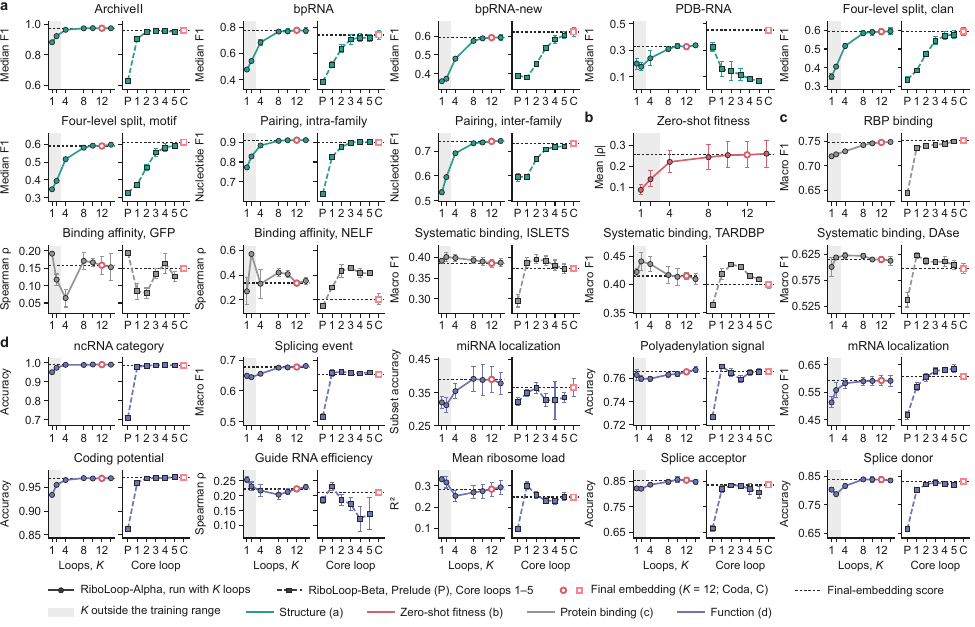}}{}
 {The 24 supervised readouts of Fig.~\ref{fig:benchmarks} (\SIpanel{a}, \SIpanel{c}, \SIpanel{d}), with the protocols and five training seeds of Fig.~\ref{fig:benchmarks} (Methods), and zero-shot fitness prediction (\SIpanel{b}), for RiboLoop-Alpha run separately with $K$ = 1, 2, 4, 8, 10, 12 and 14 loops (circles, solid lines; gray shading, $K$ outside its training range of 4 to 16 loops) and, in \SIpanel{a}, \SIpanel{c} and \SIpanel{d}, for RiboLoop-Beta read after its Prelude (P), each of its five Core loops and its Coda (C; squares, dashed lines). In \SIpanel{a}, \SIpanel{c} and \SIpanel{d}, points are means over the five training seeds and error bars are s.d. over the seeds. Line and symbol color marks the readout group, as in Fig.~\ref{fig:loop}c (structure, teal; protein binding, gray; function, slate); zero-shot fitness (\SIpanel{b}) is drawn in the RiboLoop-Alpha color. Open symbols mark the final embedding (RiboLoop-Alpha $K = 12$, RiboLoop-Beta Coda) and are ringed in the color of their model; dashed lines, the score of the final embedding. Fig.~\ref{fig:loop}c summarizes these readouts as medians relative to the final embedding. F1, harmonic mean of precision and recall. \SIpanel{a} Structure (8 readouts): median per-RNA F1 of secondary structure prediction on the ArchiveII, bpRNA, bpRNA-new and PDB-RNA test sets and on the four-level split at the clan and motif levels, and F1 of per-nucleotide pairing on the intra-family and inter-family test sets (mean of three data sets each). \SIpanel{b} Zero-shot fitness prediction by RiboLoop-Alpha with its masked-language-model head: absolute Spearman correlation between fitness scores and measured activity, averaged over the 31 non-coding RNAGym\cite{rnagym} assays as in Fig.~\ref{fig:benchmarks}{}b; error bars, 95\% confidence intervals from 10,000 resamples of assays within RNA types. RiboLoop-Beta is not shown, because its masked-language-model head reads only the output of its Coda. \SIpanel{c} Protein binding (6 readouts): macro F1 of binding in 22 data sets of 20 RNA-binding proteins (mean over data sets), Spearman $\rho$ of binding affinity to green fluorescent protein (GFP) and to negative elongation factor (NELF), and F1 of the three systematic-binding data sets. \SIpanel{d} Function (10 readouts): accuracy of non-coding RNA (ncRNA) category classification, macro F1 of splicing-event classification, subset accuracy of microRNA (miRNA) localization, accuracy of polyadenylation-signal prediction, F1 of mRNA localization, accuracy of coding-potential prediction, Spearman $\rho$ of guide RNA efficiency (mean of five data sets), coefficient of determination ($R^2$) of mean ribosome load, and accuracy of splice acceptor and splice donor sites (mean of three species each); splicing events, polyadenylation signals and coding potential on their human test sets.}

\newcommand{\SIms}[2]{\mbox{#1}\newline\mbox{\footnotesize $\pm$ #2}}
\newcommand{\SIci}[3]{\mbox{#1}\newline\mbox{\footnotesize #2 to #3}}

\begingroup\setlength{\SIrowdp}{2.43bp}
\subsubsection{Supplementary Table 1 | Models and pre-training data.}
\SIlabelnext{SI-tab:models}
\begin{SItable}[|>{\raggedright\arraybackslash}p{\SIcw{.20}}|>{\raggedright\arraybackslash}p{\SIcw{.46}}|>{\raggedright\arraybackslash}p{\SIcw{.34}}|]{3}{}{Parameters are those of the encoder without language-model head; $d$ is the embedding dimension. For each Transformer layer, the number of attention heads is given. The software environments are given in the last rows. RiboLoop-Alpha and RiboLoop-Beta are 100M-Alpha and 160M-Beta in the file names.}
 Model & Architecture & Pre-training data\\\hline
 RiboLoop-Alpha (100M-Alpha) & 95.3 M parameters; one Transformer layer (32 attention heads) shared over 12 loops; $d$ = 2,048 & 47.7 M ncRNA sequences (32.1 B nucleotides)\\\hline
 RiboLoop-Beta (160M-Beta) & 156.8 M; Transformer layers (20 attention heads): one prelude layer, a recurrent core of 6 layers applied 5 times, one coda layer; $d$ = 1,280 & as RiboLoop-Alpha\\\hline
 10M-Alpha & 9.0 M; one Transformer layer (20 attention heads) shared over 12 loops; $d$ = 640 & as RiboLoop-Alpha\\\hline
 33M-Beta & 33.1 M; Transformer layers (12 attention heads): one prelude layer, a recurrent core of 2 layers applied 5 times, one coda layer; $d$ = 768 & as RiboLoop-Alpha\\\hline
 RNA-FM\cite{rnafm} & 99.1 M; 12 Transformer encoder layers (20 attention heads); $d$ = 640 & 23.7 M ncRNA sequences (RNAcentral\cite{rnacentral})\\\hline
 ERNIE-RNA\cite{ernierna} & 85.1 M; 12 Transformer encoder layers (12 attention heads) with a base-pairing-informed attention bias; $d$ = 768 & 20.4 M ncRNA sequences (RNAcentral\cite{rnacentral})\\\hline
 RiNALMo-650M\cite{rinalmo} & 649.2 M; 33 Transformer encoder layers (20 attention heads); $d$ = 1,280 & $\sim$36 M ncRNA sequences (RNAcentral\cite{rnacentral}, Rfam\cite{rfam}, Ensembl\cite{ensembl})\\\hline
 GB.RNA-1.6B\cite{gbrna} & 1.6 B (1,607.4 M); 32 Transformer encoder layers (32 attention heads); $d$ = 2,048 & 42 M ncRNA sequences (RNAcentral\cite{rnacentral})\\\hline
 HydraRNA\cite{hydrarna} & 83.1 M; 12 layers: 10 Hydra layers (bidirectional state-space model, 32 heads of dimension 64, state size 64) and 2 multi-head attention layers (16 attention heads); $d$ = 1,024 & $\sim$28 M non-coding and protein-coding RNA sequences (RNAcentral\cite{rnacentral}, NCBI)\\\hline
 RIBOSPAN\cite{ribospan} (10K-15) & 1.6 B (1,607.4 M); 32 Transformer encoder layers (32 attention heads); $d$ = 2,048 & 67.6 M RNA sequences, 85.7 B nucleotides (RNAcentral\cite{rnacentral}, Ensembl and Ensembl Genomes\cite{ensembl})\\\hline
 RNAErnie\cite{rnaernie} & 85.5 M; 12 Transformer encoder layers (12 attention heads); $d$ = 768 & $\sim$23 M ncRNA sequences (RNAcentral\cite{rnacentral})\\\hline
 structRFM\cite{structrfm} & 85.5 M; 12 Transformer encoder layers (12 attention heads); $d$ = 768 & 21 M RNA sequence--structure pairs (RNAcentral\cite{rnacentral})\\\hline
 \multicolumn{3}{|>{\raggedright}p{\dimexpr\SItabw-2\tabcolsep-2\arrayrulewidth\relax}|}{\textbf{Software environments.} All embeddings for the prediction heads were computed in fp32 with TF32 disabled in evaluation mode on an NVIDIA L4 GPU and stored as float16.}\\\hline
 \multicolumn{3}{|>{\raggedright}p{\dimexpr\SItabw-2\tabcolsep-2\arrayrulewidth\relax}|}{\textbf{RiboLoop, RNA-FM, ERNIE-RNA, RiNALMo-650M, RNAErnie, structRFM:} Python 3.12.14, PyTorch\cite{pytorch} 2.15.0 (CUDA 13.2), transformers 5.22.1, NumPy 2.5.4; MultiMolecule\cite{multimolecule,multimoleculereport} 0.2.3 for the three ports.}\\\hline
 \multicolumn{3}{|>{\raggedright}p{\dimexpr\SItabw-2\tabcolsep-2\arrayrulewidth\relax}|}{\textbf{GB.RNA-1.6B:} Python 3.12, PyTorch 2.15.0 (CUDA 13.2), transformers 4.38.0, modelgenerator 0.1.3.post0, NumPy 1.26.4.}\\\hline
 \multicolumn{3}{|>{\raggedright}p{\dimexpr\SItabw-2\tabcolsep-2\arrayrulewidth\relax}|}{\textbf{RIBOSPAN:} Python 3.12, PyTorch 2.6.0 (CUDA 12.4), transformers 4.38.0, ribospan 1.0.0, NumPy 1.26.4.}\\\hline
 \multicolumn{3}{|>{\raggedright}p{\dimexpr\SItabw-2\tabcolsep-2\arrayrulewidth\relax}|}{\textbf{HydraRNA:} Python 3.9.25, PyTorch 2.3.1 (CUDA 11.8), transformers 4.44.0, NumPy 1.26.4; fairseq 0.12.2, mamba-ssm 2.2.2, flash-attn 2.6.1 and causal-conv1d 1.4.0 (official code) are installed in the same environment; the embeddings were computed with the PyTorch re-implementation.}\\\hline
\end{SItable}
\endgroup

\subsubsection{Supplementary Table 2 | Zero-shot fitness prediction, model size and inference throughput.}
\SIlabelnext{SI-tab:fitness}
\begingroup\setlength{\SIrowdp}{2.43bp}
\begin{SItablewide}[|>{\raggedright\arraybackslash}p{\SIcw{.28}}|>{\centering\arraybackslash}p{\SIcw{.20}}|>{\centering\arraybackslash}p{\SIcw{.24}}|>{\centering\arraybackslash}p{\SIcw{.28}}|]{4}{}{Zero-shot fitness on the 31 non-coding RNA assays of RNAGym\cite{rnagym}: absolute Spearman correlation between the fitness score (the wild-type-filled masked log-likelihood ratio) and the measured activity, computed for each assay. The mean of 31 assays is the measure of Figs.~\ref{fig:overview}f and~\ref{fig:benchmarks}b; it is given with its 95\% confidence interval (Methods). The generative RNA foundation model EVA-1.4B\cite{eva} and the DNA language model Evo~2 (7B and 40B)\cite{evo2} were scored by their autoregressive log-likelihood. Parameters are counted as in Fig.~\ref{fig:overview}f, over the whole released checkpoint (for some models including the language-model head), and therefore differ slightly from \SItabref{\ref{SI-tab:models}}. Throughput is the median number of 1,022-nucleotide RNAs scored per second at batch size 16 on a single H200 GPU, timed through the zero-shot scoring code; $\ddagger$, RNAErnie and structRFM read 510- and 512-nucleotide prefixes. EVA-1.4B and Evo~2 were timed with their autoregressive scoring on the forward strand only. For the mean, the highest value is in bold and the second highest underlined (ranked before rounding).}
  Model & Parameters (M) & Throughput (RNAs per s) & Mean of 31 assays\\\hline
  RiboLoop-Alpha & 99.5 & 120 & \SIci{\underline{0.255}}{0.193}{0.319}\\\hline
  RiboLoop-Beta & 158.5 & 117 & \SIci{\textbf{0.273}}{0.216}{0.334}\\\hline
  10M-Alpha & 9.4 & 275 & \SIci{0.195}{0.152}{0.242}\\\hline
  33M-Beta & 33.7 & 295 & \SIci{0.244}{0.183}{0.308}\\\hline
  RNA-FM & 99.5 & 122 & \SIci{0.146}{0.114}{0.180}\\\hline
  ERNIE-RNA & 86.3 & 299 & \SIci{0.213}{0.166}{0.261}\\\hline
  RiNALMo-650M & 650.9 & 42 & \SIci{0.169}{0.132}{0.209}\\\hline
  GB.RNA-1.6B & 1,611.6 & 69 & \SIci{0.210}{0.160}{0.262}\\\hline
  HydraRNA & 84.2 & 370 & \SIci{0.137}{0.116}{0.158}\\\hline
  RIBOSPAN & 1,611.6 & 81 & \SIci{0.189}{0.144}{0.238}\\\hline
  RNAErnie & 86.1 & 931$^{\ddagger}$ & \SIci{0.093}{0.068}{0.118}\\\hline
  structRFM & 86.1 & 1,484$^{\ddagger}$ & \SIci{0.169}{0.131}{0.212}\\\hline
  EVA-1.4B & 1,418.7 & 95 & \SIci{0.109}{0.080}{0.143}\\\hline
  Evo 2 (7B) & 6,581.7 & 23.0 & \SIci{0.189}{0.141}{0.238}\\\hline
  Evo 2 (40B) & 41,117.6 & 4.8 & \SIci{0.192}{0.141}{0.246}\\\hline
\end{SItablewide}
\endgroup

\subsubsection{Supplementary Table 3 | Phylogenetic signal in frozen embeddings of vertebrate mitochondrial RNAs.}
\SIlabelnext{SI-tab:phylo}
\begingroup\setlength{\SIrowdp}{2.43bp}
\begin{SItablewide}[|>{\raggedright\arraybackslash}p{\SIcw{.36}}|*{2}{>{\centering\arraybackslash}p{\SIcw{.32}}|}]{3}{}{Test-species results of the evolutionary study, on 19 orthologous mitochondrial RNAs (12S rRNA and 18 tRNAs) of vertebrate species from NCBI families not used to choose the distance readout. Quartet agreement is the share of 20,000 test quartets (5,000 within a family, an order, a class and above the class level) whose split from embedding distances agrees with the NCBI taxonomy\cite{ncbitaxonomy} (chance 1/3), averaged over the four strata, with the distances averaged over the 19 RNAs. Deep splits use only the quartets above the class level. The control is the RiboLoop-Beta architecture with random weights, averaged over five random initializations (its confidence intervals are those of the mean over the initializations). Below a value, its 95\% bootstrap confidence interval. Among the twelve RNA foundation models, the highest value of each column is in bold and the second highest underlined (ranked before rounding).}
  Model & Quartet agreement, 19 RNAs & Deep splits (above class)\\\hline
  RiboLoop-Alpha & \SIci{\textbf{0.866}}{0.861}{0.871} & \textbf{0.896}\\\hline
  RiboLoop-Beta & \SIci{0.861}{0.856}{0.865} & \underline{0.890}\\\hline
  10M-Alpha & \SIci{0.852}{0.847}{0.857} & 0.874\\\hline
  33M-Beta & \SIci{\underline{0.862}}{0.857}{0.867} & 0.883\\\hline
  RNA-FM & \SIci{0.832}{0.827}{0.838} & 0.850\\\hline
  ERNIE-RNA & \SIci{0.859}{0.855}{0.864} & 0.881\\\hline
  RiNALMo-650M & \SIci{0.853}{0.848}{0.858} & 0.868\\\hline
  GB.RNA-1.6B & \SIci{0.844}{0.839}{0.849} & 0.857\\\hline
  HydraRNA & \SIci{0.854}{0.849}{0.859} & 0.866\\\hline
  RIBOSPAN & \SIci{0.843}{0.838}{0.849} & 0.850\\\hline
  RNAErnie & \SIci{0.837}{0.832}{0.842} & 0.851\\\hline
  structRFM & \SIci{0.837}{0.832}{0.843} & 0.862\\\hline
  \multicolumn{3}{|l|}{\textit{Control}}\\\hline
  RiboLoop-Beta, random weights & \SIci{0.799}{0.793}{0.804} & 0.689\\\hline
\end{SItablewide}
\endgroup

\subsubsection{Supplementary Table 4 | Benchmark performance on three RNA interaction prediction tasks.}
\SIlabelnext{SI-tab:results}
\begingroup\setlength{\SIrowdp}{2.43bp}
\begin{SItablewide}[|>{\raggedright\arraybackslash}p{\SIcw{.19}}|*{3}{>{\centering\arraybackslash}p{\SIcw{.13}}|}>{\centering\arraybackslash}p{\SIcw{.16}}|*{2}{>{\centering\arraybackslash}p{\SIcw{.13}}|}]{7}{}{Mean $\pm$ s.d. over five seeds of the metric of each benchmark (per-pair AUROC for RNA-ligand binding site prediction, mean Pearson $r$ over the 420 experiments for RNA-protein binding preference and per-RNA AUROC averaged over the four classes for RNA binding interface prediction, 3,187 sequences); the s.d. is given below the mean. All models were trained with the parameters of \SItabref{\ref{SI-tab:config}}. In each column, the highest mean is in bold and the second highest underlined (ranked before rounding). RiboLoop-Alpha is 100M-Alpha and RiboLoop-Beta is 160M-Beta.}
  & \multicolumn{3}{c|}{RNA-ligand} & RNA-protein & \multicolumn{2}{c|}{RNA binding interface}\\\hline
  Model & Sequence split & Ligand split & Sequence + ligand split & RNAcompete & Random split & Sequence-based split\\\hline
  RiboLoop-Alpha & \mbox{0.695}\newline\mbox{\footnotesize $\pm$ 0.012} & \mbox{\textbf{0.864}}\newline\mbox{\footnotesize $\pm$ 0.005} & \mbox{0.724}\newline\mbox{\footnotesize $\pm$ 0.019} & \mbox{0.617}\newline\mbox{\footnotesize $\pm$ 0.000} & \mbox{\textbf{0.767}}\newline\mbox{\footnotesize $\pm$ 0.008} & \mbox{\textbf{0.669}}\newline\mbox{\footnotesize $\pm$ 0.012}\\\hline
  RiboLoop-Beta & \mbox{\textbf{0.741}}\newline\mbox{\footnotesize $\pm$ 0.013} & \mbox{\underline{0.850}}\newline\mbox{\footnotesize $\pm$ 0.012} & \mbox{\textbf{0.741}}\newline\mbox{\footnotesize $\pm$ 0.018} & \mbox{0.613}\newline\mbox{\footnotesize $\pm$ 0.001} & \mbox{\underline{0.755}}\newline\mbox{\footnotesize $\pm$ 0.017} & \mbox{0.639}\newline\mbox{\footnotesize $\pm$ 0.011}\\\hline
  10M-Alpha & \mbox{0.694}\newline\mbox{\footnotesize $\pm$ 0.007} & \mbox{0.845}\newline\mbox{\footnotesize $\pm$ 0.008} & \mbox{0.654}\newline\mbox{\footnotesize $\pm$ 0.027} & \mbox{0.619}\newline\mbox{\footnotesize $\pm$ 0.001} & \mbox{0.746}\newline\mbox{\footnotesize $\pm$ 0.011} & \mbox{\underline{0.654}}\newline\mbox{\footnotesize $\pm$ 0.016}\\\hline
  33M-Beta & \mbox{\underline{0.711}}\newline\mbox{\footnotesize $\pm$ 0.007} & \mbox{0.832}\newline\mbox{\footnotesize $\pm$ 0.038} & \mbox{\underline{0.725}}\newline\mbox{\footnotesize $\pm$ 0.025} & \mbox{0.615}\newline\mbox{\footnotesize $\pm$ 0.001} & \mbox{0.739}\newline\mbox{\footnotesize $\pm$ 0.013} & \mbox{0.637}\newline\mbox{\footnotesize $\pm$ 0.010}\\\hline
  RNA-FM & \mbox{0.617}\newline\mbox{\footnotesize $\pm$ 0.012} & \mbox{0.815}\newline\mbox{\footnotesize $\pm$ 0.008} & \mbox{0.600}\newline\mbox{\footnotesize $\pm$ 0.008} & \mbox{0.608}\newline\mbox{\footnotesize $\pm$ 0.001} & \mbox{0.741}\newline\mbox{\footnotesize $\pm$ 0.019} & \mbox{0.621}\newline\mbox{\footnotesize $\pm$ 0.023}\\\hline
  ERNIE-RNA & \mbox{0.685}\newline\mbox{\footnotesize $\pm$ 0.022} & \mbox{0.839}\newline\mbox{\footnotesize $\pm$ 0.005} & \mbox{0.683}\newline\mbox{\footnotesize $\pm$ 0.026} & \mbox{0.608}\newline\mbox{\footnotesize $\pm$ 0.001} & \mbox{0.750}\newline\mbox{\footnotesize $\pm$ 0.018} & \mbox{0.649}\newline\mbox{\footnotesize $\pm$ 0.008}\\\hline
  RiNALMo-650M & \mbox{0.652}\newline\mbox{\footnotesize $\pm$ 0.013} & \mbox{0.847}\newline\mbox{\footnotesize $\pm$ 0.009} & \mbox{0.663}\newline\mbox{\footnotesize $\pm$ 0.026} & \mbox{0.612}\newline\mbox{\footnotesize $\pm$ 0.000} & \mbox{0.746}\newline\mbox{\footnotesize $\pm$ 0.018} & \mbox{0.642}\newline\mbox{\footnotesize $\pm$ 0.003}\\\hline
  GB.RNA-1.6B & \mbox{0.707}\newline\mbox{\footnotesize $\pm$ 0.011} & \mbox{0.838}\newline\mbox{\footnotesize $\pm$ 0.010} & \mbox{0.690}\newline\mbox{\footnotesize $\pm$ 0.019} & \mbox{0.614}\newline\mbox{\footnotesize $\pm$ 0.000} & \mbox{0.746}\newline\mbox{\footnotesize $\pm$ 0.011} & \mbox{0.651}\newline\mbox{\footnotesize $\pm$ 0.007}\\\hline
  HydraRNA & \mbox{0.616}\newline\mbox{\footnotesize $\pm$ 0.007} & \mbox{0.831}\newline\mbox{\footnotesize $\pm$ 0.006} & \mbox{0.570}\newline\mbox{\footnotesize $\pm$ 0.023} & \mbox{\underline{0.619}}\newline\mbox{\footnotesize $\pm$ 0.001} & \mbox{0.751}\newline\mbox{\footnotesize $\pm$ 0.014} & \mbox{0.649}\newline\mbox{\footnotesize $\pm$ 0.007}\\\hline
  RIBOSPAN & \mbox{0.710}\newline\mbox{\footnotesize $\pm$ 0.009} & \mbox{0.847}\newline\mbox{\footnotesize $\pm$ 0.008} & \mbox{0.694}\newline\mbox{\footnotesize $\pm$ 0.013} & \mbox{\textbf{0.619}}\newline\mbox{\footnotesize $\pm$ 0.000} & \mbox{0.754}\newline\mbox{\footnotesize $\pm$ 0.018} & \mbox{0.653}\newline\mbox{\footnotesize $\pm$ 0.006}\\\hline
  RNAErnie & \mbox{0.545}\newline\mbox{\footnotesize $\pm$ 0.015} & \mbox{0.800}\newline\mbox{\footnotesize $\pm$ 0.017} & \mbox{0.552}\newline\mbox{\footnotesize $\pm$ 0.007} & \mbox{0.604}\newline\mbox{\footnotesize $\pm$ 0.002} & \mbox{0.720}\newline\mbox{\footnotesize $\pm$ 0.014} & \mbox{0.623}\newline\mbox{\footnotesize $\pm$ 0.012}\\\hline
  structRFM & \mbox{0.593}\newline\mbox{\footnotesize $\pm$ 0.017} & \mbox{0.821}\newline\mbox{\footnotesize $\pm$ 0.010} & \mbox{0.646}\newline\mbox{\footnotesize $\pm$ 0.011} & \mbox{0.595}\newline\mbox{\footnotesize $\pm$ 0.001} & \mbox{0.733}\newline\mbox{\footnotesize $\pm$ 0.013} & \mbox{0.632}\newline\mbox{\footnotesize $\pm$ 0.014}\\\hline
\end{SItablewide}
\endgroup

\subsubsection{Supplementary Table 5 | Data statistics of the pre-training corpus.}
\SIlabelnext{SI-tab:pretrain}
\begin{SItable}[|>{\raggedright\arraybackslash}p{\SIcw{.19}}|*{3}{>{\centering\arraybackslash}p{\SIcw{.16}}|}>{\centering\arraybackslash}p{\SIcw{.21}}|>{\centering\arraybackslash}p{\SIcw{.12}}|]{6}{}{The non-coding RNA (ncRNA) corpus by source database. Sequences contributed are the records of a database that passed the filters; a sequence held by several databases is counted once per database. Unique sequences are the distinct sequences after identical sequences from all databases are merged, each assigned to the first database in the order RNAcentral, Rfam, Ensembl and Ensembl Genomes; nucleotides and mean length refer to these sequences. Only in this database is the number of unique sequences that no other database holds. Clusters were built with MMseqs2\cite{mmseqs,linclust} at a sequence identity of 0.7 and a coverage of 0.8. Genomes are those that contributed sequences, with the number of genomes listed by Ensembl and Ensembl Genomes in parentheses (the remainder publish no ncRNA product). nt indicates nucleotides.}
 Database & Sequences collected & Unique sequences & Only in this database & Nucleotides & Mean length (nt)\\\hline
 RNAcentral\cite{rnacentral} & 45,991,631 & 45,991,625 & 36,972,258 & 30,518,518,062 & 664\\\hline
 Rfam\cite{rfam} & 10,164,231 & 415,010 & 413,117 & 46,586,598 & 112\\\hline
 Ensembl\cite{ensembl} & 3,829,282 & 415,372 & 415,347 & 883,362,871 & 2,127\\\hline
 Ensembl Genomes\cite{ensembl} & 4,402,560 & 832,770 & 832,770 & 665,718,714 & 799\\\hline
 Total & 64,387,704 & 47,654,777 & 38,633,492 & 32,114,186,245 & 674\\\hline
 \multicolumn{3}{|l|}{Clusters} & \multicolumn{3}{c|}{21,000,095}\\\hline
 \multicolumn{3}{|l|}{Genomes contributing (listed)} & \multicolumn{3}{c|}{33,256 (34,079)}\\\hline
\end{SItable}

\begingroup\setlength{\SIrowdp}{2.43bp}
\subsubsection{Supplementary Table 6 | Pre-training settings of the four RiboLoop models.}
\SIlabelnext{SI-tab:pretrainhp}
\begin{SItable}[|>{\raggedright\arraybackslash}p{\SIcw{.20}}|*{4}{>{\raggedright\arraybackslash}p{\SIcw{.20}}|}]{5}{}{All four models were trained with the masked-nucleotide objective (15\% of the positions selected, of which 80\% masked, 10\% replaced by a random token and 10\% unchanged), cluster-balanced sampling, random crops of 1,022 nucleotides, bfloat16 mixed precision and distributed data parallelism. An epoch is one cluster-balanced epoch (CBE; one sequence from every training cluster). Stored parameters include the masked-language-model head (\SItabref{\ref{SI-tab:models}} gives the encoder without it). Learning rates follow a cosine schedule from the peak (before the arrow) to the floor (after it). RiboLoop-Alpha and RiboLoop-Beta are 100M-Alpha and 160M-Beta in the file names.}
 Setting & RiboLoop-Alpha & RiboLoop-Beta & 10M-Alpha & 33M-Beta\\\hline
 Corpus & \multicolumn{4}{l|}{\leavevmode47.65 M sequences (32.11 B nucleotides), the same for all four models}\\\hline
 Blocks & one shared block applied $K$ times & Prelude 1, Core 6 (looped 5 times), Coda 1 & one shared block applied $K$ times & Prelude 1, Core 2 (looped 5 times), Coda 1\\\hline
 Width, heads, feed-forward width & 2,048; 32; 18,432 (GELU) & 1,280; 20; 3,392 (SwiGLU) & 640; 20; 5,120 (GELU) & 768; 12; 2,560 (SwiGLU)\\\hline
 Positions & learned absolute & rotary & learned absolute & rotary\\\hline
 Stored parameters & 99,502,233 & 158,454,297 & 9,423,961 & 33,691,161\\\hline
 Loops in training & $K$ drawn per optimizer step from $[2,8]$ (first 5\% of steps), $[4,12]$ (next 15\%) and $[4,16]$ (last 80\%), Beta(2,2) on the range & 5 & $K$ drawn per optimizer step from $[4,20]$, Beta(2,2) on the range & 5\\\hline
 Loops in the benchmarks & $K=12$ & 5 & $K=12$ & 5\\\hline
 Optimizer & AdamW, $\beta=(0.9, 0.95)$, weight decay 0.1, clipping 1.0 & AdamW, $\beta=(0.9, 0.95)$, weight decay 0.01, clipping 1.0 & AdamW, $\beta=(0.9, 0.98)$, weight decay 0.01, clipping 1.0 (final phase) & AdamW, $\beta=(0.9, 0.95)$, weight decay 0.01, clipping 1.0\\\hline
 Global batch (sequences) & 1,024 & 512 & 2,048 & 512\\\hline
 Learning rate (cosine schedule) & $3\times10^{-4}\rightarrow10^{-5}$ & $2\times10^{-4}\rightarrow2\times10^{-5}$ & $2\times10^{-4}\rightarrow5\times10^{-5}$ & $6\times10^{-4}\rightarrow6\times10^{-5}$\\\hline
 Total training epochs (CBE) & 20 & 20 & 20 & 20\\\hline
\end{SItable}
\endgroup

\subsubsection{Supplementary Table 7 | Notation.}
\SIlabelnext{SI-tab:notation}
\begingroup\setlength{\SIrowdp}{2.43bp}
\begin{SItable}[|>{\raggedright\arraybackslash}p{\SIcw{.24}}|>{\raggedright\arraybackslash}p{\SIcw{.76}}|]{2}{}{Symbols used in Methods, the Supplementary Figures and the Supplementary Notes, each with one meaning. Matrices are in upper case; one row of a matrix is one token or one nucleotide. Symbols that appear in only one task of Supplementary Note~\ref{SI-note:formulation} (for example $T$, $U$, $V$, $O$, $R$ and $X$) are defined there and used only there.}
 Symbol & Meaning\\\hline
\multicolumn{2}{|>{\raggedright}p{\dimexpr\SItabw-2\tabcolsep-2\arrayrulewidth\relax}|}{\textbf{Sequences and embeddings (Methods, Model architecture; Supplementary Note~\ref{SI-note:formulation})}}\\\hline
 $L$ & Number of nucleotides of an RNA (the start and end tokens are not counted)\\\hline
 $i$ & Nucleotide position, $i=1,\dots,L$\\\hline
 $d$ & Embedding dimension of an encoder (\SItabref{\ref{SI-tab:models}})\\\hline
 $E$ & Token embeddings of a sequence, one $d$-dimensional row per token, including the start and end tokens\\\hline
 $H$, $h_i$ & Encoder output; its rows at the nucleotide positions are the nucleotide embeddings, $H=(h_1,\dots,h_L)^{\top}\in\mathbb{R}^{L\times d}$, with $h_i$ the embedding of nucleotide $i$\\\hline
\multicolumn{2}{|>{\raggedright}p{\dimexpr\SItabw-2\tabcolsep-2\arrayrulewidth\relax}|}{\textbf{Looped encoders (Methods, Model architecture; Supplementary Fig.~\ref{SI-fig:architecture})}}\\\hline
 $K$, $k$ & Loop count of RiboLoop-Alpha ($K=12$ unless stated otherwise in Methods) and loop index ($k=0,\dots,K-1$; $k=0,\dots,4$ for the Core of RiboLoop-Beta)\\\hline
 $Z_k$ & State after $k$ loops, one row per token; $Z_0$ is the initial state\\\hline
 $Z'$, $Z''$ & States inside a block, after the attention branch and after the MLP branch (equation~1 of Methods); one RiboLoop-Beta block maps $Z$ to $Z''$\\\hline
 $f_\theta$, $\theta$ & Shared block of RiboLoop-Alpha and its parameters\\\hline
 $E_{\mathrm{pos}}$ & Learned absolute position embeddings of RiboLoop-Alpha\\\hline
 $\gamma_1$, $\gamma_2$ & Per-channel residual scales (LayerScale) of RiboLoop-Alpha\\\hline
 $s_{\mathrm{attn}}$, $s_{\mathrm{mlp}}$, $s_{\mathrm{state}}$ & Attention, MLP and state gates of RiboLoop-Alpha, set by the interval conditioner from the loop interval $(k/K,(k+1)/K)$\\\hline
 $f_{\mathrm{pre}}$, $f_{\theta_1},\dots,f_{\theta_6}$, $f_{\mathrm{coda}}$ & Prelude block, the six Core blocks (with parameters $\theta_1$ to $\theta_6$) and Coda block of RiboLoop-Beta\\\hline
 LN, Attn, MLP, Linear & Layer normalization (each occurrence with its own parameters); multi-head attention, with $\mathrm{Attn}(A,B)$ taking queries from $A$ and keys and values from $B$, and $\mathrm{Attn}(A)=\mathrm{Attn}(A,A)$; multilayer perceptron; linear layer\\\hline
 $\odot$, $\circ$, $\sigma$ & Element-wise product ($d$-dimensional vectors broadcast over positions), composition of functions, logistic sigmoid\\\hline
\multicolumn{2}{|>{\raggedright}p{\dimexpr\SItabw-2\tabcolsep-2\arrayrulewidth\relax}|}{\textbf{Pre-training (Methods, Pretraining objective)}}\\\hline
 $n$ & Index of a sequence in a mini-batch, and of a pair, probe or RNA in Supplementary Note~\ref{SI-note:formulation}\\\hline
 $x_n$, $\tilde{x}_n$ & Sequence $n$ of a mini-batch and its masked copy\\\hline
 $\mathcal{M}$ & Set of selected (masked) positions $(n,i)$ of a mini-batch\\\hline
 $p(\cdot\mid\tilde{x}_n)$ & Distribution over the vocabulary predicted by the masked-language-model head at a position\\\hline
 $\mathcal{L}$ & Masked-nucleotide loss; $\mathcal{L}_{\mathrm{lig}}$, $\mathcal{L}_{\mathrm{prot}}$ and $\mathcal{L}_{\mathrm{int}}$ are the losses of the three interaction heads\\\hline
 $K_{\min}$, $K_{\max}$, $u$ & Range of the loop count drawn in training and the draw $u$ from a beta distribution with both shape parameters equal to 2\\\hline
\multicolumn{2}{|>{\raggedright}p{\dimexpr\SItabw-2\tabcolsep-2\arrayrulewidth\relax}|}{\textbf{Downstream heads (Supplementary Note~\ref{SI-note:formulation}) and sparse autoencoders (Fig.~\ref{fig:overview}b)}}\\\hline
 $g_\phi$, $\phi$ & Prediction head trained on the frozen embeddings $H$, and its parameters\\\hline
 $y$, $p$ & Label and predicted probability of an item (indices as in Supplementary Note~\ref{SI-note:formulation})\\\hline
 $h$, $z$, $\hat{h}$ & Input of a sparse autoencoder at one nucleotide, its sparse code and its reconstruction\\\hline
 $W_{\mathrm{enc}}$, $b_{\mathrm{enc}}$, $W_{\mathrm{dec}}$, $b_{\mathrm{dec}}$, $D$ & Encoder and decoder weights and biases of a sparse autoencoder, and its number of features ($D=16d$)\\\hline
 $\pi$ & Prevalence, the share of positive units of a concept in one split\\\hline
\end{SItable}
\endgroup

\subsubsection{Supplementary Table 8 | Settings of the analyses and benchmarks of Figs.~\ref{fig:overview} and \ref{fig:benchmarks}.}
\SIlabelnext{SI-tab:benchconfig}
\begin{SItable}[|>{\raggedright\arraybackslash}p{\SIcw{.17}}|>{\raggedright\arraybackslash}p{\SIcw{.20}}|>{\raggedright\arraybackslash}p{\SIcw{.63}}|]{3}{}{All 12 models used the settings listed here unless a row names the models; the input dimension $d$ of a head follows the embedding size of the encoder (\SItabref{\ref{SI-tab:models}}).}
 Benchmark & Item & Setting\\\hline
 All benchmarks & Encoders & Frozen; one embedding per nucleotide from the last layer. RiboLoop-Alpha and 10M-Alpha run $K$ = 12 loops; the Core of RiboLoop-Beta and 33M-Beta is looped five times. RIBOSPAN is RIBOSPAN-10K-15 in every benchmark.\\\hline
 RNA-Scope\cite{rnascope} & Head architecture & Released default: linear ($d$ $\rightarrow$ 2,048), ReLU and a linear layer with one output per class or target, on the nucleotide embeddings averaged over the RNA (sequence-level tasks) or on each nucleotide (secondary structure). RNAs are cut to their first 1,022 nucleotides (510 for RNAErnie and 512 for structRFM).\\\hline
  & Loss & Cross-entropy for single-label classification, binary cross-entropy for multi-label localization and nucleotide pairing, mean squared error for regression.\\\hline
  & Optimization & AdamW\cite{adamw}; learning rate $10^{-4}$; weight decay 0.01; batch size 12.\\\hline
  & Stopping & At most 400 epochs; patience 11; weights of the epoch with the best validation score.\\\hline
  & Corrections & The released trainers were run with three corrections: the ncRNA category trainer reads the validation split under its released name, every trainer keeps the epoch with the best (not the worst) validation score, and mRNA localization thresholds each label at a sigmoid of 0.5.\\\hline
 RNA secondary structure\cite{rnallmfolding} & Head architecture & Released ResNet: linear ($d$ $\rightarrow$ 32); outer concatenation into a pair map with 64 channels; two residual bottleneck blocks (64 channels, instance normalization, ReLU); 3 $\times$ 3 convolution to one logit per nucleotide pair, symmetrized.\\\hline
  & Loss & Two-class cross-entropy over nucleotide pairs; class weights 0.1 (unpaired) and 1.0 (paired).\\\hline
  & Optimization & Adam; learning rate $10^{-4}$; batch size 4.\\\hline
  & Stopping & Exactly 15 epochs; weights of the last epoch, no validation-based selection.\\\hline
  & Evaluation & A pair is predicted when its probability exceeds 0.5; strict F1 of exact base pairs per RNA.\\\hline
 Zero-shot fitness\cite{rnagym} & Score & Wild-type-filled masked log-likelihood ratio: each mutated site is masked on its own in the wild-type sequence, and a variant scores the sum over its mutated sites of $\log p(\text{mutant base})-\log p(\text{wild-type base})$. Evo~2 (7B and 40B)\cite{evo2}: mean autoregressive log-likelihood, averaged over the forward and reverse-complement strands; official checkpoints, both in bfloat16, and the input projection layers of Evo~2 (40B) in 8-bit floating point (FP8), as its released code requires. EVA-1.4B\cite{eva}: mean autoregressive log-likelihood of the RNA sequence, forward direction only; official checkpoint EVA-1.4B-CLM in bfloat16, without RNA-type or species tags.\\\hline
  & Metric & $|\text{Spearman }\rho|$ per assay; mean over the 31 assays (Figs.~\ref{fig:overview}f and~\ref{fig:benchmarks}b). 95\% confidence intervals from 10,000 paired bootstrap resamples of assays, stratified by RNA type.\\\hline
  & Throughput & 64 RNAs of 1,022 nucleotides (prefixes of 510 for RNAErnie and 512 for structRFM; forward strand only for Evo~2), batch size 16, one model at a time on one H200 NVL GPU in bfloat16 (RNAErnie in float32; the input projection layers of Evo~2 (40B) in FP8); 20 warm-up calls, then the median of five timing windows of at least 3 s.\\\hline
 Map of RNA types (Fig.~\ref{fig:overview}c) & Projection & RiboLoop-Beta only; 100,000 windows, each the mean of its final-layer nucleotide embeddings; truncated singular value decomposition to 50 dimensions, L2 normalization, UMAP\cite{umap,umapjoss} with cosine distance, 15 neighbors and minimum distance 0.1 (seed 0).\\\hline
  Evolutionary analysis (Fig.~\ref{fig:overview}d) & Data & 19 orthologous mitochondrial RNAs (12S rRNA and 18 tRNAs) of 4,998 vertebrate species from RefSeq\cite{refseq}; development and test species from disjoint NCBI families\cite{ncbitaxonomy}.\\\hline
   & Readout & Per RNA, the mean embedding over the whole sequence or over eight relative-position segments; raw, centered, z-scored or whitened; cosine or Euclidean distance. Chosen per model on development species, separately for tree topology and molecular clock.\\\hline
   & Tree topology & 20,000 test quartets (5,000 per stratum: within a family, an order, a class and above the class level). The distances of each RNA are scaled to a mean of 1 and averaged over the 19 RNAs; a quartet agrees when its split from distances matches the NCBI taxonomy. Mean over the four strata.\\\hline
   & Molecular clock & 242 test species; Spearman correlation between embedding distance and TimeTree\cite{timetree} divergence time for each anchor species, averaged over the anchors. Readout chosen on a separate panel of 240 development species.\\\hline
   & Control & RiboLoop-Beta architecture with random weights; five random initializations, scored like the trained models and averaged.\\\hline
   & Uncertainty & 95\% percentile bootstrap intervals from 2,000 resamples of quartets or of anchor species.\\\hline
\end{SItable}

\subsubsection{Supplementary Table 9 | Head architectures and training parameters of the three benchmarks.}
\SIlabelnext{SI-tab:config}
\begin{SItable}[|>{\raggedright\arraybackslash}p{\SIcw{.17}}|>{\raggedright\arraybackslash}p{\SIcw{.20}}|>{\raggedright\arraybackslash}p{\SIcw{.63}}|]{3}{}{For each benchmark, all 12 models used the head architecture and the training parameters listed here; the input dimension $d$ of the head follows the embedding size (640, 768, 1,024, 1,280 or 2,048).}
 Benchmark & Item & Setting\\\hline
 RNA-ligand & Head architecture & RNA: layer normalization, linear projection to 128 dimensions, dropout. Ligand: 2,048-bit Morgan fingerprint\cite{rdkit} (radius 2), MLP (2,048 $\rightarrow$ 512 $\rightarrow$ 4 $\times$ 128), four ligand tokens. One cross-attention block (4 heads; nucleotides as queries), feed-forward layer (128 $\rightarrow$ 256 $\rightarrow$ 128) and residual connections with layer normalization; linear output (one logit per nucleotide).\\\hline
  & Parameters & 1.53 M ($d$ = 640) to 1.71 M ($d$ = 2,048).\\\hline
  & Loss & Binary cross-entropy.\\\hline
  & Optimization & AdamW\cite{adamw}; learning rate $10^{-3}$; weight decay $10^{-2}$; batch size 16 pairs; dropout 0.2; gradient-norm clipping at 1.0.\\\hline
  & Stopping & Validation pooled AUROC; patience 15, at most 200 epochs; weights of the best epoch.\\\hline
 RNA-protein & Head architecture & Layer normalization; position-wise network (linear $d$ $\rightarrow$ 256 $\rightarrow$ 256); one Transformer encoder layer (4 heads, width 256, feed-forward width 512); attention pooling with four learned queries; layer normalization, dropout and a linear layer with 420 outputs.\\\hline
  & Parameters & 1.46 M ($d$ = 640) to 1.82 M ($d$ = 2,048).\\\hline
  & Loss & Mean squared error on the z-scored scores\cite{residualbind} of the probe spots with a score.\\\hline
  & Optimization & AdamW; learning rate $10^{-3}$ with one epoch of warm-up and cosine decay; weight decay 0.01; batch size 256 spots; dropout 0.1; gradient-norm clipping at 1.0.\\\hline
  & Stopping & Validation mean Pearson $r$; 30 epochs, patience 4; weights of the best epoch.\\\hline
 RNA binding interface & Head architecture & Standardized input; bidirectional GRU (one layer, 512 units per direction); dropout; linear layer with four outputs and sigmoid.\\\hline
  & Loss & Binary cross-entropy over known (nucleotide, class) pairs.\\\hline
  & Optimization & AdamW; learning rate $10^{-3}$; weight decay $10^{-2}$; batches of whole sequences (8,192 tokens); dropout 0.2.\\\hline
  & Stopping & Validation pooled AUROC averaged over the four classes; patience 8, at most 100 epochs; weights of the best epoch.\\\hline
\end{SItable}

\begingroup\setlength{\SIrowdp}{2.43bp}
\subsubsection{Supplementary Table 10 | Training of the sparse autoencoders and the classifiers of Fig.~\ref{fig:sae}f.}
\SIlabelnext{SI-tab:sae-training}
\begin{SItable}[|>{\raggedright\arraybackslash}p{\SIcw{.40}}|>{\raggedright\arraybackslash}p{\SIcw{.60}}|]{2}{}{TopK sparse autoencoders\cite{topksae} (SAEs) on the nucleotide embeddings of the frozen RiboLoop models (Methods). Explained variance, one minus the summed squared reconstruction error divided by the summed squared deviation of the embeddings from their mean, on the 2.0 million validation nucleotides. Core loop 5 is the Core site of Fig.~\ref{fig:sae}; the Coda site reads the final embedding. The explained variance of RiboLoop-Alpha was measured at $K$ = 4, 8, 12 and 16, inside its training range. AuxK, auxiliary loss on the largest pre-activations of inactive features\cite{topksae}.}
 Setting & Value\\\hline
 \multicolumn{2}{|l|}{\textbf{Architecture and data}}\\\hline
 Features per SAE & 20,480 for RiboLoop-Beta and 32,768 for RiboLoop-Alpha (16 times the embedding dimension)\\\hline
 Active features per nucleotide & 64 (TopK)\\\hline
 Training data & One pass over 409,601,402 nucleotides of 1,292,829 windows ($\leq$ 1,022 nucleotides) from the training partition of the pretraining corpus\\\hline
 Validation data & 2,001,771 nucleotides of 6,387 windows from the validation partition\\\hline
 Loop count of RiboLoop-Alpha & Drawn per batch of sequences from the distribution of the last pretraining phase (a beta distribution with both shape parameters equal to 2, scaled to 4 to 16 loops)\\\hline
 \multicolumn{2}{|l|}{\textbf{Optimization}}\\\hline
 Loss & Summed squared reconstruction error + AuxK with weight 1/32 (up to 512 auxiliary features; a feature counts as inactive after 10,000 updates without activation)\\\hline
 Optimizer & Adam ($\beta_1=0.9$, $\beta_2=0.999$), constant learning rate $1\times10^{-5}$, gradient norm clipped at 1\\\hline
 Batch & 4,096 nucleotides (about 100,000 updates)\\\hline
 Initialization & Encoder initialized as the transpose of the decoder, $b_{\mathrm{enc}}$ at zero; $b_{\mathrm{dec}}$ set to the mean of 65,536 training embeddings\\\hline
 Decoder & Columns kept at unit norm\\\hline
 Precision & Frozen model in bfloat16, SAE in float32\\\hline
 \multicolumn{2}{|l|}{\textbf{Explained variance (validation)}}\\\hline
 RiboLoop-Beta, Prelude & 0.999\\\hline
 RiboLoop-Beta, Core loops 1 to 5 & 0.872, 0.884, 0.839, 0.775, 0.718\\\hline
 RiboLoop-Beta, Coda & 0.887\\\hline
 RiboLoop-Alpha, $K$ = 4, 8, 12, 16 & 0.788, 0.837, 0.841, 0.840\\\hline
 \multicolumn{2}{|l|}{\textbf{Classifiers of Fig.~\ref{fig:sae}f}}\\\hline
 One-feature classifiers & 13 one-against-the-rest logistic regressions, each on $\log(1+a)$ of the maximum activation $a$ of one class feature over the RNA's nucleotides, standardized on the training RNAs; weights and biases initialized from $U(-1,1)$\\\hline
 Softmax head & Multinomial logistic regression on the same 13 standardized features; PyTorch default initialization (uniform within $\pm 1/\sqrt{d_{\mathrm{in}}}$)\\\hline
 Dense linear probes & One per SAE site: multinomial logistic regression on the mean embedding that the SAE reads (1,280 dimensions for the RiboLoop-Beta Core and Coda, 2,048 for RiboLoop-Alpha at $K = 12$), standardized on the training RNAs; PyTorch default initialization\\\hline
 Training of the three heads & Adam, learning rate $3\times10^{-3}$, mini-batches of 512 RNAs in a new order each epoch; up to 300 epochs with early stopping on the validation loss (patience 20, best weights kept); L2 penalty $\lambda\lVert W\rVert^2$ on the weights only, with $\lambda \in \{0, 10^{-5}, 10^{-4}, 10^{-3}, 10^{-2}\}$ chosen by validation log-loss for each seed (and for each class in the one-feature classifiers); five seeds (42--46), which set the initialization and the mini-batch order\\\hline
\end{SItable}
\endgroup

\section{SUPPLEMENTARY DATA}
Supplementary Data 1--5 are spreadsheets provided with this report as separate files. Each holds one table with one header row.

\SIdata[SI-data:fitness]{Zero-shot fitness prediction on each assay.}{Absolute Spearman correlation $|\rho|$ between the fitness score and the measured activity for each of the 31 non-coding RNA assays of RNAGym\cite{rnagym} and each of 15 models (465 rows): the 13 models of Fig.~\ref{fig:benchmarks}{}b and the two smaller RiboLoop models of \SItabref{\ref{SI-tab:models}} (10M-Alpha and 33M-Beta). Columns: assay (RNAGym identifier; Roberts\_2023\_cepeb3\_ribozyme corrected to Roberts\_2023\_cpeb3\_ribozyme), RNA type, number of scored variants (the same for every model), model, $|\rho|$, the sign of $\rho$ and the fitness score used (Methods).}

\SIdata[SI-data:benchmarks]{Supervised benchmark results on every test set.}{Mean and s.d. over five training seeds for the 12 models on every test set and metric (888 rows): the RNA secondary structure benchmark\cite{rnallmfolding} (median and mean per-RNA F1 on ArchiveII, bpRNA, bpRNA-new, PDB-RNA and the clan and motif levels of the four-level split; Fig.~\ref{fig:benchmarks}{}i,j and \SIfigref{\ref{SI-fig:folding}}) and the tasks of RNA-Scope\cite{rnascope} (per-nucleotide secondary structure, binding affinity, binary binding on 22 data sets and their mean, systematic binding, and the function tasks with their test sets in other species and the guide RNA cohorts with their mean; Fig.~\ref{fig:benchmarks}{}e--h,l,m and Supplementary Figs.~\ref{SI-fig:scope-structure-interaction}--\ref{SI-fig:scope-species}). Columns: benchmark, task, test set, metric, model, mean, s.d. and number of seeds.}

\SIdata[SI-data:concepts]{The 72 binary RNA concepts of the concept data set.}{One row per concept: data set, category, concept, the unit that counts as positive (a nucleotide, a site or a whole sequence), the number of positive test units and the test-split prevalence (\%). Starred concepts are exploratory (\SInoteref{\ref{SI-note:concepts}}).}

\SIdata[SI-data:testsets]{Test sets of the RNA-Scope tasks.}{One row per RNA-Scope\cite{rnascope} test set of Supplementary Data~\ref{SI-data:benchmarks} (60 rows): task, test set, metric and number of test sequences, the same for every model and seed.}

\SIdata[SI-data:features]{Sparse autoencoder features shown in Fig.~\ref{fig:sae} and \SIfigref{\ref{SI-fig:sae-structure}}.}{One row per concept and panel (54 rows): figure, panel, concept, feature and the data used to choose it. A feature is labeled by its autoencoder (Core, after the last Core loop of RiboLoop-Beta; Coda, at its Coda; Final, the final embedding of RiboLoop-Alpha at $K = 12$) and its index in that released autoencoder.}

\section{SUPPLEMENTARY NOTES}

\subsection{Concept data set and sparse autoencoder analyses}\label{SI-note:concepts}

\SIsub{Units, occurrences and exploratory concepts}
A concept labels units of an RNA: single nucleotides, sites of a fixed number of consecutive nucleotides (such as the three of a start codon) or whole sequences (Supplementary Data~\ref{SI-data:concepts} gives the unit of each concept). Each unit is positive, negative or not evaluated; unresolved nucleotides, for example, are not evaluated rather than negative, and the rules of each RNA set are given below. An occurrence of a concept is one element, loop, base pair, site or sequence and can span several units; for the pairing-partner, interaction, coding-nucleotide, codon-position and polypyrimidine-tract concepts, each positive nucleotide is one occurrence. For 62 concepts, every split holds at least 20 positive occurrences from at least 10 sequence groups; the other 10, which we call exploratory (marked in Supplementary Data~\ref{SI-data:concepts}), have at least 5 from at least 5 groups in every split. Sequence groups are the chain groups of the PDB set, the genes of the window set (for tRNA and snoRNA genes, the isoacceptors and families by which they were split) and the sequence clusters of the Rfam set.

\SIsub{PDB set}
From release 4.64 of the representative lists of the BGSU RNA 3D Hub\cite{bgsunr}, we took one member of each class of equivalent RNA chains: from the list of X-ray and cryo-electron microscopy (cryo-EM) structures at 4.0~\AA{} resolution or better, the member with RNA 3D Motif Atlas loops or else the class representative (2,841 chains after the filters below); from the list of all structures, for classes absent from the first list, the best-ranked nuclear magnetic resonance (NMR) member (488 chains); and one chain with Atlas loops that neither list chose. We removed DNA and DNA/RNA hybrid chains, chains shorter than 16 nucleotides and chains with fewer than half of their deposited nucleotides resolved, and mapped modified nucleotides to their parent bases. For grouping, the Rfam family of a chain was taken from Rfam's PDB mapping for 1,109 chains and, for the other 2,221, from Infernal\cite{infernal} cmscan hits at or above the family's gathering threshold; chains without a family were grouped by sequence cluster alone. The 1,371 groups were assigned whole to training, validation and test by a first-improvement local search over moves of one group and swaps of two (80,000 steps from each of 40 seeded random starts; the best result was kept). The search minimized a penalty with five terms, in which shares are fractions: (i) for each split and each of six quantities (chains, nucleotides, Rfam families, Motif Atlas loops, named Motif Atlas loops and groups with a Motif Atlas loop), 4 times the squared difference between the split's share and its target of 0.70, 0.15 or 0.15; (ii) for the validation and for the test split, 20 times the square of the amount by which the largest share of its Motif Atlas loops that comes from a single group (of those with at least 100 loops) exceeds 0.5; and, for each of the 35 named loop motifs with at least 15 loops in the PDB set (the 11 of Supplementary Data~\ref{SI-data:concepts} among them), (iii) 0.5 times the square of the amount by which its training share falls below 0.5, (iv) 0.02 times the squared difference between each of its validation and test shares and 0.15, and (v) 0.05 for each of the validation and test splits that lacks it, if it occurs in at least three groups. The splits hold 70\%, 15\% and 15\% of both the chains and the nucleotides. No sequence cluster, identical sequence or Rfam family occurs in two splits, although different families of one Rfam clan can.

Secondary-structure elements were assigned with bpRNA\cite{bprna} from the canonical pairs annotated by FR3D\cite{fr3d} (A--U, G--C and G$\cdot$U pairs of the cis Watson--Crick/Watson--Crick family). Structure concepts use intramolecular pairs only, so a nucleotide paired only with another chain is negative for them. The 655 chains with at least one RNA 3D Motif Atlas\cite{motifatlas} loop, on which the loop-motif concepts are evaluated, are 629 of the 1,136 X-ray chains, 26 of the 1,706 cryo-EM chains and none of the 488 NMR chains; 446 of them are training, 115 validation and 94 test chains.

Interaction labels come from the heavy atoms of the first biological assembly that contains the chain (for NMR structures, the first model), symmetry-related copies included. Ligands are non-polymer groups of at least six heavy atoms, excluding water, ions, polyamines, metal hexammines and common crystallization additives and buffer components such as glycerol, ethylene glycol, sulfate and phosphate. The full list of excluded ligand codes is given in the data set documentation. Inner-sphere coordination means an oxygen or nitrogen atom within 2.6~\AA{} of a Mg, Mn, Ca, Zn, Na, Co, Ni, Cd, Fe, Cu or Li ion, or within 3.2~\AA{} of a K, Rb, Cs, Tl, Sr, Ba, Pb or Hg ion. A chain is evaluated for an interaction concept only if its assembly contains a partner of that kind, and for the two metal-ion concepts only if its structure was determined by X-ray crystallography or cryo-EM at 3.0~\AA{} or better. The 5.0~\AA{} contact cutoff is that of the RNA binding interface data set of Fig.~\ref{fig:interact} (Methods); unlike that data set, each chain is labeled from its own assembly, without merging identical sequences from other entries, and ribosomes and other assemblies with more than six protein entities (945 chains) are kept.

\SIsub{Window set and Rfam set}
Each window is built around one annotation (a start or stop codon, an internal exon, a poly(A) site or a whole gene), placed at an offset drawn uniformly from the range given below, so that a site cannot be found from its position in the window. Windows run 5$'$ to 3$'$ with T written as U; mRNA windows come from the spliced transcript and all others from the transcribed strand of the human genome (GRCh38) or of the \textit{Escherichia coli} K-12 MG1655 genome. Human mRNA windows, from MANE Select (Matched Annotation from NCBI and EMBL-EBI) transcripts\cite{mane} on chromosomes 1 to 22 and X, are of two kinds, around the start codon and around the stop codon: each begins 30 to 450 nucleotides upstream of the codon (or at the 5$'$ end of the transcript, if that is closer) and runs for 600 nucleotides or to the end of the transcript, and windows shorter than 200 nucleotides were discarded. Pre-mRNA windows from the same transcripts are 600 nucleotides long, with one internal exon of 30 to 300 nucleotides at least 50 nucleotides from either end of the window. Poly(A) windows are 500 nucleotides long, with a GENCODE poly(A) site 80 to 420 nucleotides from the 5$'$ end. \textit{E. coli} windows are 300 nucleotides long, with the start codon 40 to 200 nucleotides from the 5$'$ end. Human tRNA and C/D-box snoRNA genes carry 20 to 150 nucleotides of genomic flank, drawn independently on each side.

Each gene element is labeled on one kind of window: the start-codon mRNA windows for the human start codon, upstream AUG triplets, coding nucleotides and codon positions; the stop-codon mRNA windows for the human stop codon and AUUUA pentamers; the pre-mRNA windows for the splice sites and the polypyrimidine tract; the poly(A) windows for the poly(A) signals; and the \textit{E. coli}, tRNA and snoRNA windows for their own concepts. Sites annotated only in other isoforms of the gene are not evaluated. Codon positions are counted from the start codon, and \textit{E. coli} start and stop codons are those of any annotated gene on the window's strand. The Shine--Dalgarno range, 8 to 15 nucleotides before the start codon, is the contiguous run of positions around the most enriched one at which AGGA, GGAG and GAGG are at least four times as frequent as in the coding sequences of the same windows, counted on the training windows only. Anticodons are those annotated by tRNAscan-SE\cite{trnascan}, and tRNA positions are given in Sprinzl numbering\cite{sprinzl}. The start-codon, stop-codon, pre-mRNA and poly(A) windows were each subsampled at random (with a fixed seed) to at most 3,000 training and 1,200 validation windows, keeping all test windows; \textit{E. coli} windows were split by the genome coordinate of the gene's start codon: the first 60\% of the genome (to 2.78 of 4.64 megabases) for training, the next 20\% for validation and the last 20\% for test. The share of test windows with an identical 32-nucleotide stretch in a training window ranges from 1.3\% (\textit{E. coli}) to 10.2\% (poly(A) windows).

The Rfam set holds only the seeds of the nine classes and of 5.8S rRNA, Y RNA and group I introns, with identical sequences merged; the last three fall into too few clusters to supply every split and are therefore negatives only. Its MMseqs2 clusters (criterion of the PDB set) were assigned whole by a seeded greedy pass that took them from largest to smallest and placed each in the split whose share of the cluster's majority class was furthest below its target (70\%, 15\% or 15\%). Rfam families are shared between splits, because three classes (5S rRNA, tRNA and group II intron) are single families that must occur in every split; 934 of the 2,509 families (30,738 of the 36,684 seeds) occur in more than one split, and 382 in all three.

\SIsub{Sparse autoencoders and the scoring of features}
Each sparse autoencoder (SAE) was trained on corpus windows, each a whole sequence of up to 1,022 nucleotides or one random 1,022-nucleotide segment of a longer one. Of the training nucleotides, 80\% came from randomly chosen MMseqs2\cite{mmseqs} clusters of the corpus, one random sequence per cluster, and 20\% from extra windows of rare RNA types, shared equally among the types that make up less than 1\% of that cluster-balanced sample; rRNA, tRNA and broad type labels (misc\_RNA, generic ncRNA, other, processed transcript, retained intron, precursor RNA, sense intronic and sense overlapping) received no extra windows. Validation windows were drawn in the same way from the validation partition; \SItabref{\ref{SI-tab:sae-training}} gives the other settings.

RNAs longer than 1,022 nucleotides were embedded in overlapping 1,022-nucleotide segments with a step of 511, and each nucleotide took its activation from the segment whose center is closest. The area under the precision--recall curve (AUPRC) is the average precision without interpolation; units with equal scores, such as all units on which the feature is silent (score 0), enter the curve as one block. The area under the receiver operating characteristic curve (AUROC) counts ties as one half. The normalized gain uses the prevalence of the split on which AUPRC is measured and is negative for a ranking worse than random. The gains of RiboLoop-Alpha at $K$ = 1 and 2 (\SIfigref{\ref{SI-fig:sae-loops}}), outside the range on which its SAE was trained, may partly reflect a poorer reconstruction, which was measured only at $K$ = 4, 8, 12 and 16 (\SItabref{\ref{SI-tab:sae-training}}).

\SIsub{Features of Fig.~\ref{fig:sae}}
Two RNA-Scope\cite{rnascope} classes of Fig.~\ref{fig:sae}d--f have few validation RNAs (7 Y RNA-like RNAs and 32 5.8S rRNAs), so their feature choice is noisy. In the Core SAE, taking instead the feature with the highest training AUROC raised the test AUPRC of these two classes (Y RNA-like, 0.25 against 0.17; 5.8S rRNA, 0.987 against 0.976) but lowered the median test AUPRC over all 13 classes (0.92, against 0.94 for the chosen features).

Fig.~\ref{fig:sae}e profiles four classes that each form one Rfam family: RF00005 (tRNA), RF00001 (5S rRNA), RF00002 (5.8S rRNA) and RF00019 (Y RNA). After alignment to the family's covariance model with cmalign of Infernal\cite{infernal}, activations were averaged at each consensus position over the RNAs with a nucleotide there; nucleotides in insert states do not enter the profile. The peak of an RNA is the position of its maximum activation, and a peak in an insert counts as not at the most frequent position. The histograms show the test RNAs of the class and those of all other classes.

In Fig.~\ref{fig:sae}f, the threshold rule assigns each RNA the class with the highest ratio of maximum activation to threshold, and its only parameters are the 13 thresholds, set on the validation RNAs; the one-feature classifiers (26 parameters) assign the class with the highest probability; the softmax head has 182 parameters and each dense linear probe more than 10,000 (\SItabref{\ref{SI-tab:sae-training}} defines the fitted heads). The panel gives the accuracy of each head, the share of the 13,646 test RNAs assigned to their own class, as the mean $\pm$ s.d. over five training seeds (42--46); the seed sets only the initialization and the order of the mini-batches, and the threshold rule, which is not trained, has a single value.

In Fig.~\ref{fig:sae}i, RiboLoop-Beta was read at the Coda for 40 and at the Core for 32 of the 72 concepts (ties went to the Core). Read at the Coda alone, as in \SIfigref{\ref{SI-fig:sae-loops}}, the two models' gains had a Spearman correlation of 0.94 (0.96 in Fig.~\ref{fig:sae}i), and 19 concepts (20 in Fig.~\ref{fig:sae}i) had a strong feature in both. The \textit{MIF} pre-mRNA of Fig.~\ref{fig:sae}c lies on chromosome 22, a test chromosome of the concept data set (an 841-nucleotide pre-mRNA with three exons and two introns, read with 40 nucleotides of genomic flank on each side, 921 nucleotides in all), and shares no 20-nucleotide sequence with any training or validation window of the concept data set or with any sequence of the RNA-Scope mean ribosome load task. The U1 small nuclear RNA drawn for reference is the 5$'$ end of human U1 (5$'$-AUACUUACCUG-3$'$), shown paired with the 5$'$ splice site at the end of exon 2; these pairs were not predicted.

The four pairing-partner features of Fig.~\ref{fig:sae}g are those chosen by Algorithm 1 of the Methods for the four canonical-partner concepts in the RiboLoop-Beta Coda SAE (Coda/14647, a nucleotide paired with C; Coda/4667, with G; Coda/6830, with A; Coda/1908, with U), each called active at or above the threshold with the best validation F1. Pairs are the canonical pairs (A--U, G--C and G$\cdot$U) of the experimental structures. For each of the 499 chains of the test split, we computed the share of the bases in the named pair (G paired with C, C paired with G, U paired with A and A paired with U), and of the same base without a canonical pair, on which the feature was active; a chain entered a distribution when it had at least five such bases (237 to 385 chains). Chains were not pooled, because the 21 chains longer than 1,022 nucleotides (ribosomal RNAs), which hold 61\% of the G--C pairs, were covered almost completely (0.94 for the feature of G in G--C pairs): pooled over all test nucleotides, the four features were active on 72\%, 72\%, 49\% and 44\% of the bases in the named pair and on 15\%, 46\%, 5\% and 4\% of the same bases without a pair. The FMN riboswitch (PDB 3F2X, chain X; 112 nucleotides, 109 resolved)\cite{fmnriboswitch} is a chain of the test split; its secondary structure is drawn from its canonical pairs, and the pairs between its two pseudoknotted loops as dotted lines. The binding features of Fig.~\ref{fig:sae}h are those of \SIfigref{\ref{SI-fig:sae-structure}}d. The feature chosen for PUM2 (Core/1862) was called active at or above the threshold that maximized balanced accuracy on the training RNAs of that data set (highest activation in each RNA); it was then active on 83\% of the 949 bound and 20\% of the 1,876 unbound test RNAs. The feature responded to runs of alternating U and A rather than to the Pumilio recognition element alone: 93\% of its active nucleotides followed a pyrimidine--purine--pyrimidine triplet, 24\% of the bound test RNAs contained the element UGUAHAUA (H, A, C or U), 70\% of the 248 elements in the test RNAs carried an active nucleotide (8\% of random eight-nucleotide windows), the feature separated bound from unbound RNAs as well without the RNAs that contained an element (AUROC of 0.88), and the number of UA dinucleotides alone reached an AUROC of 0.87. For the crystal structure of the Pumilio-homology domain of human PUM2 bound to the element of the human \textit{MAPK1} 3$'$ untranslated region (UGUACAUC; PDB 3Q0S)\cite{pumiliostructure}, in which all eight nucleotides contact the protein, the feature was read on the element within a 68-nucleotide window of the messenger RNA (RefSeq NM\_002745.5), not on the eight-nucleotide RNA of the crystal.

\SIsub{Features of \SIfigref{\ref{SI-fig:sae-structure}}}
The structure features of \SIfigref{\ref{SI-fig:sae-structure}}a--c were chosen by five-fold cross-validation over the chain groups of the PDB set: hairpin loops on the 655 chains with Motif Atlas loops, four-nucleotide GNRA and UNCG hairpin loops (identified with bpRNA\cite{bprna}) on the 2,384 chains with at least one canonical pair, and paired bases on all 3,330 chains. In each round, the feature was chosen on three folds (by AUROC for paired bases and by the harmonic mean of precision and coverage for loops), thresholded at the best F1 on the fourth and scored once on the fifth. Precision is the fraction of active nucleotides that belong to the concept; coverage is the fraction of concept loops (for paired bases, of concept nucleotides) on which the feature is active. A feature is a match if its mean precision and mean coverage are each at least 0.5, it is active at least twice as often on concept nucleotides as on other nucleotides of the same base, and its score (the harmonic mean for loops; AUROC among nucleotides of the same base for paired bases) exceeds that of a logistic model of the 8 nucleotides on each side of a position even at its mean minus one s.d.; it is partial if mean precision and mean coverage are each at least 0.3. Each example chain of panel c is the best-resolved X-ray structure of 25 to 160 nucleotides that contains the concept, a rule fixed before activations were inspected. The round that held a chain out chose the feature shown, except for the A of GNRA loops on 4NLF A, where that round chose Core/9781 and the feature shown was chosen in the other four rounds, three of which trained on this chain. In panel d, the feature with the highest training AUROC was taken in each SAE, and the SAE whose feature had the higher validation AUROC is shown; the best single embedding dimension was chosen in the same way. In panel e, activations are in units of the feature's 99th percentile of nonzero activation over the 100,000 corpus windows of Fig.~\ref{fig:overview}c, and the same feature (Coda/2388) was chosen for the Shine--Dalgarno concept in Fig.~\ref{fig:sae}i.

\SIsub{Overlap with training corpora}
None of the three RNA sets was filtered against the pretraining corpus of RiboLoop. The counts that follow are against the 1.3 million corpus windows on which the SAEs were trained, a sample of the corpus's training partition (\SItabref{\ref{SI-tab:sae-training}}), not against the whole corpus. A similar corpus window (identity $\geq 0.7$ and coverage $\geq 0.8$ of both sequences) exists for 749 of the 3,330 chains, 169 of the 27,629 windows of the window set and 27,752 of the 36,684 Rfam seeds, and an identical one for 108 chains, none of the windows and 3,905 Rfam seeds.

\subsection{Formulation of the downstream tasks}\label{SI-note:formulation}
\renewcommand{\theequation}{S\arabic{equation}}
This note formulates the three interaction tasks starting from nucleotide-level embeddings. For an RNA of $L$ nucleotides, the input of every task is the embedding matrix
\begin{equation}
H=(h_1,\dots,h_L)^{\top}\in\mathbb{R}^{L\times d},
\end{equation}
where $h_i\in\mathbb{R}^{d}$ is the embedding of nucleotide $i$ and $d$ is the embedding dimension. $H$ can come from any RNA foundation model that provides one vector per nucleotide; it is computed once and not updated, and only the parameters $\phi$ of the prediction head $g_\phi$ are trained. A task is therefore defined by its input, the head, the loss and the evaluation metric, and replacing the RNA foundation model changes only $d$. All modules of the head are trained from random initialization, and none is taken from the RNA foundation model. The head is written below as a chain of Linear (linear layer), MLP (multilayer perceptron), Attn (attention layer) and BiGRU (bidirectional gated recurrent unit) modules, each followed by the size of its output; in $\mathrm{Attn}(A,B)$ the rows of $A$ attend to the rows of $B$, and $\mathrm{Attn}(A)$ is self-attention. Normalization, dropout and the other layer settings are listed in \SItabref{\ref{SI-tab:config}}. We write $\sigma$ for the logistic function. For items with binary labels $y$ and scores $s$, the area under the receiver operating characteristic curve is
\begin{equation}
\mathrm{AUROC}=\frac{1}{n_{+}n_{-}}\sum_{i:\,y_i=1}\ \sum_{j:\,y_j=0}\Big(\mathbf{1}[s_i>s_j]+\tfrac12\,\mathbf{1}[s_i=s_j]\Big),
\end{equation}
where $n_{+}$ and $n_{-}$ are the numbers of positive and negative items.

\SIsub{RNA-ligand binding site prediction}
The input is a pair of an RNA with embeddings $H$ and a ligand $\ell$, which is represented by its Morgan fingerprint\cite{rdkit} $f(\ell)\in\{0,1\}^{2048}$ (radius 2). The label of nucleotide $i$ is $y_i=1$ if it lies in the binding pocket of $\ell$ and $y_i=0$ otherwise. The head $g_\phi$ turns the fingerprint into four ligand tokens, lets every nucleotide attend to them (nucleotides are the queries and do not attend to each other), and outputs one pocket probability per nucleotide:
\begin{align}
\tilde H&=\mathrm{Linear}(H)\in\mathbb{R}^{L\times 128},\\
T&=\mathrm{MLP}\big(f(\ell)\big)\in\mathbb{R}^{4\times 128},\\
X&=\mathrm{Attn}(\tilde H,T)\in\mathbb{R}^{L\times 128},\\
p&=\sigma\big(\mathrm{Linear}(X)\big)=g_\phi\big(H,f(\ell)\big)\in(0,1)^{L}.
\end{align}
The head was trained with the binary cross-entropy averaged over the nucleotides of all pairs $n$ in a batch,
\begin{equation}
\mathcal{L}_{\mathrm{lig}}=-\frac{1}{\sum_n L_n}\sum_n\sum_{i=1}^{L_n}\Big[y_{ni}\log p_{ni}+(1-y_{ni})\log(1-p_{ni})\Big].
\end{equation}
A test pair $n$ is scored by $a_n=\mathrm{AUROC}\big(\{p_{ni}\}_i,\{y_{ni}\}_i\big)$ over its nucleotides, and the value of a run is the mean over the test pairs, $\frac{1}{|\mathcal{P}|}\sum_{n\in\mathcal{P}}a_n$, so that every pair has the same weight regardless of its length. We report the mean and the standard deviation over five seeds.

\SIsub{RNA-protein binding preference prediction}
The input is a probe of 30--41 nucleotides with embeddings $H$; the protein is not an input. For $J=420$ experiments, probe $n$ has a measured score $S_{nj}$ for experiment $j$ if $(n,j)\in\Omega$. The targets are
\begin{equation}
y_{nj}=\frac{\ln\!\big(S_{nj}-S_j^{\min}+1\big)-\mu_j}{\tau_j},\qquad (n,j)\in\Omega,
\end{equation}
where $S_j^{\min}$ is the smallest raw score of experiment $j$, and $\mu_j$ and $\tau_j$ are the mean and the standard deviation of the log-transformed scores of the training probes. The head pools the nucleotides of a probe with four learned queries $U\in\mathbb{R}^{4\times 256}$ and outputs one prediction per experiment, so that the output has no position dimension:
\begin{align}
V&=\mathrm{Attn}\big(\mathrm{MLP}(H)\big)\in\mathbb{R}^{L\times 256},\\
O&=\mathrm{Attn}(U,V)\in\mathbb{R}^{4\times 256},\\
\hat y&=\mathrm{Linear}\big(\mathrm{vec}(O)\big)=g_\phi(H)\in\mathbb{R}^{420},
\end{align}
where $\mathrm{vec}$ concatenates the four rows of $O$ and padded positions are masked. The head was trained as a multi-task regression with the squared error over the observed pairs of a batch,
\begin{equation}
\mathcal{L}_{\mathrm{prot}}=\frac{1}{|\Omega_{\mathrm{batch}}|}\sum_{(n,j)\in\Omega_{\mathrm{batch}}}\big(\hat y_{nj}-y_{nj}\big)^2.
\end{equation}
For experiment $j$, the Pearson correlation $r_j$ between $\hat y_{nj}$ and $y_{nj}$ over the test probes with an observed score is computed, and the value of a run is the mean $\bar r=\frac{1}{J}\sum_j r_j$; we report its mean and standard deviation over five seeds.

The motif of experiment $j$ was read out of the trained head (seed 0) without training on motifs. For a 7-mer $w\in\{\mathrm{A},\mathrm{C},\mathrm{G},\mathrm{U}\}^7$ and a random background $b\in\{1,\dots,B\}$ of 41 nucleotides, let $H^{(w,b)}$ be the embeddings of the background with $w$ at positions 18--24. The score of the 7-mer is
\begin{equation}
s_j(w)=\frac{1}{B}\sum_{b=1}^{B}g_\phi\big(H^{(w,b)}\big)_j,
\end{equation}
with $B=4$. The ten 7-mers with the highest $s_j(w)$ were aligned and converted into a position frequency matrix $F^{\mathrm{pred}}$ whose columns are distributions over the four nucleotides. It was compared with the published matrix $F^{\mathrm{pub}}$ by the mean column correlation at the best ungapped offset $\Delta$,
\begin{equation}
\mathrm{sim}\big(F^{\mathrm{pred}},F^{\mathrm{pub}}\big)=\max_{\Delta}\ \frac{1}{|C_\Delta|}\sum_{t\in C_\Delta}\mathrm{corr}\big(F^{\mathrm{pred}}_{t+\Delta},F^{\mathrm{pub}}_{t}\big),
\end{equation}
where $C_\Delta$ is the set of overlapping columns (at least five) and $\mathrm{corr}$ is the Pearson correlation of two columns.

\SIsub{RNA binding interface prediction}
The input is an RNA of $L$ nucleotides with embeddings $H$. For each nucleotide $i$ and each partner class $c\in\{1,\dots,4\}$ (protein, nucleic acid, ion, ligand), the label $y_{ic}$ is 1 if the nucleotide is in contact with a partner of the class in the three-dimensional structure, 0 if it is not, and unknown otherwise; $\mathcal{K}$ is the set of known pairs $(i,c)$. The head reads the whole sequence in both directions and outputs one probability per class in one pass:
\begin{align}
R&=\mathrm{BiGRU}(H)\in\mathbb{R}^{L\times 1024},\\
P&=\sigma\big(\mathrm{Linear}(R)\big)=g_\phi(H)\in(0,1)^{L\times 4},
\end{align}
with $p_{ic}$ the entry of $P$ for nucleotide $i$ and class $c$. The head was trained with the binary cross-entropy over the known pairs of a batch of whole sequences; unknown labels do not enter the loss and contribute no gradient,
\begin{equation}
\mathcal{L}_{\mathrm{int}}=-\frac{1}{|\mathcal{K}|}\sum_{(i,c)\in\mathcal{K}}\Big[y_{ic}\log p_{ic}+(1-y_{ic})\log(1-p_{ic})\Big].
\end{equation}
For a test RNA $n$ and a class $c$ with at least one known positive and one known negative nucleotide, $a_{nc}=\mathrm{AUROC}\big(\{p_{nic}\},\{y_{nic}\}\big)$ over its known nucleotides. The value of class $c$ is the mean $a_c$ over such RNAs, and the value of a run is $\frac{1}{4}\sum_{c=1}^{4}a_c$; we report the mean and the standard deviation over five seeds.

\end{document}